\pdfoutput=1
\documentclass[11pt]{article}

\usepackage[a4paper,margin=0.9in]{geometry}
\usepackage[utf8]{inputenc}
\usepackage[T1]{fontenc}
\usepackage{lmodern}
\usepackage{hyperref}
\usepackage{url}
\usepackage{booktabs}
\usepackage{amsfonts}
\usepackage{microtype}
\usepackage{graphicx}
\usepackage[natbibapa]{apacite}
\usepackage{mathtools,amssymb,amsthm,mathrsfs,array,enumitem,placeins}

\hypersetup{colorlinks=true,allcolors=blue}

\makeatletter

\renewcommand{\APACrefnote}[1]{\ifx\@empty#1\@empty\else{#1.}\fi}
\renewcommand{\APACjournalVolNumPages}[4]{\textit{#1}%
 \ifx\@empty#2\@empty\else\unskip, \textit{#2}\fi
 \ifx\@empty#3\@empty\else\unskip({#3})\fi
 \ifx\@empty#4\@empty\else\unskip, {#4}\fi}
\makeatother

\theoremstyle{plain}
\newtheorem{theorem}{Theorem}[section]
\newtheorem{proposition}[theorem]{Proposition}
\newtheorem{lemma}[theorem]{Lemma}
\newtheorem{corollary}[theorem]{Corollary}
\theoremstyle{remark}

\numberwithin{equation}{section}

\newcommand{\E}{\mathbb E}
\newcommand{\R}{\mathbb R}
\newcommand{\one}{\mathbf 1}
\newcommand{\wh}{\widehat}
\newcommand{\calQ}{\mathcal Q}
\newcommand{\calI}{\mathcal I}
\newcommand{\CE}{\mathcal C}
\newcommand{\osc}{\operatorname{osc}}
\newcommand{\diag}{\operatorname{diag}}
\newcommand{\clip}{\operatorname{clip}}
\newcommand{\dd}{\,\mathrm d}
\newcommand{\zt}{\bar z}

\newlength{\doublerulegap}
\renewcommand{\toprule}{\specialrule{\lightrulewidth}{\abovetopsep}{0pt}%
 \specialrule{\lightrulewidth}{\doublerulegap}{\belowrulesep}}
\renewcommand{\bottomrule}{\specialrule{\lightrulewidth}{\aboverulesep}{0pt}%
 \specialrule{\lightrulewidth}{\doublerulegap}{\belowbottomsep}}

\title{What Maker Rebates Buy: Trading Volume, Inventory Risk,\\ and the Price of Participation}
\author{Jintao Li\thanks{e0622340@u.nus.edu, NUS (Chongqing) Research Institute.}\hspace{0.5em}
 and Yijiong Zhang\thanks{Corresponding author. yijiong.zhang@nusricq.cn, NUS (Chongqing) Research
 Institute and Department of Statistics and Data Science, Tsinghua University.}}
\date{}

\hypersetup{
pdftitle={What Maker Rebates Buy: Trading Volume, Inventory Risk, and the Price of Participation},
pdfauthor={Jintao Li, Yijiong Zhang},
pdfkeywords={market making, maker rebates, quote limits, liquidity provision, contract design},
}

\begin{document}
\renewcommand{\doi}[1]{\href{https://doi.org/#1}{\nolinkurl{#1}}}
\maketitle

\begin{abstract}
We study per-fill rebates for a risk-averse market maker facing both quote and
inventory limits. The marginal certainty-equivalent value of a rebate is the
expected fill count under a utility-tilted law, whereas the exchange pays for
fills under the physical law. When quote limits fix the quotes, whether a fixed
stipend or a per-fill rebate secures participation at lower cost depends on
which trading paths generate executions. Under passive trading, price risk at full inventory
and bounded unloading rates together impose a sharp ceiling on the long-run
certainty equivalent attainable under any bounded per-fill rebate schedule.
With a common quote cap, as the market maker's reservation value approaches
this ceiling, trading volume approaches a finite limit while rebate
expenditure diverges logarithmically. In passive credit-index calibrations, a
rebate and a stipend that each match the value of a looser quoting contract
induce identical quotes and volume at a tighter cap, and the stipend costs
96\% less for CDX.NA.IG and 93\% less for CDX.NA.HY in the long run. Allowing the market maker to unwind inventory through
costly market orders raises the ceiling and substantially reduces the
exchange's compensation expenditure.

\end{abstract}

\textbf{Keywords:} market making, maker rebates, quote limits, liquidity provision, contract design

\section{Introduction}\label{sec:intro}

Exchanges pay designated market makers to keep quotes close to the market
through per-fill rebates, fixed stipends, or combinations of both. Nasdaq, for
example, announced rebates of 10\% to 25\% of transaction and closing fees for
OMXS30 option market makers that kept tight spreads for a required share of
trading time \citep{Nasdaq2025}, and Eurex paired a fixed monthly stipend with
capped payments per traded contract on selected MSCI index futures
\citep{Eurex2024}. An
exchange that runs such a program must decide which form of payment to use, or
how to combine the two. A natural design pays a stipend that covers the market
maker's opportunity cost of quoting and sets a per-fill rebate to encourage
tight quotes. Because a rebate is simply proportional to the number of fills,
one might expect what it buys to be equally simple.

The two forms of payment, however, pay on different events. A stipend pays a
fixed cash amount over time. A per-fill
rebate pays only when a passive order executes. It can therefore change the
quotes that the market maker chooses wherever the quote limits leave room, and
it pays nothing while she waits with inventory. The first feature lets a rebate buy trading volume. The second ties
the value of a rebate to the states in which fills occur. This decides whether a
rebate can secure participation at all, and it explains why a rebate can cost
the exchange far more than a stipend for identical quotes.

Existing work addresses parts of this design problem. Models of optimal market
making derive a market maker's quotes under inventory risk
\citep{AS2008,GLFT2013,HoStoll1981}, and contracting models derive the optimal
incentive contract between an exchange and its market makers when pay can
depend on executions and on the price path
\citep{BaldacciPossamaiRosenbaum2021,ElEuchMastroliaRosenbaumTouzi2021}.
Empirical studies find that designated market makers improve liquidity
\citep{AnandTanggaardWeaver2009,MenkveldWang2013} and that contract terms and
competition among them shape this effect
\citep{BelliaPelizzonSubrahmanyamYuferova2024}.
Exchange programs, by comparison, pair simple payments, a rebate per fill and a
fixed stipend, with limits on the quotes that the market maker may post. For
such contracts, less is known about how the market maker values a per-fill
rebate, how much participation and trading volume a rebate can buy, and when a
stipend achieves the same market quality at lower cost.

Besides paying market makers, exchanges often limit how far they may quote,
through a cap and a floor on the distance of each bid and ask from a reference
price. In the European Union, a market-making agreement must require quotes at
or within a maximum bid--ask range set by the trading venue \citep{RTS8}, and
U.S. stock exchanges require each registered market maker to keep her bid and
her offer within a set percentage of the national best bid and offer
\citep{SEC2010QuotingObligations}. The floor reflects the minimum price
increment \citep{SEC2024AccessFees}. When the reference price is the midpoint
of the two quotes, a bid at least one tick below the ask places each quote at
least half a tick from the reference price.
Such limits support an efficient and competitive market, but they cost the
market maker flexibility and expose her to more inventory risk. Rebates can
then compensate the market maker for the cost of these limits and secure her
participation. How rebates and quote limits interact,
however, remains largely unexplored.

We study what a per-fill rebate buys in participation, trading volume, and
inventory exposure when a risk-averse market maker faces price risk, a finite
position limit, and quote limits set by the exchange, and when a fixed stipend
achieves the same market quality at lower cost. The contract applies the cap
and the floor to each side separately, since a cap on the bid--ask spread alone
would let a market maker shift both quotes in the same direction and keep one
of them far from the reference price to deter trades on that side. Benchmarking
the contract against the market maker's outside option, we solve for the
smallest per-fill rebate that secures participation at each quote limit,
characterize when rebates can or cannot match that reservation value, and
compare the resulting exchange expenditure and physical trading outcomes with
those of fixed stipends and of two-part contracts, which pair a per-fill rebate
with a fixed transfer, either a stipend or a participation fee charged to the
market maker.

Two probability laws distinguish the two features of a rebate described
above. The exchange's bill and the market quality it buys (volume, inventory
exposure, and two-sided quoting) are expectations under the physical law. In
valuing a marginal payment, by contrast, the market maker weights each path by
the marginal utility of its terminal wealth, which defines a utility-tilted law
that differs from the physical one. We refer to the first feature as the
\emph{incentive effect} of a rebate. It moves the market maker's quotes, and
with them the physical fills that the exchange pays for, wherever the cap and
the floor leave room. We refer to the second feature as the \emph{valuation
effect}. The market maker values a rebate by the utility-weighted number of
fills, whereas the exchange pays for the physical number. Together the two
effects decide what participation costs the exchange, how much value a rebate
can deliver, and whether a rebate or a stipend is cheaper at the same quote
limit.

Our main results are as follows. First, the market maker values a marginal
rebate at the expected number of fills under the utility-tilted law, whereas
the exchange pays for the expected number under the physical law
(Theorem~\ref{thm:participation}). The two numbers differ by the covariance
between the fill count and normalized terminal marginal utility. A rebate therefore shares risk when fills
concentrate on adverse paths, where marginal utility is high, and is worth
little to the market maker when fills concentrate on profitable paths, so its
marginal value can lie above or below the expected number of fills. The same
law prices a marginal relaxation of a quote limit
(Section~\ref{sec:participation} and Appendix~\ref{app:participation}). When
tight quote limits keep optimal quotes at their bounds for every rebate up to
the participation rebate, a fixed stipend and an equally valuable per-fill
rebate generate identical quotes and trading outcomes, and the valuation
effect alone decides which payment costs the exchange less.
The stipend costs less when high fill counts occur mainly on higher-wealth
paths, and the rebate costs less when tight limits concentrate fills on
lower-wealth paths where marginal utility is high
(Proposition~\ref{prop:compensation-form}).

Second, full-inventory risk places a ceiling on what passive rebates can buy.
When the market maker trades only through passive quotes and her inventory
reaches the position limit, she can post only the quote that reduces her
position and must wait for an offsetting order, whose arrival rate is bounded
by the quote floor. While she waits, she bears peak price risk and earns no
rebate. Her long-run certainty equivalent per unit time therefore stays
strictly below a ceiling, set by the fastest passive fill rate and the price
risk at full inventory, under every bounded per-fill schedule, whatever its
form (Proposition~\ref{prop:saturation}).
For a position limit of at least two lots, the gap to the ceiling closes
exponentially at an explicit rate as the rebate grows. When the bid and the ask face the same quote cap, the incentive
effect fades. Inventory-reducing quotes sit at the floor, inventory-increasing
quotes away from zero inventory remain at that cap, and the physical fill rate
settles at a positive limit
(Theorem~\ref{thm:saturation-rate}). The valuation effect dominates, since
marginal utility concentrates at full inventory, where the market maker earns
no rebate while she waits. As the market maker's reservation value approaches
the ceiling, the required rebate grows without bound, in proportion to the
logarithm of the inverse distance to the ceiling
(Corollary~\ref{cor:near-ceiling}). The exchange then pays ever larger rebates
on a volume of fills that stays positive, although these rebates add almost
nothing at the margin to the market maker's willingness to participate. The
rebate bill therefore diverges logarithmically relative to an equally valuable
stipend, a structural inefficiency of per-fill pay
(Proposition~\ref{prop:compensation-form}\textup{(ii)}).

Third, participation over a finite maturity differs fundamentally from
participation in the long run. For a market maker that starts flat with no
terminal inventory charge, the ceiling at any fixed maturity is positive, so a
sufficiently large finite rebate always secures participation against holding
cash (Proposition~\ref{prop:saturation}). At such a maturity, a large rebate
moves every available quote to the floor, yet its marginal value to the market
maker still vanishes (Proposition~\ref{prop:finite-saturation-rate}). The
long-run ceiling, by contrast,
falls below zero when the price-risk cost at full inventory exceeds the fastest
passive fill rate. The rebate that matches cash then grows linearly with the
maturity (Corollary~\ref{cor:exit-linear}), and no single finite rebate
sustains participation against cash over arbitrarily long contracts.

Fourth, tight quote limits and large rebates are different instruments for
buying trading volume. An exchange that targets a volume can tighten the quote
limit or raise the rebate in a wide band, and the incentive effect then enters
as well. In our baseline specification, a moderate quote cap costs up to 8\%
less in net outlay than a wide-band rebate paired with a participation fee for
moderate volume targets. For large volume
targets, tight caps prevent inventory skewing and drive up one-sided quoting at
the position limits. A wide quote band paired with a per-fill rebate and a
fixed participation fee then cuts net outlay by up to about 10\% while keeping
quotes two-sided nearly all the time, although without the fee its gross bill
is between two and a half and about four times the tight-cap bill. Finally,
letting the market maker unwind inventory with costly market orders at a
bounded rate lifts the long-run ceiling, which turns positive once that rate is
high enough (Proposition~\ref{prop:active-ceiling}). Improving the market
maker's ability to manage inventory can therefore do more for participation
than raising the pay on every fill.

Applications to the North American investment-grade (CDX.NA.IG) and
high-yield (CDX.NA.HY) credit indices, with parameters adopted from
\citet{Gueant2017}, quantify these mechanisms in two contrasting products. In
the calibration, an IG lot is \$50 million and an HY lot is \$10 million. IG
has low upfront-price volatility but heavier per-lot dollar risk and saturates
within the trading day, whereas HY has nearly four times the upfront-price
volatility and requires over four times the basis-point rebate at long
horizons for comparable dollar compensation. Without market orders at four-lot capacity,
full-inventory price risk pushes the long-run value bound below zero in both
indices. Within
each index, a looser quoting contract shares this negative bound, and its
value lies just below the bound. At a tighter quote limit, a per-fill rebate
and a fixed stipend that each match the value of the looser contract induce
identical quotes and fill rates, and the stipend cuts long-run expenditure by
96\% for IG and 93\% for HY. Against holding cash when
starting flat, finite rebates secure participation at any fixed finite
maturity at rates that escalate with the maturity, while long-run
participation requires a stipend.

The calibrations also show how much inventory management lowers the cost of
participation. When the market maker may also trade
against external liquidity with market orders at a bounded rate and a
crossing cost, earning no rebate on them
(Appendix~\ref{app:aggressive-orders}), the long-run bound rises with that
rate, and a few market orders per side per 1,000 seconds already lift it to
its highest level. Active unwinding relieves the full-inventory bottleneck, and
at a cap of ten per side long-run rebate bills fall by over 99\%. Higher
crossing costs curtail active unwinding and multiply the required subsidies.

\paragraph{Related work.}
Our quoting framework builds on the inventory models of \citet{HoStoll1981} and
\citet{AS2008} and on the closed-form solution of \citet{GLFT2013}, which
\citet[Section~2.4]{ZhangChen2020} extend to a constant rebate. Extensions of
this framework treat clustered order flow \citep{CarteaJaimungalRicci2014} and
persistent order flow \citep{Jusselin2021}, and \citet{CaoEtAl2026} study how
to learn the price sensitivity of liquidity takers in the ergodic
Avellaneda--Stoikov model. Our active-trading extension pairs passive quotes
with aggressive orders at a bounded intensity. \citet{GuilbaudPham2013} model
such orders as impulses. Prior work on
designated market makers links affirmative obligations to inventory control
\citep{Panayides2007} and studies effects on firm value
\citep{BessembinderHaoZheng2015} and empirical market quality
\citep{AnandTanggaardWeaver2009,BelliaPelizzonSubrahmanyamYuferova2024,MenkveldWang2013}.
A related literature studies how make and take fees shape quotes and trading
rates in theory \citep{ColliardFoucault2012,FoucaultKadanKandel2013} and in the
data \citep{MalinovaPark2015}, and how fee rebates for registered liquidity
providers that meet quoting requirements raise quoted depth without narrowing
spreads \citep{ClaphamGomberLausenPanz2021}.
In continuous-time contracting, \citet{ElEuchMastroliaRosenbaumTouzi2021} and
\citet{BaldacciPossamaiRosenbaum2021} characterize optimal incentive contracts
when quotes are observable but not contractible, the technical bounds on
quotes are wide enough not to bind, and transfers can condition separately on
executions and inventory risk. In options market making,
\citet[Remark~4]{CohenDrakeGuoReisinger2026} show that once a continuous
quoting reward makes aggressive limit orders optimal at every admissible
portfolio delta, a larger reward leaves that choice unchanged. Related principal--agent designs cover rebates for competing market
makers in auction markets \citep{MastroliaXu2025}, exchanges that share one
order book \citep{AidBergaultRosenbaum2025}, and the reward that an automated
market maker offers its liquidity providers
\citep{AqshaBergaultSanchezBetancourt2026}. Taking standard fee schedules and per-side quote bounds as given, we
characterize when per-fill rebates can secure participation across contract
maturities, when fixed stipends or two-part contracts lower exchange expenditure,
and how the cost of unwinding inventory with market orders changes the subsidy
the exchange must pay.

Section~\ref{sec:model} sets out the contract and the market maker's optimal
quotes. Section~\ref{sec:participation} values a rebate and a looser quote
limit under the utility-tilted law, which gives the valuation effect and the
slope of the participation frontier. Section~\ref{sec:ergodic} derives the
ceiling that full-inventory risk places on every bounded per-fill schedule,
near which the incentive effect fades and the valuation effect dominates.
Section~\ref{sec:liquidity} splits the extra cost of a rebate over a stipend
into the two effects and compares rebates, stipends, and two-part contracts.
Section~\ref{sec:numerics} measures these comparisons in a baseline market,
Section~\ref{sec:credit-examples} does so in calibrated credit-index markets
where full-inventory risk is the main cost of quoting, and
Section~\ref{sec:conclusion} concludes.

\section{Quotes, inventory, and the participation contract}\label{sec:model}

The exchange buys market quality with two contract terms. A per-side quote
limit bounds how far each quote may sit from the reference price, and a
payment secures the market maker's participation. This section sets out the
market and the contract, defines the participation frontier, and
characterizes the market maker's optimal quotes.

\subsection{Prices and the quoting obligation}\label{sec:setup}

A market maker quotes a single asset from time $0$ to maturity $T>0$.
Denote by $\mathbb P$ the physical probability law, by $\E$ the expectation
under $\mathbb P$, and by $\mathcal F_t$ the information available through
time $t$. The asset's reference price $S_t$ follows $\dd S_t=\sigma\dd W_t$,
where $\sigma\geq0$ is price volatility and $W=(W_t)_{0\le t\le T}$ is a
standard Brownian motion under $\mathbb P$ with respect to
$(\mathcal F_t)_{0\le t\le T}$. At each instant $t$, the market maker posts ask
and bid quote distances $\delta_t^a$ and $\delta_t^b$ relative to $S_t$,
using only information available just before $t$. An ask execution sells one
unit of the asset at $S_t+\delta_t^a$, and a bid execution buys one unit at
$S_t-\delta_t^b$.

Let $q_t$ denote the market maker's inventory at time $t$ and $q_{t-}$ its level
just before $t$. Inventory is bounded by a positive integer position limit
$Q$, so positions take integer values in $\calQ=\{-Q,\ldots,Q\}$. From inventory
$q\in\calQ$, the post-fill positions on the ask ($a$) and bid ($b$) sides and
the set $\calI(q)$ of active quoting sides are
\begin{equation}\label{eq:inventory-transitions}
 q^a=q-1,\qquad q^b=q+1,\qquad
 \calI(q)=\begin{cases}
 \{a,b\},& |q|<Q,\\
 \{a\},& q=Q,\\
 \{b\},& q=-Q .
 \end{cases}
\end{equation}
Throughout the life of the contract, the exchange enforces its quoting
requirements on each active side in $\calI(q_{t-})$. At $|q|=Q$, only
trades that reduce the position can occur, and the contract exempts the
inventory-increasing side from quoting (for $q\neq0$, we refer to the quote moving $|q|$ toward zero as the
inventory-reducing or \emph{unloading} quote, and the quote raising $|q|$ as
the inventory-increasing or \emph{accumulating} quote).

In exchange for quoting, the market maker receives a rebate $c\geq0$ on every
passive fill and must keep each active quote distance inside a prescribed
interval $[\ell^i,u^i]$,
\begin{equation}\label{eq:bands}
 \ell^i\leq\delta_t^i\leq u^i,\qquad 0\le\ell^i<u^i<\infty,
 \qquad i\in\calI(q_{t-}).
\end{equation}
Denote by $u=(u^a,u^b)$ the pair of upper limits, which we also call quote
limits or caps. When $u^a=u^b$, we also write $u$ for their common value.
Unless stated otherwise, we hold both the
quote floors $(\ell^a,\ell^b)$ and the position limit $Q$ fixed across
contract comparisons, indexing contracts by $(c,u)$. Tightening $u^i$ limits how far the
market maker can move her quote away from the reference price, either to earn a
wider spread per fill or to deter an unwanted fill. The upper limit therefore
bounds the price that liquidity takers pay for immediacy, and a common upper
limit $u$ caps the displayed bid--ask spread at $2u$ whenever both sides are
active.

The floors keep every resting quote on its own side of the reference price, so
a posted bid never lies above $S_t$ and a posted ask never lies below it. Since
every admissible policy satisfies \eqref{eq:bands}, the ask price minus the bid
price equals $\delta_t^a+\delta_t^b\geq\ell^a+\ell^b\geq0$ whenever both sides
quote, so the bid never exceeds the ask. The band is fixed, and the quotes move
inside it. A long market maker unloads by moving her ask toward the reference
price and her bid away from it, and a short market maker does the reverse.
To unload faster than a quote at the floor permits, the market maker must send
a market order, which Section~\ref{sec:credit-active} and
Appendix~\ref{app:aggressive-orders} treat at an explicit crossing cost and
without a rebate. The ceiling results of
Sections~\ref{sec:saturation} and~\ref{sec:saturation-rate},
Proposition~\ref{prop:compensation-form}\textup{(ii)}, and
Proposition~\ref{prop:active-ceiling} take a common floor $\ell$ on both sides,
and all numerical results use $\ell=0$, the limit of a one-tick spread as the
tick shrinks.

Let $N_t^a$ and $N_t^b$ count ask and bid fills over $[0,t]$, so inventory
evolves from $q_0$ as $q_t=q_0+N_t^b-N_t^a$. Writing $\one_E$ for the
indicator of an event $E$, orders arrive on side $i$ at rate
\begin{equation}\label{eq:arrival}
 \lambda_t^i=Ae^{-k\delta_t^i}\one_{\{i\in\calI(q_{t-})\}},\qquad A,k>0,
\end{equation}
where $A$ is the base arrival rate, the rate for a quote at the reference
price, and $k$ measures the decay in order flow as a quote widens. Including rebates in cash holdings
$X_t$ and marking inventory at the reference price gives marked wealth
$Y_t=X_t+q_tS_t$, which satisfies
\begin{equation}\label{eq:wealth}
 Y_T=Y_0+\int_0^T\sigma q_{t-}\dd W_t
       +\sum_{i=a,b}\int_0^T(\delta_t^i+c)\dd N_t^i.
\end{equation}
Each execution pays the posted quote distance plus the rebate, while between
executions the market maker bears the price risk of her inventory.

\subsection{The decision to participate}\label{sec:frontier}

The market maker evaluates terminal wealth $y$ with exponential utility
$U(y)=-e^{-\gamma y}$, where $\gamma>0$ is absolute risk aversion, and faces
a fixed terminal inventory charge $L(q_T)$ for $L:\calQ\to\R$. Let
$\delta=(\delta^a,\delta^b)$ range over predictable quote policies that
satisfy \eqref{eq:bands}. Starting from zero marked wealth and inventory
$q$, the market maker's certainty equivalent $\CE_T^q(c,u)$ is the sure cash
amount defined by
\[
 U\bigl(\CE_T^q(c,u)\bigr)=\sup_{\delta}\E\bigl[U(Y_T-L(q_T))\bigr].
\]
Given an outside option worth $\CE_{\mathrm{out},T}^{q_0}$ at initial
inventory $q_0$, the minimum rebate that secures participation at quote limit
$u$ is
\begin{equation}\label{eq:finite-frontier}
 c_T^*(u)=\inf\{c\geq0:\CE_T^{q_0}(c,u)\geq\CE_{\mathrm{out},T}^{q_0}\},
 \qquad \inf\varnothing=+\infty .
\end{equation}
If the market maker already prefers the proposed contract at zero rebate, no
payment is required and $c_T^*(u)=0$. Here $\CE_{\mathrm{out},T}^{q_0}$ is
the market maker's opportunity cost of accepting the market-making contract, such
as the value of trading under looser terms or holding cash. The exchange sets
the quote limit $u$ for the market quality it wants, and $c_T^*(u)$ is the
price of participation at that limit. A looser limit enlarges the set of
admissible quotes, so $\CE_T^{q_0}(c,u)$ is nondecreasing in each $u^i$ and
$c_T^*(u)$ is nonincreasing. The graph of $c_T^*(u)$ is the participation
frontier. Under a common cap it is a curve in the $(u,c)$ plane, and with
separate caps it is a surface over $(u^a,u^b)$. The market maker accepts
exactly the contracts on or above it. For a given rebate, the frontier gives
the tightest quote limit that the rebate buys.

We use $Z_t=N_t^a+N_t^b$ to denote cumulative executions by time $t$. With
trade size normalized to $1$, the fill count $Z_t$ coincides with cumulative
trading volume on the market maker's quotes, so we refer to it interchangeably
below as fills or volume. Over $[0,T]$, the exchange's expected rebate bill is
$c\E Z_T$. Alongside expected fills, we also track the market maker's
time-averaged squared inventory and the fraction of time she quotes on both
sides (see Appendix~\ref{app:inventory-counts} for these time averages of
$q_t^2$ and $\one_{\{|q_t|<Q\}}$ in terms of the physical inventory
probabilities).

\begin{figure}[tb]
 \centering\includegraphics[width=\linewidth]{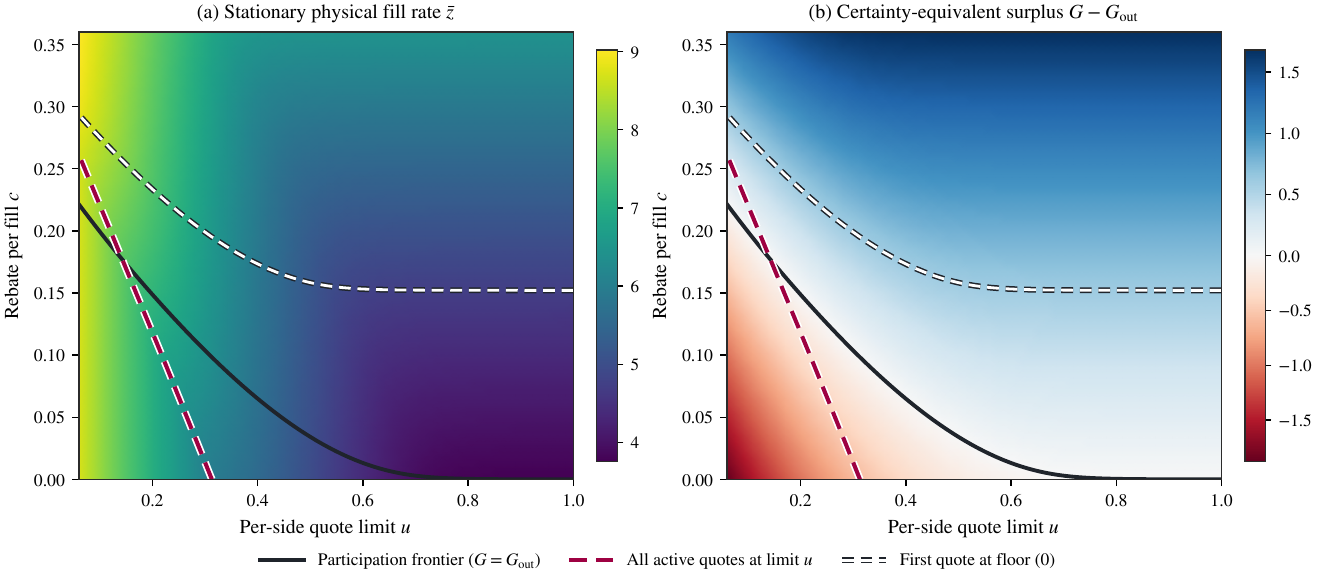}
 \caption{Long-run trading activity and the market maker's value across
 per-side quote limits $u$ and rebates $c$ under the baseline parameters
 ($A=5$, $k=1.5$, $\gamma=0.1$, $\sigma=0.2$, $Q=10$, zero quote floors).
 Panel (a) plots the stationary physical fill rate $\zt$, the expected number
 of fills per unit time. Panel (b) plots the market maker's stationary
 certainty-equivalent surplus per unit time $G-G_{\mathrm{out}}$ relative to an
 outside trading contract with quote band $[0,5]$ and zero rebate. The solid
 black curve is the participation frontier $G=G_{\mathrm{out}}$. In panel (b),
 the color scale is centered at zero on this curve, with blue indicating a positive
 surplus and red a shortfall. Below the crimson dashed line every active quote
 is pinned at $u$, and above the white dashed curve at least one unloading
 quote is at the zero floor.}
 \label{fig:plane}
\end{figure}

Figure~\ref{fig:plane} previews the long-run effect of the two contract terms,
formalized in Section~\ref{sec:ergodic}. Tightening the quote limit $u$ raises
fills per unit time and lowers the market maker's surplus over a wider
zero-rebate trading contract, and the participation frontier marks the rebate
that brings this surplus back to zero. Where $u$ is tight enough to pin every quote at its
limit, a higher rebate raises the market maker's value and the exchange's bill
and leaves fills unchanged. A stipend of equal value then buys the same quotes
and volume, and Sections~\ref{sec:liquidity} to~\ref{sec:credit-examples}
compare the costs of the two payments.

\subsection{How inventory changes a quote}\label{sec:hjb}

Let $\tau=T-t$ denote the remaining time to maturity. The market maker stays
in the contract until $T$, so at time $t$ she values the remaining contract at
the certainty equivalent $\CE_\tau^q(c,u)$, given her current inventory $q$. A fill changes that inventory, and the optimal quote prices this
change. Denote by $w(\tau)$ the vector of scaled log values
$w_q(\tau)=-\gamma\CE_\tau^q(c,u)$. At marked wealth $y$ and inventory $q$,
the market maker's optimal expected utility is
$U\bigl(y+\CE_\tau^q(c,u)\bigr)=-e^{-\gamma y}e^{w_q(\tau)}$, the product of a
wealth term and an inventory term. Each $w_q(\tau)$ is thus the logarithm of
the inventory term and equals $-\gamma$ times the certainty equivalent. Given these values, the unconstrained
optimal quote distance on each active side $i\in\calI(q)$ is $d_q^i(w)$, and
the optimal quote within the band, $\delta_q^i(w)$, is the point of the
permitted interval nearest to it. Writing
$\clip_{[l,u]}x=\min\{u,\max\{l,x\}\}$ for $l\le u$, we have
\begin{equation}\label{eq:projection}
 d_q^i(w)=d_0-c+\frac{w_{q^i}-w_q}{\gamma},\qquad
 \delta_q^i(w)=\clip_{[\ell^i,u^i]}d_q^i(w),\qquad
 d_0=\frac1\gamma\log(1+\gamma/k).
\end{equation}
The unconstrained quote has three parts. The first, $d_0$, is the zero-rebate
baseline markup of \citet{AS2008} and \citet{GLFT2013}, the distance that the
market maker would choose if a fill left the value of the remaining contract
unchanged. The second, $-c$, is the direct effect of the rebate. Since every
fill pays $c$, the market maker accepts a quote closer to the reference price
by exactly $c$ for given values of the remaining contract. The third,
$(w_{q^i}-w_q)/\gamma=\CE_\tau^q(c,u)-\CE_\tau^{q^i}(c,u)$, is the
certainty-equivalent cost of the move from inventory $q$ to $q^i$ that a fill
on side $i$ causes. Whenever a fill lowers the value of the remaining contract
($\CE_\tau^{q^i}<\CE_\tau^q$, so $w_{q^i}>w_q$), the market maker widens her
quote on that side, and she narrows the quote when that value rises. The rebate
also acts indirectly, since it changes these value differences. When
$d_q^i(w)$ lies strictly inside $[\ell^i,u^i]$, the posted quote moves with
both the direct and the indirect channel, and these movements make up the
incentive effect of Section~\ref{sec:intro}. When $d_q^i(w)$ falls outside the
band, the market maker posts the nearest bound, and a small change in the
rebate leaves that quote unchanged. Appendix~\ref{app:value-equations} sets out the
Hamilton--Jacobi--Bellman value system, and Theorem~\ref{thm:finite} (proved
in Appendix~\ref{app:finite}) verifies that \eqref{eq:projection} maximizes
expected utility.

Under these optimal quotes, a fill on side $i\in\calI(q)$ moves inventory
from $q$ to $q^i$ at rate $\lambda_q^i(\tau)=Ae^{-k\delta_q^i(w(\tau))}$.
Thus $q_t$ evolves on $\calQ$ with physical generator $\mathcal L(\tau)$,
acting on any $f:\calQ\to\R$ by
\begin{equation}\label{eq:inventory-generator}
 (\mathcal L(\tau)f)_q
 =\sum_{i\in\calI(q)}\lambda_q^i(\tau)\bigl[f(q^i)-f(q)\bigr].
\end{equation}
When quotes are time-stationary, we drop the argument $\tau$ and write
$\mathcal L$ and $\lambda_q^i$.

\section{How the market maker values rebates and quote limits}\label{sec:participation}

Participation depends on what the two contract terms are worth to the market
maker. We show that the market maker values a marginal rebate by the
utility-weighted number of fills and a looser quote limit by the
utility-weighted shadow value of the limit, so one utility-tilted law prices
both terms. The exchange pays for physical fills, and the gap between the two
fill counts is the valuation effect.

\subsection{The value of an execution to the market maker}\label{sec:tilted-law}

Because the exchange pays the same rebate $c$ on every passive execution, its
expected bill weights all trading paths by their physical probabilities under
$\mathbb P$. A risk-averse market maker, however, has diminishing marginal utility
of terminal wealth, so a rebate received on a path ending in low wealth
carries higher marginal utility than the same rebate received on a path
ending in high wealth. Compare two executions that pay the same cash rebate
$c$. On one path, a bid fill enlarges a long position just before the
reference price drops, leaving the market maker with a terminal loss. On
another, an ask fill unwinds a position at a profit. In certainty-equivalent terms,
the market maker places greater weight on the rebate from the loss-making path
because terminal marginal utility is higher on that path.

To formalize this valuation, fix the quote limits, the rebate, and the
initial inventory $q_0$, and let $\xi_T=Y_T-L(q_T)$ denote terminal wealth
net of the inventory charge under the optimal policy. Normalizing terminal
marginal utility by its physical expectation defines a Radon--Nikodym
density $M_T$ and the associated \emph{utility-tilted probability law}
$\wh{\mathbb P}_T$ on $\mathcal F_T$,
\begin{equation}\label{eq:density}
 M_T=\frac{e^{-\gamma\xi_T}}{\E[e^{-\gamma\xi_T}]},
 \qquad
 \frac{\dd\wh{\mathbb P}_T}{\dd\mathbb P}\bigg|_{\mathcal F_T}=M_T .
\end{equation}
Let $\wh\E_T$ denote expectation under $\wh{\mathbb P}_T$. The weighting
follows the marginal-utility pricing principle
\citep{Davis1997,HugonnierKramkovSchachermayer2005}, and
Theorem~\ref{thm:participation} derives the execution-count identity. The
exchange's expected bill continues to be evaluated under $\mathbb P$. Appendix~\ref{app:model-methods} collects the
finite-horizon value and forward equations under both laws.

\subsection{The rebate required for a tighter quote limit}\label{sec:cap-price}

For any log-value vector $w$, define $m_q^i(w;c,u)=0$ on an unavailable side
$i\notin\calI(q)$ and, on an active side $i\in\calI(q)$,
\[
 m_q^i(w;c,u)=\frac{kAe^{-ku^i}}{\gamma}
 \max\!\left\{e^{\gamma(d_q^i(w)-u^i)}-1,\,0\right\},
\]
where $d_q^i(w)$ is the unconstrained quote distance in \eqref{eq:projection}.
Thus $m_q^i(w;c,u)$ vanishes when
the unconstrained quote satisfies $d_q^i(w)\le u^i$ and is strictly positive
when the upper limit binds ($d_q^i(w)>u^i$).

\begin{theorem}[Value of the rebate and the quote limit]
\label{thm:participation}\label{thm:sens}
Suppose $T>0$, the quote bands satisfy \eqref{eq:bands}, and the terminal
inventory charge $L$ does not depend on the contract or on $\sigma$.
Derivatives at $c=0$ and $\sigma^2=0$, where the parameter cannot decrease,
are taken from the right. Evaluated at the optimal
quotes,
\begin{align}
 \partial_c\CE_T^{q_0}(c,u)&=\wh\E_T Z_T>0, \label{eq:Cc}\\
 \partial_{u^i}\CE_T^{q_0}(c,u)
    &=\wh\E_T\!\int_0^T m_{q_{t-}}^i(w(T-t);c,u)\dd t\geq0, \label{eq:Cu}\\
 \partial_{\sigma^2}\CE_T^{q_0}(c,u)
    &=-\frac{\gamma}{2}\wh\E_T\!\int_0^T q_t^2\dd t\leq0. \label{eq:Csigma}
\end{align}
If a finite rebate secures participation and zero rebate leaves the market maker
strictly below her outside value, the minimum participation rebate $c_T^*(u)$
is the unique positive solution of
$\CE_T^{q_0}(c,u)=\CE_{\mathrm{out},T}^{q_0}$. Under these conditions, for a
fixed outside value, $c_T^*(u)$ is locally continuously differentiable in $u$,
with
\begin{equation}\label{eq:finite-slope}
 \partial_{u^i}c_T^*(u)
   =-\frac{\partial_{u^i}\CE_T^{q_0}(c_T^*(u),u)}
            {\partial_c\CE_T^{q_0}(c_T^*(u),u)}\leq0 .
\end{equation}
\end{theorem}

By the envelope theorem, a marginal increase in the per-fill rebate raises the
market maker's certainty equivalent by the utility-weighted execution count
$\wh\E_T Z_T$, as \eqref{eq:Cc} states. Similarly, \eqref{eq:Cu}
integrates $m_{q_{t-}}^i(w(T-t);c,u)$ over $[0,T]$ under $\wh{\mathbb P}_T$,
identifying $m_q^i$ as the instantaneous shadow value (in
certainty-equivalent units per unit time) of relaxing a binding quote cap
$u^i$ at inventory $q$. Equation~\eqref{eq:Csigma} prices reference-price
variance using utility-weighted squared inventory, penalizing variance more
heavily when large positions coincide with low-wealth paths. In
\eqref{eq:finite-slope}, $-\partial_{u^i}c_T^*(u)$ is the marginal rate of
substitution between the quote limit and the rebate along the participation
frontier, the value of a looser limit relative to the value of a higher
rebate. If the market maker already accepts at $c=0$, the minimum
rebate is zero and may exhibit a kink where the zero-rebate value crosses
$\CE_{\mathrm{out},T}^{q_0}$. Appendix~\ref{app:participation} proves the
theorem and characterizes the directional derivative at that boundary.

The valuation effect compares the utility-weighted fill count in
\eqref{eq:Cc} with the physical count that the exchange pays for, and its sign
depends on how trading volume covaries with marginal utility. Because $\wh\E_T Z_T=\E[M_T Z_T]$ and $\E[M_T]=1$ by
\eqref{eq:density}, writing $\operatorname{Cov}_{\mathbb P}$ for covariance
under $\mathbb P$ gives
\begin{equation}\label{eq:execution-covariance}
 \wh\E_T Z_T-\E Z_T=\operatorname{Cov}_{\mathbb P}(M_T,Z_T).
\end{equation}
Because $M_T\propto e^{-\gamma\xi_T}$ decreases in terminal net wealth
$\xi_T$, the sign of this covariance depends on which paths carry the fills.
When high-volume paths tend to end with higher wealth, $M_T$ and $Z_T$ covary
negatively and $\wh\E_T Z_T<\E Z_T$, so at zero rebate (or under fixed quotes)
a marginal dollar of expected rebate outlay is worth less than a dollar to the
market maker. When high-volume paths end with lower wealth, the inequality
reverses. Under the baseline parameters in \eqref{eq:baseline}
with $T=120$, $u=0.3$, and $c=0$, the forward equations
\eqref{eq:physical-forward} and \eqref{eq:tilted-forward} yield
$\E Z_T=730.46$ versus $\wh\E_T Z_T=699.45$. At $c=0$, differentiating the
expected bill $c\E Z_T$ gives $\partial_c(c\E Z_T)\big|_{c=0}=\E Z_T$ while
$\partial_c\CE_T^{q_0}\big|_{c=0}=\wh\E_T Z_T$, so each initial dollar of
expected rebate outlay raises the market maker's certainty equivalent by
$699.45/730.46\approx0.958$ dollars.

\begin{figure}[tb]
 \centering\includegraphics[width=.90\linewidth]{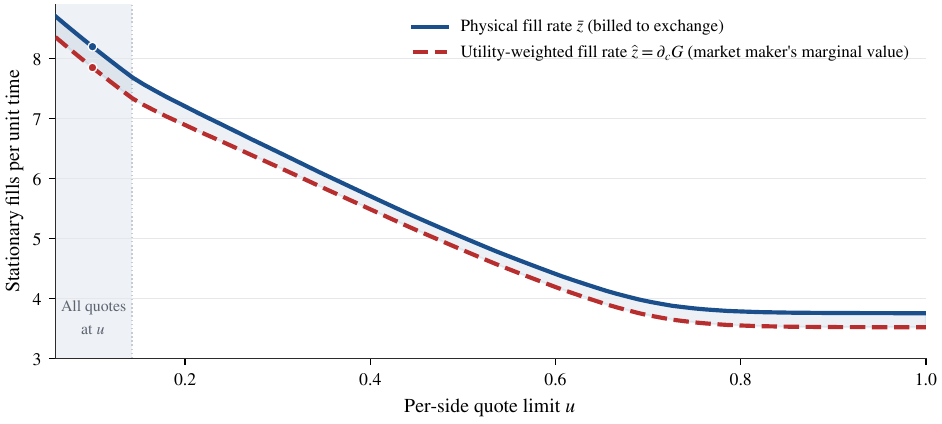}
 \caption{Stationary physical and utility-weighted fill rates along the
 long-run participation frontier under the baseline parameters in
 \eqref{eq:baseline}. At each per-side quote limit $u$, the contract pays the
 minimum per-fill rebate $c_\infty^*(u)$ matching the zero-rebate outside
 contract on
 $[0,5]$. The solid curve plots the physical fill rate $\zt$ billed to the
 exchange, and the dashed curve plots the utility-weighted fill rate
 $\wh z=\partial_c G$, which measures the market maker's marginal
 certainty-equivalent gain per unit of rebate. Shading on the left marks the
 pinned regime ($u\le 0.14$) where every active quote sits at $u$, with
 markers highlighting $u=0.1$ ($\zt=8.197$ versus $\wh z=7.849$).}
 \label{fig:execution-values}
\end{figure}

Figure~\ref{fig:execution-values} shows this wedge along the baseline
long-run participation frontier formalized in Section~\ref{sec:ergodic}, where
$G$ denotes stationary certainty equivalent per unit time, $c_\infty^*(u)$ the
minimum stationary participation rebate, and $\zt$ and $\wh z=\partial_c G$ the
stationary physical and utility-weighted fill rates. In the baseline, the
physical fill rate $\zt$ billed to the exchange (solid) lies above the
utility-weighted rate $\wh z$ that measures the market maker's marginal gain
(dashed) at every quote limit, because fills concentrate on higher-wealth
paths. The gap persists in the shaded pinned regime ($u\le 0.14$), where every
active quote already sits at $u$, so a higher rebate buys no extra volume
($\partial_c\zt=0$) and serves purely as a participation transfer. At $u=0.1$,
a marginal increase in $c$ raises the exchange's bill at rate $\zt=8.197$ and
the market maker's certainty-equivalent rate at only $\wh z=7.849$, so each
expected dollar of added rebate delivers $0.958$ dollars of certainty
equivalent.

The ordering in Figure~\ref{fig:execution-values} is a property of the
baseline. It reverses when high volume coincides with heavy inventory losses.
When the market maker quotes aggressively to unwind large positions, for
example, rebates pay out mainly in high-marginal-utility states and share
risk. Since \eqref{eq:interior-tilt}
(Corollary~\ref{cor:interior-tilt}\textup{(i)} in
Appendix~\ref{sec:interior-benchmark}) gives $\wh z=k\zt/(k+\gamma)<\zt$
whenever every stationary quote is interior,
such a reversal requires a binding quote bound. With $A=1$, $k=1.5$,
$\gamma=0.2$, $\sigma=0.2$, $Q=20$, quote band $[0,0.8]$, and $c=0$, the
stationary utility-weighted rate ($0.909$) exceeds the stationary physical
fill rate ($0.794$), so each dollar of expected outlay delivers about $1.15$
dollars of certainty equivalent. The utility-weighted law places nearly all of
its stationary mass on large inventories that the physical law rarely visits,
so from a flat start this ordering emerges only in long contracts. When quotes
are pinned, the sign of $\int_0^{c_\infty^*(u)}\{\zt(s,u)-\wh z(s,u)\}\dd s$
decides which
payment costs the exchange less (Section~\ref{sec:liquidity}).

\FloatBarrier

\section{The participation that a rebate can buy}\label{sec:ergodic}

Section~\ref{sec:participation} valued a small increase in the rebate and a
small relaxation of a quote limit over a contract of fixed maturity. This
section studies contracts whose maturity grows without bound and derives the
most value that a rebate can deliver.
Over long horizons, the market maker's certainty equivalent per unit time converges
to a stationary rate independent of initial inventory. Passive per-fill pay
nevertheless faces a structural limit. Whenever inventory hits $\pm Q$, the
market maker can post only the quote that reduces her position, and a floor on
quote distance bounds how fast an offsetting order can arrive. Because the
market maker bears peak price risk and collects no rebate while waiting for that
fill, per-fill compensation has a strict value ceiling regardless of how
large a rebate the exchange offers. Section~\ref{sec:long-horizon} derives the
stationary price of participation, Section~\ref{sec:saturation} derives the
ceiling, and Section~\ref{sec:saturation-rate} shows what large rebates buy
near the ceiling and how a fixed maturity changes the answer.
Appendix~\ref{app:proofs} proves the results of this section.

\subsection{The price of participation over a long horizon}\label{sec:long-horizon}

We show that a long contract has a stationary price of
participation and identify what that price depends on. The market maker's
value grows at a constant rate per unit time that does not depend on the
initial inventory $q_0$ or the terminal charge $L$, so the participation
rebate settles at a stationary value. As in Section~\ref{sec:participation},
the market maker values a marginal rebate at a utility-weighted fill rate and
a marginal relaxation of a quote limit at a utility-weighted average of its
shadow values, and the negative of the ratio of the two gives the slope of the
stationary participation frontier. When the stationary participation rebate is
positive and finite, a contract of finite maturity $T$ differs from the
stationary contract by a one-time adjustment, which shifts the required rebate
by a term of order $1/T$.

Let $G(c,u)=\lim_{T\to\infty}\CE_T^q(c,u)/T$ denote the market maker's
long-run certainty equivalent per unit time, which is identical across starting
inventories $q$ and terminal charges $L$. Denote by $G_{\mathrm{out}}$ the corresponding value of an
outside trading contract. The minimum stationary participation rebate is
\begin{equation}\label{eq:ergodic-frontier}
 c_\infty^*(u)=\inf\{c\geq0:G(c,u)\geq G_{\mathrm{out}}\},
 \qquad \inf\varnothing=+\infty .
\end{equation}
For finite quote bands, Theorem~\ref{thm:ergodic} in
Appendix~\ref{app:stationary-sensitivities} shows that the relative scaled
log values converge to a stationary vector $w^\infty$ with entries
$w_q^\infty=\lim_{\tau\to\infty}[w_q(\tau)-w_0(\tau)]$. At inventory $q$,
the market maker posts stationary quote distances $\delta_q^i=\delta_q^i(w^\infty)$
from \eqref{eq:projection}, generating physical and utility-tilted arrival
rates
\[
 \lambda_q^i=Ae^{-k\delta_q^i},\qquad
 \wh\lambda_q^i=\lambda_q^i
   \exp\!\left[-\gamma(\delta_q^i+c)+w_{q^i}^\infty-w_q^\infty\right]
\]
on each available side $i\in\calI(q)$. Let $\wh\pi_q$ denote the stationary
probability of inventory $q$ under the tilted rates, normalized to sum to
one and determined by detailed balance
$\wh\pi_q\wh\lambda_q^b=\wh\pi_{q+1}\wh\lambda_{q+1}^a$ for $-Q\le q<Q$, and let
$\pi_q$ denote the corresponding stationary probability under the physical
rates $\lambda_q^i$.
Write $\zt(c,u)$ for mean physical fills per unit time in stationarity and
$\wh z(c,u)$ for the corresponding utility-weighted rate.
Theorem~\ref{thm:ergodic}\textup{(iii)}, proved in
Appendix~\ref{app:contraction}, shows that $G_c=\partial_c G$ (taken from the
right at $c=0$) and $G_{u^i}=\partial_{u^i}G$ satisfy
\begin{equation}\label{eq:tilted-fill-rate}
 G_c(c,u)=\wh z(c,u)
   =\sum_q\wh\pi_q\sum_{i\in\calI(q)}\wh\lambda_q^i>0,\quad
 G_{u^i}(c,u)=\sum_{q:\,i\in\calI(q)}\wh\pi_q m_q^i(w^\infty;c,u)\geq0.
\end{equation}
Equation~\eqref{eq:tilted-fill-rate} is the long-run counterpart of
Theorem~\ref{thm:participation}. One more unit of rebate per fill raises the
market maker's long-run value at the utility-weighted fill rate $\wh z$,
whereas the exchange pays it on the physical fill rate $\zt$. Relaxing the
limit on side $i$ raises that value at a rate equal to the utility-weighted
average of the shadow values $m_q^i$ of Section~\ref{sec:participation}, which
are positive only at inventories where the limit binds.
Because $G$ increases strictly with $c$, any positive finite participation
rebate $c_\infty^*(u)$ matches $G_{\mathrm{out}}$ with equality, while
$c_\infty^*(u)=0$ whenever $G(0,u)\geq G_{\mathrm{out}}$. As an interior
benchmark, when every stationary quote lies strictly inside its band,
first-order optimality implies $\wh z(c,u)=\frac{k}{k+\gamma}\zt(c,u)<\zt(c,u)$
(Corollary~\ref{cor:interior-tilt}\textup{(i)} in
Appendix~\ref{sec:interior-benchmark}). Even when quote bounds never bind, the
valuation effect remains. Risk aversion discounts the market maker's marginal
valuation of a rebate to a fraction $k/(k+\gamma)$ of the physical fill rate
billed to the exchange.

Hold $G_{\mathrm{out}}$ fixed, and under a common upper limit $u^a=u^b=u$
write $G_u=G_{u^a}+G_{u^b}$. On any region where $0<c_\infty^*(u)<\infty$,
Corollary~\ref{cor:root} in Appendix~\ref{app:stationary-sensitivities},
proved in Appendix~\ref{app:ergodic-corollaries}, gives at
$c=c_\infty^*(u)$
\begin{equation}\label{eq:ergodic-slope}
 \partial_{u^i}c_\infty^*(u)=-\frac{G_{u^i}}{G_c},
 \qquad
 \frac{\dd c_\infty^*(u)}{\dd u}=-\frac{G_u}{G_c}\quad(u^a=u^b=u).
\end{equation}
Both slopes are nonpositive. Each is the negative of the ratio of the value of
relaxing a limit to the value of one more unit of rebate per fill. Its absolute
value prices a quote limit in units of rebate per fill and tells the exchange
how much rebate per fill it saves when it relaxes the limit while keeping the
market maker at her outside value.

Per-side limits also price directional asymmetries that a cap only on the
total bid--ask spread would miss. Compare two contracts offered to the baseline
market maker in \eqref{eq:baseline}, a symmetric band capping both quotes at
$0.30$ from the reference price and an asymmetric band capping the ask at
$0.20$ while allowing the bid up to $0.40$. Although both contracts bound
the displayed spread at $0.60$ whenever both sides are active, the tighter
ask forces the market maker to sell more aggressively, shifting mean physical
inventory from $0$ to $-1.26$ units and raising the required participation
rebate from $0.1036$ to $0.1362$ (Table~\ref{tab:side-prices}). Because a
short position makes the market maker seek wider asks to deter further selling while
voluntarily narrowing bids to buy back inventory, the tight ask cap binds
frequently whereas the loose bid cap stays nearly slack. Under the asymmetric
band and to first order, widening $u^a$ by $0.01$ lowers the required rebate
by about $0.0048$ per fill, compared with $0.000075$ from widening $u^b$ by
$0.01$.

\begin{table}[tb]
 \centering\small
 \begin{tabular}{@{}rrrrrr@{}}
\toprule
Ask limit & Bid limit & Rebate & Mean inventory & Ask slope & Bid slope\\
\midrule
0.30 & 0.30 & 0.1036 & 0.000 & $-$0.2108 & $-$0.2108\\
0.20 & 0.40 & 0.1362 & $-$1.258 & $-$0.4813 & $-$0.0075\\
\bottomrule
\end{tabular}

 \caption{Two contracts with the same maximum displayed spread
 $u^a+u^b=0.60$, a symmetric band with ask and bid limits $0.30$ and an
 asymmetric band with ask limit $0.20$ and bid limit $0.40$.
 Both use the baseline parameters, a zero quote floor, and the same
 zero-rebate outside trading contract with band $[0,5]$. The rebate is paid
 per fill, and mean
 inventory is computed under the physical stationary distribution. The final
 two columns report the change in the minimum rebate per unit relaxation of
 the indicated limit, holding the other limit fixed.}
 \label{tab:side-prices}
\end{table}

When $c_\infty^*(u)$ is positive and finite and the outside option admits the
expansion below, initial inventory $q=q_0$ and the terminal charge $L$ shift
the required rebate of a contract of finite maturity $T$ relative to
$c_\infty^*(u)$ by an $O(T^{-1})$ term. Denote by $O(g)$ a quantity bounded in magnitude by a
constant multiple of $|g|$ in the stated limit, and by $o(g)$ one whose
ratio to $g$ vanishes. Appendix~\ref{app:contraction} shows that
$\partial_\tau\CE_\tau^0(c,u)-G(c,u)=O(e^{-\kappa\tau})$ for some $\kappa>0$.
Because this gap decays exponentially, the difference between the value of a
contract that starts flat and its long-run growth $TG(c,u)$ converges as the
maturity grows. Its limit, the flat-start transient offset
(see \eqref{eq:b-definition}),
\[
 B^0(c,u)=-L(0)+\int_0^\infty\{\partial_\tau\CE_\tau^0(c,u)-G(c,u)\}\dd\tau,
\]
is the one-time value that the terminal charge and the transition to the
stationary regime add to a contract that starts with zero inventory. We obtain
\begin{equation}\label{eq:CE-expansion}
 \CE_T^q(c,u)=T G(c,u)+B^q(c,u)+O(e^{-\kappa T}),\qquad
 B^q(c,u)=B^0(c,u)-\frac{w_q^\infty}{\gamma}.
\end{equation}
Equation~\eqref{eq:CE-expansion} gives the long-run expansion of the
certainty equivalent. It separates the finite-horizon value into the
accumulated stationary value $T G(c,u)$ plus a one-time adjustment $B^q(c,u)$ that
combines the terminal-charge transition integral $B^0(c,u)$ (independent of
$q$) with the stationary relative value $-w_q^\infty/\gamma$ of starting at
inventory $q$ (independent of $L$). When the outside option
admits a corresponding expansion
$\CE_{\mathrm{out},T}^q=T G_{\mathrm{out}}+B_{\mathrm{out}}^q+o(1)$ at the
same initial inventory $q$, Corollary~\ref{cor:root} (proved in
Appendix~\ref{app:ergodic-corollaries}) shows that any positive finite
stationary participation rebate $c^*=c_\infty^*(u)$ satisfies
\begin{equation}\label{eq:root-expansion}
 c_T^*(u)-c^*=
 \frac{B_{\mathrm{out}}^q-B^q(c^*,u)}{T G_c(c^*,u)}+o(T^{-1}).
\end{equation}
In words, the rebate adjustment $c_T^*-c^*$, earned on the $T\wh z$
utility-weighted fills of the contract, offsets the one-time value difference
$B_{\mathrm{out}}^q-B^q$ between the two contracts. Because the leading
correction in \eqref{eq:root-expansion} is divided by $G_c=\wh z$, it can
remain large at long maturities when the utility-weighted fill rate is small,
as it is near the ceiling of Section~\ref{sec:saturation} even though physical
fills are frequent. In the credit calibrations of
Section~\ref{sec:credit-examples}, the required rebate stays far from its
stationary value at every maturity of Table~\ref{tab:horizon-offsets}, up to
$18.5$ days. Initial positions and terminal inventory charges can also reverse
the direction from which $c_T^*(u)$ approaches $c^*$ in
\eqref{eq:root-expansion}. In the baseline specification at $u=0.3$ and
$T=120$, starting flat with $L=0$ gives $c_T^*=0.10257$, below
$c^*=0.10364$. Starting at $q_0=8$ under the quadratic terminal charge
$L(q)=0.02q^2$, shared by both contracts, gives $c_T^*=0.10427$, above $c^*$,
since the large position hurts the market maker more under the tight cap than
under the outside band $[0,5]$, where she can widen her quotes to deter
unwanted fills. We next ask how high the stationary
value $G$ can rise as the rebate grows.

\subsection{The highest value a rebate can deliver}\label{sec:saturation}

Suppose both sides share a common quote floor $\ell$. Let
$\lambda_\ell=Ae^{-k\ell}$ denote the fastest attainable passive fill rate on
a single side, $n_q=|\calI(q)|$ the number of active sides at inventory $q$,
and $a_q=\gamma^2\sigma^2q^2/2$ the local price-risk cost in the
exponential-utility equation. At the inventory boundaries $q=\pm Q$, only
one side is active ($n_Q=1$) while price-risk exposure $a_Q$ is largest.

\begin{proposition}[Participation ceilings]\label{prop:saturation}
Suppose both sides share the quote floor $\ell$. For finite upper limits
$u^a,u^b>\ell$, fixed terminal charge $L$, and initial inventory $q$, define
the stationary value ceiling $U_\ell$ and the maturity-$T$ ceiling
$U_{\ell,T}^q$ by
\begin{equation}\label{eq:saturation-endpoint}
 U_\ell=\frac{\lambda_\ell-a_Q}{\gamma},\qquad
 U_{\ell,T}^q=\frac{T(n_q\lambda_\ell-a_q)}{\gamma}-L(q).
\end{equation}
\begin{enumerate}[label=\textup{(\roman*)}]
\item As the constant rebate $c$ ranges over $[0,\infty)$, $G(c,u)$ and
$\CE_T^q(c,u)$ increase strictly and continuously, with attainable ranges
\begin{align}
 \{G(c,u):c\ge0\}&=[G(0,u),U_\ell),\label{eq:stationary-saturation}\\
 \{\CE_T^q(c,u):c\ge0\}&=[\CE_T^q(0,u),U_{\ell,T}^q),
 \qquad T>0.\label{eq:finite-saturation}
\end{align}
\item A finite constant rebate secures participation if and only if the
reservation value lies strictly below the applicable ceiling in \textup{(i)},
$U_\ell$ in the long run and $U_{\ell,T}^q$ at maturity $T$. An outside trading
contract with the same floor and position limit, finite quote limits, and any
finite rebate meets this condition, where at fixed maturity the two contracts
also share the horizon, the initial inventory, and the terminal charge.
\item Keep the market maker's information and admissible quotes fixed, and let a
rebate schedule pay a total $R_T$ over $[0,T]$ satisfying $0\le R_T\le b_{\max}Z_T$
pathwise under every admissible policy, where the finite cap $b_{\max}$ does not
depend on $T$ (including bounded volume tiers and inventory- and side-dependent
rebates $b_q^i\in[0,b_{\max}]$). Then the market maker's certainty equivalent lies
strictly below $U_{\ell,T}^q$ at every maturity $T>0$, and its limit superior
per unit time as $T\to\infty$ lies strictly below $U_\ell$. Both ceilings are
sharp as $b_{\max}$ ranges over $(0,\infty)$.
\end{enumerate}
\end{proposition}

Appendix~\ref{app:saturation} proves Proposition~\ref{prop:saturation}. Even
when the market maker quotes as aggressively as permitted ($\delta=\ell$, with
arrival rate $\lambda_\ell$ per active side), the probability that no order
arrives over $[0,T]$ is at least $e^{-n_q\lambda_\ell T}>0$. When zero trades
occur, per-fill rebates pay $c Z_T=0$ regardless of how large $c$ is, leaving
the market maker uncompensated while holding inventory $q$ against price moves
through maturity. Over a long horizon, inventory repeatedly hits the position
limits $|q|=Q$, where only the single unloading side is active ($n_Q=1$) and
price risk $a_Q$ is at its peak, fixing the stationary ceiling $U_\ell$. For
any interior starting position $|q|<Q$, where both sides are active ($n_q=2$)
and $a_q\le a_Q$, the per-unit-time finite-horizon ceiling $U_{\ell,T}^q/T$
converges to $(2\lambda_\ell-a_q)/\gamma>U_\ell$ as $T\to\infty$. The order
in which the rebate and the maturity grow therefore matters. Raising $c$
first at fixed $T$ makes even one fill enough to offset risk, whereas
lengthening $T$ first at fixed $c$ eventually exposes the market maker to the
one-sided boundary $\pm Q$.

Parts~\textup{(ii)} and~\textup{(iii)} of Proposition~\ref{prop:saturation}
have direct consequences for contract design. Since the upper limits $u$ do
not enter $U_\ell$ or $U_{\ell,T}^q$, part~\textup{(ii)} implies that a
sufficiently large finite rebate always secures participation against looser
quoting in the same model, even when $U_\ell<0$ rules out matching cash. The
same holds at a fixed maturity when the two contracts share the maturity, the
initial inventory, and the terminal charge. By part~\textup{(iii)}, replacing
a flat rebate with more complicated forms such as volume tiers or
inventory- and side-dependent rebates cannot lift either ceiling, since payout
never exceeds that of the constant rebate $b_{\max}$ and still vanishes when
no order arrives.

A reservation value at or above the ceiling therefore calls for a fixed
payment. Let
$G_{\mathrm{res}}\ge G_{\mathrm{out}}$ denote the market maker's long-run
reservation rate, the best long-run value available to her outside the
contract, which \eqref{eq:exit-reservation} specifies when holding cash is
also available. If $G_{\mathrm{res}}\ge U_\ell$ and the market maker
trades only through passive quotes, no bounded per-fill schedule secures
participation, and the exchange must add a guaranteed stipend of more than
$G_{\mathrm{res}}-U_\ell$ per unit time, whatever rebate it pays. A constant
rebate $c$ lowers the required stipend $G_{\mathrm{res}}-G(c,u)$ toward this
bound as $c$ grows, but the exchange then also pays $c$ on every fill. In this
regime the stipend secures participation, and a larger rebate buys an ever
smaller saving on the stipend at a growing cost per fill.

\subsection{Rebates near the ceiling and the option to hold cash}
\label{sec:saturation-rate}\label{sec:horizon-saturation}

Proposition~\ref{prop:saturation} shows that per-fill rebates cannot push
the market maker's value past $U_\ell$ in stationarity or $U_{\ell,T}^q$ at maturity $T$.
We now compare what large rebates buy, and how much participation costs, across
long-run and fixed-maturity contracts. Denote by $\lambda_d=Ae^{-kd}$ the
arrival rate at distance $d$, let $\Delta_Q=a_Q-a_{Q-1}$ denote the drop in the
price-risk cost when a fill moves inventory one unit inward from $\pm Q$, and
define
\begin{equation}\label{eq:saturation-constant}
 \mathcal K(d)=\frac{\lambda_\ell e^{-\gamma\ell}
                       \lambda_d e^{-\gamma d}}{\Delta_Q+\lambda_d}.
\end{equation}

\begin{theorem}[The value of a large rebate]\label{thm:saturation-rate}
Suppose $Q\ge2$, both sides share the floor $\ell$, and $u^a,u^b>\ell$
are finite, with $u_*=\min(u^a,u^b)$.
\begin{enumerate}[label=\textup{(\roman*)}]
\item As $c\to\infty$,
\begin{equation}\label{eq:saturation-rate}
 U_\ell-G(c,u)=\frac{\mathcal K(u_*)}{\gamma}e^{-2\gamma c}
               \{1+O(e^{-2\gamma c})\}.
\end{equation}
\item Under a common upper limit $u^a=u^b=u$, as $c\to\infty$, we have
$\wh z(c,u)\sim2\gamma\{U_\ell-G(c,u)\}$ (where $\sim$ denotes unit asymptotic
ratio) and $\wh\pi_{-Q}+\wh\pi_Q\to1$.
\item Under that common upper limit, the physical fill rate converges to
a strictly positive limit $\zt_\infty(u)=\lim_{c\to\infty}\zt(c,u)>0$, and
for all sufficiently large $c$ every inventory-reducing quote sits at $\ell$
while every inventory-increasing quote at $1\le |q|\le Q-1$ sits at $u$.
\end{enumerate}
\end{theorem}

\begin{corollary}[Price of a reservation rate near the ceiling]\label{cor:near-ceiling}
Under the assumptions of Theorem~\ref{thm:saturation-rate}, hold the quote
limits fixed and let $D=U_\ell-G_{\mathrm{out}}\downarrow0$. Then
\begin{equation}\label{eq:near-ceiling-rebate}
 c_\infty^*(u)=\frac{1}{2\gamma}
           \log\frac{\mathcal K(u_*)}{\gamma D}+O(D).
\end{equation}
\end{corollary}

Together, Theorem~\ref{thm:saturation-rate} and
Corollary~\ref{cor:near-ceiling} show why per-fill rebates break down near the
stationary ceiling, where the valuation effect dominates and the incentive
effect fades. As $c$ grows, utility-tilted weight concentrates on the
full-inventory boundaries ($\wh\pi_{-Q}+\wh\pi_Q\to1$), where the market maker earns
no rebate until an offsetting order arrives, and under the utility-tilted law
that arrival rate vanishes. Extra rebates pay out on
paths where fills occur and marginal utility is already negligible, driving
both $U_\ell-G(c,u)$ and $\wh z(c,u)=G_c(c,u)$ to zero at rate $e^{-2\gamma c}$.
Under a common cap $u$, fear of reaching $\pm Q$ keeps every accumulating
quote at
$1\le |q|\le Q-1$ pinned against the cap $u$ while unloading quotes sit at
$\ell$ (in Figure~\ref{fig:plane}, the first unloading quote reaches the zero
floor on the white dashed curve), so raising $c$ further leaves
nonzero-inventory spreads unchanged while
the physical fill rate approaches the finite limit $\zt_\infty(u)>0$. Consequently, when an outside option
lies at a small gap $D$ below $U_\ell$ (as when a looser quoting contract
shares the same boundary bottleneck in Section~\ref{sec:credit-examples}),
halving $D$ adds approximately $(\log 2)/(2\gamma)$ to the rebate on every fill and sends the
exchange's bill $c_\infty^*(u)\zt(c_\infty^*(u),u)\sim\zt_\infty(u)c_\infty^*(u)$
to infinity as $\log(1/D)$, whereas an equal-value fixed stipend costs at most
$U_\ell-G(0,u)$ (Section~\ref{sec:compensation-form}). Moreover,
\eqref{eq:near-ceiling-rebate} depends on the caps to first order only through
the tighter limit $u_*=\min(u^a,u^b)$, so relaxing the looser side saves almost
nothing near the ceiling. Appendix~\ref{app:saturation-rate} proves both
results via Lemma~\ref{lem:side-value}, with explicit formulas for $\wh z$,
$\zt_\infty(u)$, and the limiting slopes in
Corollary~\ref{cor:interior-tilt}\textup{(ii)}--\textup{(iii)}
(\eqref{eq:saturation-tilt}--\eqref{eq:near-ceiling-slopes}).

Table~\ref{tab:ceiling-capacity} illustrates how per-fill rebates break down as
the market maker's outside value approaches the ceiling $U_\ell$. As inventory
capacity $Q$ expands under a common tight quote limit, peak boundary risk $a_Q$
grows, pulling the ceiling $U_\ell$ downward and squeezing its gap above the
zero-rebate outside trading contract almost to zero. As the outside value
approaches the ceiling, the required per-fill rebate escalates sharply even
though physical trading volume barely moves. Once $U_\ell$ drops below zero at large
capacity, no finite stationary rebate can match holding cash. Behind this cost
surge lies the valuation effect, visible as a sharp split between physical and
utility-weighted inventory exposure. At high capacity the market maker
physically reaches the full-inventory boundaries only rarely, yet those rare
boundary states carry nearly all of the utility-tilted probability $\wh\pi$
because marginal utility spikes when large positions suffer adverse price
moves.

\begin{table}[tb]
 \centering\small
 \begin{tabular}{@{}rrrrrrr@{}}
\toprule
$Q$ & Ceiling $U_\ell$ & Gap $U_\ell-G_{\mathrm{out}}$ & Rebate $c_\infty^*$ & Fills $\bar z$ & $\pi_{-Q}+\pi_Q$ & $\widehat\pi_{-Q}+\widehat\pi_Q$\\
\midrule
3 & 4.55 & 4.3869 & 0.275 & 0.710 & 14.70\% & 18.59\%\\
5 & 3.75 & 3.5868 & 0.579 & 0.759 & 5.08\% & 21.26\%\\
8 & 1.80 & 1.6368 & 4.053 & 0.774 & 1.24\% & 65.61\%\\
12 & $-$2.20 & 0.0073 & 30.987 & 0.778 & 0.20\% & 99.83\%\\
\bottomrule
\end{tabular}

 \caption{Approaching the stationary ceiling as inventory capacity $Q$ expands
 ($A=0.5$, $k=1.5$, $\gamma=0.1$, $\sigma=1$, zero quote floor). At each $Q$,
 the proposed contract imposes per-side quote limit $u=0.3$ and is benchmarked
 against a zero-rebate outside trading contract with limit $5$ and the same
 capacity $Q$. The final two columns report full-inventory probability $\pi_{-Q}+\pi_Q$ under
 the physical stationary distribution $\pi$ and $\wh\pi_{-Q}+\wh\pi_Q$ under the
 utility-tilted stationary distribution $\wh\pi$. The ceiling and the gap are
 certainty-equivalent rates per unit time, and the rebate is per fill. The fill
 rate and the boundary probabilities are evaluated at the minimum participation
 rebate.}
 \label{tab:ceiling-capacity}
\end{table}

At a fixed maturity $T>0$, finite remaining duration caps cumulative price
exposure and reverses how the market maker responds to a large rebate.

\begin{proposition}[A large rebate at fixed maturity]\label{prop:finite-saturation-rate}
Fix $T>0$, $Q\ge1$, initial inventory $q$, terminal charge $L$, a common
floor $\ell$, and finite upper limits $u^a,u^b>\ell$. For all sufficiently
large $c$, the market maker quotes at $\ell$ on every available side until
maturity, and $C_{q,T}=\lim_{c\to\infty} e^{\gamma c}\{U_{\ell,T}^q-\CE_T^q(c,u)\}$
is positive and finite, so that
\begin{equation}\label{eq:finite-saturation-gap}
 U_{\ell,T}^q-\CE_T^q(c,u)=C_{q,T}e^{-\gamma c}+O(e^{-2\gamma c}),
\end{equation}
with marginal rebate value $\partial_c\CE_T^q(c,u)\sim\gamma C_{q,T}e^{-\gamma c}$.
\end{proposition}

Unlike the stationary regime of Theorem~\ref{thm:saturation-rate}\textup{(iii)},
where accumulating quotes stay defensively pinned at $u$, at fixed maturity $T$
the incentive effect pushes every available quote to the floor $\ell$, since a
sufficiently large rebate induces the market maker to quote aggressively to
capture fills before maturity. The valuation effect again dominates, since
$\partial_c\CE_T^q(c,u)\to0$ although every quote sits at the floor. Because
even a single fill escapes the zero-trade outcome, the ceiling gap shrinks at
rate $e^{-\gamma c}$, whose exponent is half that of the stationary rate
$e^{-2\gamma c}$, and halving a small gap adds
roughly $(\log 2)/\gamma$ to the required rebate
(Appendix~\ref{app:horizon-saturation} gives the explicit integral formula
\eqref{eq:finite-saturation-coefficient} for $C_{q,T}$).

This contrast between fixed and infinite horizons determines participation when
a market maker starting flat ($q_0=0$, $L(0)=0$) can either accept an outside trading
contract worth $G_{\mathrm{out}}$ per unit time or stay out and hold cash for
zero return, giving stationary reservation rate
\begin{equation}\label{eq:exit-reservation}
 G_{\mathrm{res}}=\max\{G_{\mathrm{out}},0\}.
\end{equation}
Whenever $a_Q\ge\lambda_\ell$, the ceiling satisfies
$U_\ell\le0\le G_{\mathrm{res}}$, so no bounded per-fill rebate schedule can
attain $G_{\mathrm{res}}$ in the long run. At every fixed finite maturity $T>0$, however, a flat market maker's ceiling is
$U_{\ell,T}^0=2T\lambda_\ell/\gamma>0$, so a sufficiently large finite rebate
always secures maturity-$T$ participation against cash. The two statements are
reconciled because the required rebate grows without bound as the maturity
increases.

\begin{corollary}[The price of participation against cash]\label{cor:exit-linear}
Under the quote bounds of Proposition~\ref{prop:finite-saturation-rate},
suppose the market maker starts flat with $L(0)=0$ and $U_\ell<0$. Then the minimum
per-fill rebate matching cash,
$c^*_{T,\mathrm{exit}}(u)=\inf\{c\ge0:\CE_T^0(c,u)\ge0\}$, grows linearly
with contract maturity,
\begin{equation}\label{eq:exit-linear}
 \lim_{T\to\infty}\frac{c^*_{T,\mathrm{exit}}(u)}{T}
       =-\frac{U_\ell}{Q}=\frac{a_Q-\lambda_\ell}{\gamma Q}.
\end{equation}
\end{corollary}

Here $Q$ measures the initial inventory buffer between a flat start and the
boundaries $\pm Q$. Reaching full inventory requires at least $Q$ fills, whose
rebates cushion the market maker over short horizons. When $U_\ell<0$, however,
boundary risk accumulates proportionally to $T$ while that buffer stays fixed
at $Q$ trades, forcing the exchange to scale the per-fill rebate rate itself
linearly with maturity ($c=bT$ for $b>0$ in \eqref{eq:exit-joint-limit}, proved
in Appendix~\ref{app:horizon-saturation}). High-risk passive markets can therefore match cash at any fixed finite maturity
by setting $c$ high enough, yet no single finite rebate can sustain stationary participation without fixed
stipends or active position unwinding (Section~\ref{sec:credit-examples}).

\section{What the exchange pays under rebates and stipends}\label{sec:liquidity}\label{sec:compensation-form}

Section~\ref{sec:participation} priced participation under the finite-horizon
utility-tilted law, and Section~\ref{sec:ergodic} derived its stationary
counterpart $\wh\pi$. The exchange's payments and the trading activity that a
contract generates are governed by the physical stationary distribution
$\pi=(\pi_q)_{q\in\calQ}$, where $\pi_q$ is the long-run fraction of time spent
at inventory $q$. Normalized to sum to one, $\pi$ solves detailed balance
$\pi_q\lambda_q^b=\pi_{q+1}\lambda_{q+1}^a$ for $-Q\le q<Q$ (\eqref{eq:pi} in
Appendix~\ref{app:turnover-methods}), yielding the stationary fill rate, mean
squared inventory, and the fraction of time both sides are quoted (since at
$\pm Q$ the outward quote is withdrawn), given by
\begin{equation}\label{eq:outcomes}
 \zt=\sum_{q\in\calQ}\pi_q\sum_{i\in\calI(q)}\lambda_q^i,\qquad
 \E_\pi q^2=\sum_{q\in\calQ}\pi_q q^2,\qquad
 1-\pi_{-Q}-\pi_Q=\sum_{|q|<Q}\pi_q ,
\end{equation}
along with expected rebate outlay $c\zt$ per unit time (writing
$\E_p f(q)=\sum_{q\in\calQ}p_q f(q)$ for any distribution $p$ on $\calQ$).
Proposition~\ref{prop:physical-limit} in Appendix~\ref{app:turnover-methods}
(proved in Appendix~\ref{app:physical-limit}) shows that finite-horizon expected
fills per unit time, time-averaged squared
inventory, and two-sided quoting time converge to their stationary values in
\eqref{eq:outcomes} at rate $O(T^{-1})$.

These physical benchmarks underpin our contract comparisons below and in
Sections~\ref{sec:numerics} and~\ref{sec:credit-examples} (with stationary
formulas in Appendix~\ref{app:contract-technical} and proofs in
Appendix~\ref{app:contract-proofs}). At a given quote limit, we compare the
rebate bill $c\zt$ against an equal-value fixed stipend, showing that both
instruments generate identical physical outcomes \eqref{eq:outcomes} whenever
quote bounds pin optimal quotes. At a target fill rate $\zt$, we compare tight
quote limits against wide-band rebates paired with fixed transfers, where
matching $\zt$ still leaves inventory risk $\E_\pi q^2$ and two-sided quoting
time $1-\pi_{-Q}-\pi_Q$ different.

Under exponential utility, a deterministic transfer at rate $\zeta$ shifts the
market maker's certainty-equivalent rate one-for-one without altering her optimal
quotes. Under a per-fill rebate at a fixed common limit $u$, raising the rebate
from $0$ to $c$ increases the market maker's certainty-equivalent rate by
\begin{equation}\label{eq:global-value}
 G(c,u)-G(0,u)=\int_0^c\wh z(s,u)\dd s ,
\end{equation}
while costing the exchange $c\zt(c,u)$ per unit time and potentially narrowing
interior quotes. Fixed transfers and per-fill rebates can therefore serve as
substitutes at a prescribed quote limit $u$, where a stipend
$\zeta=G(c,u)-G(0,u)$ at zero rebate delivers the same stationary value as $c$,
or as complements when rebates stimulate volume and $\zeta$ adjusts the
market maker's net surplus.

In particular, at a positive finite stationary participation rebate
$c^*=c_\infty^*(u)>0$, paying a pure stipend of $G_{\mathrm{out}}-G(0,u)$
also secures participation at the same limit $u$.
Proposition~\ref{prop:compensation-form} compares the two contracts through the
exchange's net outlay $\Pi(c,u)$ when a rebate $c$ comes with the fixed
transfer that leaves the market maker at her outside value. This outlay equals
the rebate bill $c^*\zt(c^*,u)$ at $c=c^*$ and the stipend at $c=0$.

\begin{proposition}[Cost of per-fill pay]\label{prop:compensation-form}
Under finite quote bands \eqref{eq:bands} with a common upper limit $u$, write
$\wh z=G_c$, and let $\Pi(c,u)=c\zt(c,u)+G_{\mathrm{out}}-G(c,u)$.
\begin{enumerate}[label=\textup{(\roman*)}]
\item For every $c\ge0$, \eqref{eq:global-value} holds, and $\zt(\cdot,u)$ is
locally Lipschitz with almost-everywhere derivative $\zt_c$. At any positive
finite participation rebate $c^*=c_\infty^*(u)$, the rebate bill and the stipend
$G_{\mathrm{out}}-G(0,u)$ satisfy
\begin{align}
 &c^*\zt(c^*,u)-\{G_{\mathrm{out}}-G(0,u)\}\nonumber\\
 &\qquad=\int_0^{c^*}\{\zt(s,u)-\wh z(s,u)\}\dd s
          +\int_0^{c^*}s\,\zt_c(s,u)\dd s ,
 \label{eq:participation-payment-gap}
\end{align}
and for every $c\ge0$,
\begin{equation}\label{eq:global-outlay}
 \Pi(c,u)-\Pi(0,u)=\int_0^c\{\zt(s,u)-\wh z(s,u)\}\dd s
                  +\int_0^c s\,\zt_c(s,u)\dd s .
\end{equation}
\item Under a common floor $\ell<u$, $\int_0^\infty\wh z(s,u)\dd s=U_\ell-G(0,u)$
and $c\zt(c,u)\ge cAe^{-ku}$. If $Q\ge2$, as $D=U_\ell-G_{\mathrm{out}}\downarrow0$,
\begin{equation}\label{eq:bill-stipend-ratio}
 \frac{c_\infty^*(u)\,\zt(c_\infty^*(u),u)}{G_{\mathrm{out}}-G(0,u)}
 =\frac{\zt_\infty(u)}{2\gamma\{U_\ell-G(0,u)\}}
     \log\frac{\mathcal K(u)}{\gamma D}
     +O\Bigl(D\log\frac1D\Bigr)\longrightarrow\infty.
\end{equation}
\end{enumerate}
\end{proposition}

Equation~\eqref{eq:participation-payment-gap} separates the two effects of a
rebate. The first integral, the valuation effect, integrates the gap between the
physical executions the exchange pays for and the utility-weighted executions
the market maker values. The second, the incentive effect, integrates
$s\,\zt_c(s,u)$ from changes in the fill rate as optimal quotes adjust to the
rebate. Whenever every active unconstrained quote
$d_q^i(w^\infty)$ in \eqref{eq:projection} stays strictly outside
$[\ell^i,u]$ across $[0,c^*]$, optimal quotes remain pinned ($\zt_c=0$). The
second integral then vanishes, both contracts produce identical quotes and physical
outcomes \eqref{eq:outcomes}, and whichever instrument is cheaper depends
solely on the sign of $\int_0^{c^*}\{\zt(s,u)-\wh z(s,u)\}\dd s$. In
Figure~\ref{fig:plane}, every active quote is pinned at $u$ below the crimson
dashed line, and the participation frontier runs below that line up to about
$u=0.14$.
Appendix~\ref{app:compensation-form} proves
Proposition~\ref{prop:compensation-form}, whose identities hold even when quotes
hit or leave the bounds $[\ell^i,u]$ as the rebate rises, since the fill rate
is locally Lipschitz in the rebate.

Near the passive ceiling $U_\ell$, this cost gap becomes unbounded, and the
valuation effect accounts for the divergence. Under a common band $[\ell,u]$
with $Q\ge2$, as $G_{\mathrm{out}}\uparrow U_\ell$, \eqref{eq:limit-turnover}
implies that the incentive integral in \eqref{eq:participation-payment-gap}
converges to $\int_0^\infty\{\zt_\infty(u)-\zt(s,u)\}\dd s$, whereas the
valuation integral equals $\zt_\infty(u)c_\infty^*(u)+O(1)$ and grows as
$\log[1/(U_\ell-G_{\mathrm{out}})]$ by \eqref{eq:near-ceiling-rebate}. The
equal-value stipend never exceeds $U_\ell-G(0,u)$, so the ratio of the rebate
bill to the stipend diverges at the same rate
(Proposition~\ref{prop:compensation-form}\textup{(ii)}).

In the comparison above, a pure stipend can buy tighter markets only because a
tight quote limit $u$ directly constrains the market maker's quotes. If the exchange
instead leaves the quote band wide so that the market maker retains room to skew
quotes with inventory, a pure stipend leaves optimal quotes and the fill rate
unchanged. Achieving a higher target fill rate $\zt$ then requires
a larger per-fill rebate, which typically leaves the market maker with surplus
above $G_{\mathrm{out}}$. When the exchange can pair that rebate with a fixed
fee ($\zeta<0$), extracting surplus without altering quotes, the
participation-binding transfer and resulting net exchange outlay per unit time
are
\begin{align}
 \zeta^*(c,u)&=G_{\mathrm{out}}-G(c,u),\label{eq:accepting-transfer}\\
 \Pi(c,u)&=c\zt(c,u)+G_{\mathrm{out}}-G(c,u),\label{eq:net-outlay}
\end{align}
whereas if fixed transfers must be nonnegative, the smallest top-up is
$\max\{G_{\mathrm{out}}-G(c,u),0\}$ (\eqref{eq:stipend-only-outlay} in
Appendix~\ref{app:payment-methods}) and the exchange pays the full gross rebate
bill $c\zt(c,u)$ whenever $G(c,u)>G_{\mathrm{out}}$. Consequently, whether
achieving a target volume via rebates in a wide band costs less than tightening
quote limits depends on whether fixed fees can recover the market maker's
surplus. When the wide band is that of a zero-rebate outside contract,
$\Pi(0,u)=0$ at that band, and \eqref{eq:global-outlay} splits the wide-band
net bill $\Pi(c,u)$ into the valuation and incentive integrals up to $c$.
Equalizing the fill rate $\zt$ still leaves inventory risk $\E_\pi q^2$ and
two-sided quoting time $1-\pi_{-Q}-\pi_Q$ in \eqref{eq:outcomes} different.

Near or above the passive ceiling $U_\ell$, the ranking of payment instruments
is unambiguous. For a passive market maker, a fixed stipend is necessary when
$G_{\mathrm{res}}\ge U_\ell$, and it avoids a diverging rebate-to-stipend cost
ratio as $G_{\mathrm{out}}\uparrow U_\ell$ ($Q\ge2$). Farther below that
ceiling,
Proposition~\ref{prop:compensation-form} shows that the cost ranking depends on
which paths generate fills and whether rebates move interior quotes.
When quotes are pinned, the cost gap $\int_0^{c^*}\{\zt(s,u)-\wh z(s,u)\}\dd s$
in \eqref{eq:participation-payment-gap} can take either sign, and when rebates
move interior quotes, the trade-off among net expenditure, volume, and
boundary exposure in \eqref{eq:outcomes} depends on order-flow intensity, price
volatility, inventory capacity, and whether the market maker can unwind actively.
Sections~\ref{sec:numerics} and~\ref{sec:credit-examples} evaluate these
comparisons across baseline parameter sweeps and calibrated credit-index
markets.

\section{Numerical experiments on contract cost, volume, and inventory}\label{sec:numerics}

An exchange designing a liquidity program faces two practical comparisons.
It can match a market maker's reservation value at a prescribed quote limit
with a fixed stipend or with a per-fill rebate, and it can achieve a target
trading volume with tight quote limits or with wide-band rebates. We quantify
the resulting expenditure, volume, and inventory exposure across both
comparisons. In the baseline market, utility-weighted fills fall only a few
percent short of physical fills, so the valuation effect is small, and the
ceiling of Section~\ref{sec:ergodic} lies far above every reservation value. A
stipend therefore saves little where quotes are pinned, and at a target volume,
which contract costs less depends on how quotes respond to the rebate and to
the quote limit.

\subsection{Baseline specifications and the role of quote bounds}

Our baseline market maker has trade size $1$, starts flat, and faces zero
terminal inventory charge, with parameters
\begin{equation}\label{eq:baseline}
 A=5,\quad k=1.5,\quad \gamma=0.1,\quad \sigma=0.2,\quad Q=10,
 \qquad L(q)=0,\quad q_0=0,
\end{equation}
where $k$ and $\gamma$ follow \citet{AS2008}. Quote distances and rebates
are expressed in price units per fill, and payments and execution counts are
reported per unit of model time. To examine stronger inventory frictions, we
contrast this liquid baseline with a higher-risk specification in which
volatility rises to $\sigma=1$, the base arrival rate drops to $A=0.5$, and
inventory capacity is $Q=5$. The ratio $a_Q/\lambda_\ell$ of
the price-risk cost at full inventory to the fastest unloading rate equals
$0.004$ in the baseline and $0.25$ in the higher-risk specification, so the
ceiling $U_\ell$ of Proposition~\ref{prop:saturation} lies far above every
reservation value for both. The proposed contract imposes symmetric bounds
$[0,u]$ on each active side, while the outside trading contract allows
$[0,5]$ at zero rebate. Because that outside contract has strictly positive
stationary value for both market makers, adding the option to hold cash leaves
their reservation values unchanged. Unless a finite maturity is stated, all
figures and tables report stationary rates.

Along the participation frontier in Figure~\ref{fig:plane}, tightening $u$
raises stationary physical fills per unit time at a steepening cost in both
exchange outlay and one-sided quoting episodes. Under the baseline
parameters, cutting $u$ from $0.6$ to $0.3$ raises the required rebate from
$0.0132$ to $0.1036$, increasing physical fills by about $46\%$, from $4.4084$
to $6.4436$ per unit time, but multiplying the exchange's bill more than
elevenfold, from $0.0582$ to $0.6678$. Over the same shift, the fraction of
time the market maker sits at $\pm Q$ rises from $0.84\%$ to $4.69\%$. At
the tighter limit $u=0.1$, every active quote is pinned at the upper bound,
so a small increase in $c$ at fixed $u$ raises the market maker's earnings per
fill while leaving all arrival rates unchanged. Without any quote bounds,
inventory skewing under price risk would amplify the incentive effect of a
rebate. Appendix~\ref{sec:benchmark} presents this unrestricted benchmark,
Figure~\ref{fig:benchmark} in Appendix~\ref{app:benchmark-details} compares
its fill rates with those under a zero quote floor,
Appendix~\ref{app:spectral-verification} verifies its optimal quotes, and
Theorem~\ref{thm:amplification}, proved in Appendix~\ref{app:amplification},
establishes strict amplification.

\subsection{Fixed quote limits versus target trading volume}\label{sec:num-design}

Panel A of Table~\ref{tab:equal-volume} compares the minimum participation
rebate against an equally valuable fixed stipend at the same quote limit $u$,
reporting the achievable fill rate $\zt$, total outlay per unit time, and average
outlay per fill. When quote bounds pin optimal prices throughout $[0,c^*]$,
both contracts generate identical market quality at different costs. At the
baseline limit $u=0.1$, the stipend and the rebate both deliver $8.1972$ fills
per unit time, and the stipend lowers cost per fill from $0.1993$ to $0.1935$
($2.9\%$ less). Under the higher-risk specification at $u=0.3$, both payments pin
unloading quotes at $0$ and accumulating quotes at $0.3$. Although total outlay
looks smaller than in the baseline because fills are scarce ($0.7589$ per unit
time), outlay per fill is more than five times as high as in the baseline at
the same limit ($0.5791$ under the
rebate vs.\ $0.5237$ under the stipend, a $9.6\%$ saving). At $u=0.3$ under the
baseline parameters, by contrast, the rebate narrows interior quotes, so the
incentive effect enters. It costs
$0.04847$ more per unit time ($0.6678$ vs.\ $0.6193$, or $0.1036$ vs.\ $0.1020$
per fill) and buys $0.37098$ additional fills ($6.4436$ vs.\ $6.0726$). The exchange
breaks even when each incremental fill is worth $0.131$ model price units to it
and gains above that level.

\begin{table}[tb]
 \centering\footnotesize
 \begin{tabular}{@{}lrrrrrrr@{}}
\toprule
\multicolumn{8}{l}{\textit{A. Same quote limit and participation value}}\\
Setting & $u$ & \multicolumn{2}{c}{Fills $\bar z$} & \multicolumn{2}{c}{Payment per unit time} & \multicolumn{2}{c}{Cost per fill}\\
\cmidrule(lr){3-4}\cmidrule(lr){5-6}\cmidrule(l){7-8}
 & & Rebate & Stipend & Rebate & Stipend & Rebate & Stipend\\
\midrule
Baseline & 0.1 & 8.1972 & 8.1972 & 1.6333 & 1.5858 & 0.1993 & 0.1935\\
Baseline & 0.3 & 6.4436 & 6.0726 & 0.6678 & 0.6193 & 0.1036 & 0.1020\\
Higher risk & 0.3 & 0.7589 & 0.7589 & 0.4395 & 0.3975 & 0.5791 & 0.5237\\
\addlinespace[0.8em]
\multicolumn{8}{l}{\textit{B. Same target fill rate, baseline parameters ($\bar z_{\mathrm{out}}=3.7524$)}}\\
Contract & $u$ & Fills $\bar z$ & Gross bill & Net bill & Net$/\bar z$ & Net$/\Delta\bar z$ & $\mathbb E_\pi q^2$\\
\midrule
Tight quotes & 0.6 & 4.4084 & 0.0582 & 0.0582 & 0.0132 & 0.0887 & 15.59\\
Wide quotes & 5.0 & 4.4084 & 0.4723 & 0.0633 & 0.0144 & 0.0966 & 11.33\\
\addlinespace[0.3em]
Tight quotes & 0.3 & 6.4436 & 0.6678 & 0.6678 & 0.1036 & 0.2481 & 28.49\\
Wide quotes & 5.0 & 6.4436 & 2.3218 & 0.6399 & 0.0993 & 0.2378 & 12.39\\
\addlinespace[0.3em]
Tight quotes & 0.1 & 8.1972 & 1.6333 & 1.6333 & 0.1993 & 0.3675 & 36.67\\
Wide quotes & 5.0 & 8.1972 & 4.3246 & 1.4981 & 0.1828 & 0.3371 & 13.08\\
\bottomrule
\end{tabular}

 \caption{Payments, achievable fill rates, and unit fill costs. In panel A, both
 contracts match the market maker's outside trading value $G_{\mathrm{out}}$ at the
 same quote limit $u$, and cost per fill equals payment per unit time divided
 by $\zt$. The higher-risk row uses $A=0.5$, $\sigma=1$, and $Q=5$, with the
 other parameters as in the baseline. In panel B, pairs of contracts deliver the same target fill rate $\zt$
 across three volume tiers, with incremental volume
 $\Delta\zt=\zt-\zt_{\mathrm{out}}$ measured above the zero-rebate outside
 contract ($\zt_{\mathrm{out}}=3.7524$). The gross bill is total rebate payout
 $c\zt$ before any fixed transfer. The net bill is
 $\Pi(c,u)=c\zt+\{G_{\mathrm{out}}-G(c,u)\}$ in \eqref{eq:net-outlay} after
 deducting the fixed participation fee $G(c,u)-G_{\mathrm{out}}\ge0$ that
 returns the market maker to $G_{\mathrm{out}}$. The tight contracts leave no
 surplus and charge no participation fee. The column $\E_\pi q^2$ reports the
 stationary mean squared inventory.}
 \label{tab:equal-volume}
\end{table}

Panel B compares a tight quote band against a wide quote band and holds the
target fill rate $\zt$ fixed across moderate ($u=0.6$,
$\zt=4.4084$), intermediate ($u=0.3$, $\zt=6.4436$), and high ($u=0.1$,
$\zt=8.1972$) volume tiers, reporting both the \emph{gross bill} ($c\zt$ when
fixed fees are ruled out) and the \emph{net bill} ($\Pi(c,u)$ after a fixed
participation fee extracts any surplus $G(c,u)-G_{\mathrm{out}}$ of the market maker), along
with net outlay per total fill ($\text{Net}/\zt$) and per incremental fill
above the unsubsidized baseline ($\text{Net}/\Delta\zt$, where
$\Delta\zt=\zt-\zt_{\mathrm{out}}$ for the outside contract's fill rate
$\zt_{\mathrm{out}}=3.7524$). Under tight quotes, $c_\infty^*(u)$ leaves zero
surplus ($G=G_{\mathrm{out}}$), so gross and net bills coincide. Reaching the
same volume voluntarily inside $[0,5]$ requires a much larger per-fill
rebate. At $\zt=6.4436$, for instance, $c=0.3603$ produces a gross bill of
$2.3218$ (more than triple the $0.6678$ tight-limit bill) and leaves $1.6820$
in surplus to the market maker, which a fixed participation fee recovers to bring the net
bill down to $0.6399$. Across tiers, pushing $\zt$ from $4.4084$
to $8.1972$ more than quadruples the net cost per incremental fill (from
$0.0887$ to $0.3675$ under tight limits) and reverses which mechanism is
cheaper net of fees. At the moderate target $\zt=4.4084$, tightening quotes to
$u=0.6$ costs less than the wide-band contract ($0.0887$ vs.\ $0.0966$ per incremental
fill, saving $8.1\%$), whereas at $\zt=6.4436$ and $\zt=8.1972$ the wide-band
two-part contract costs $4.2\%$ and $8.3\%$ less ($0.2378$ vs.\ $0.2481$, and
$0.3371$ vs.\ $0.3675$) while lowering $\E_\pi q^2$ from $28.49$ and $36.67$ under
tight limits to $12.39$ and $13.08$.

\begin{figure}[tb]
 \centering\includegraphics[width=.96\linewidth]{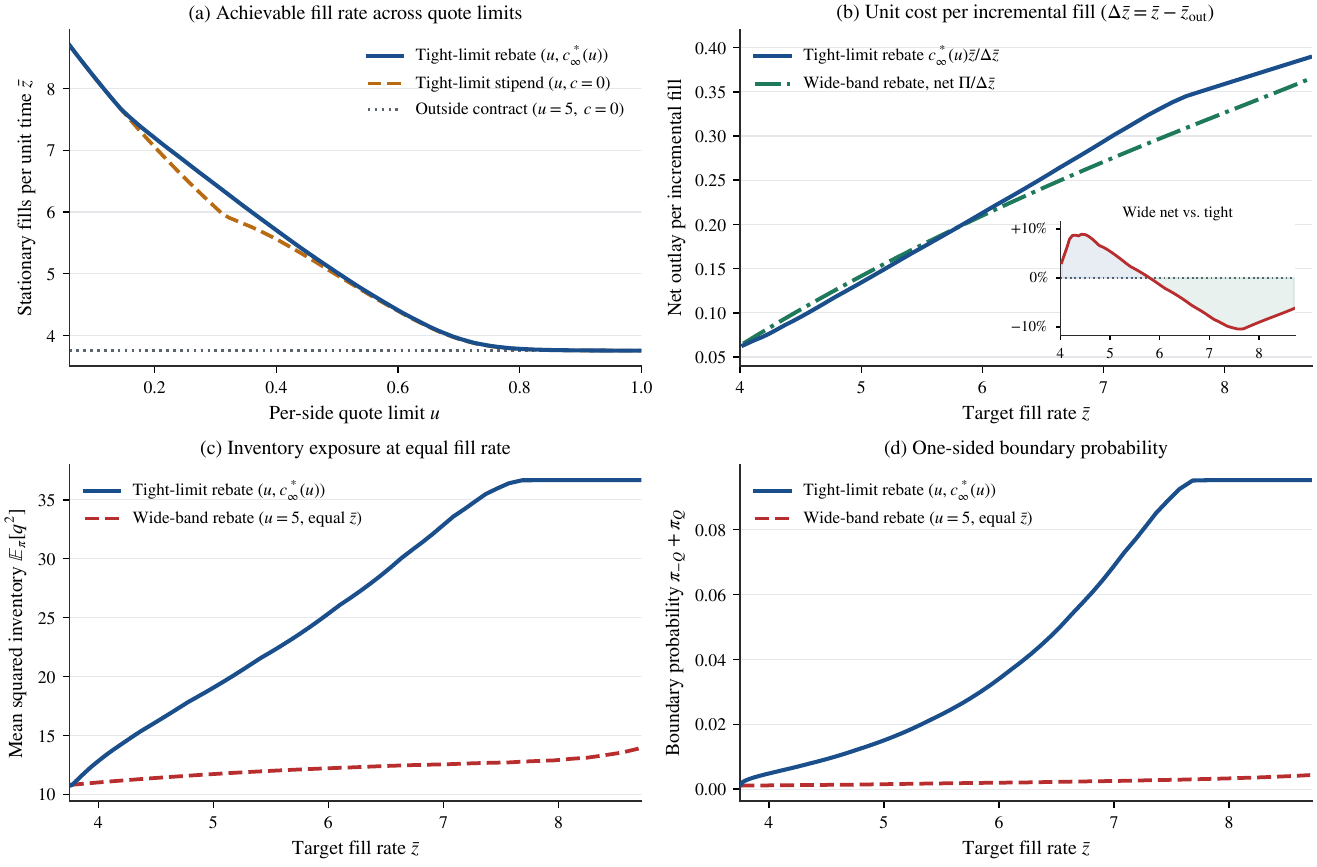}
 \caption{Achievable fill rates, unit cost of incremental volume, and inventory
 exposure under the baseline parameters in \eqref{eq:baseline}. Panel (a) plots
 stationary fill rates $\zt$ across quote limits $u$ under the participation
 rebate $c_\infty^*(u)$ (solid), an equal-value fixed stipend at $c=0$
 (dashed), and the zero-rebate outside contract on $[0,5]$
 (dotted, $\zt_{\mathrm{out}}=3.7524$). Near $u=1$, $c_\infty^*(u)\approx0$ and
 the three curves nearly coincide. Panels (b) to (d) compare contracts at the
 same target fill rate $\zt$. Panel (b) plots net outlay divided by the
 incremental fill rate $\Delta\zt=\zt-\zt_{\mathrm{out}}$ under tight quote
 limits (solid) and under a wide-band rebate on $[0,5]$ net of the
 surplus-extracting participation fee (dash-dotted). The inset plots
 $100\times(\text{wide-band net bill}/\text{tight-limit net bill}-1)$. Panels
 (c) and (d) plot mean squared inventory $\E_\pi[q^2]$ and one-sided boundary
 occupation $\pi_{-Q}+\pi_Q$, with solid lines for the tight-limit rebate and
 dashed lines for the wide-band rebate.}
 \label{fig:frontier}
\end{figure}

Figure~\ref{fig:frontier} tracks achievable volume, unit incremental cost, and
inventory exposure continuously. In panel~(a), as $u$ widens toward $1$, the
cap binds only at extreme positions ($|q|=9$, with $c_\infty^*(1)=2.3\times10^{-5}$),
so the fill rate under both the tight-limit rebate ($3.7536$) and the equal-value
stipend ($3.7534$) becomes visually indistinguishable from the zero-rebate
outside benchmark $\zt_{\mathrm{out}}=3.7524$ (dotted). Tightening $u$ raises
the achievable fill rate to $8.7041$ at $u=0.06$, with the fill rate under the rebate
exceeding that under the stipend for $u>0.14$ where interior quotes respond (by less than $0.005$
beyond $u=0.75$) and coinciding below
$u\approx0.14$ once all active quotes are pinned at $u$. Indexing contracts
directly by target fill rate $\zt$ in panel~(b), net outlay per incremental
fill $\Delta\zt=\zt-\zt_{\mathrm{out}}$ rises steeply with $\zt$, and the inset
plots the percentage difference of the wide-band net bill relative to the
tight-limit bill. The wide-band contract costs up to $8.9\%$ more across
moderate volume targets $\zt\in[3.98,5.80)$, where tight limits save up to
$8.2\%$, and up to about $10.5\%$ less above $\zt\approx5.80$ ($u\le0.38$).
For small gains $\zt\in(3.7524,3.98)$, where loose caps clip only extreme
positions, both net bills stay below $0.014$ and the wide-band contract is
cheaper by at most $0.0007$ per unit time. Panels~(c) and~(d) plot $\E_\pi[q^2]$
and one-sided boundary probability $\pi_{-Q}+\pi_Q$ against $\zt$. Because a
tight cap $u$ blocks quote widening on the accumulating side, pushing $\zt$
higher via tight limits drives both metrics sharply upward until full pinning
above $\zt\approx7.69$ ($u\lesssim0.14$) makes $\pi$ uniform on
$\{-10,\dots,10\}$, locking $\E_\pi[q^2]$ at $36.67$ and $\pi_{-Q}+\pi_Q$ at
$2/21\approx9.52\%$. Preserved inventory skewing in the wide band keeps both
curves nearly flat across all volume targets, lowering $\pi_{-Q}+\pi_Q$ in
panel~(d) from $4.69\%$ to $0.22\%$ at $\zt=6.4436$ ($u=0.3$) and from $9.52\%$
to $0.35\%$ at $\zt=8.1972$ ($u=0.1$).

These comparisons explain why the preferred contract structure shifts with the
exchange's liquidity objective. Across moderate volume targets, a moderate
quote cap pushes wide quotes inward with limited inventory distortion, whereas a
wide-band rebate also pays per-fill subsidies on inframarginal baseline volume.
Net of the fee, the exchange still bears the valuation effect on all of
these fills, which makes the two-part contract costlier. For aggressive volume
targets, however, enforcing narrow quotes through a tight cap suppresses
inventory skewing, inflating inventory risk and pushing the market maker into frequent
one-sided quoting at $\pm Q$. Preserving wide-band skewing and recovering
surplus through a fixed participation fee then lowers net expenditure while
keeping two-sided quotes active nearly all the time. Where fixed fees are ruled
out so that gross wide-band rebates are prohibitive, or where tight obligations
already pin quotes, a fixed stipend instead avoids the valuation effect, here a
risk discount on uncertain rebate income. Section~\ref{sec:credit-examples} examines these
mechanisms in calibrated credit-index markets, where large lot sizes and
infrequent arrivals make inventory bottlenecks decisive.

\FloatBarrier

\section{The price of participation for a credit-index market maker}
\label{sec:credit-examples}

We next evaluate participation costs for market makers in the benchmark North American
investment-grade (CDX.NA.IG) and high-yield (CDX.NA.HY) credit default swap
indices, using the over-the-counter order-arrival and upfront-volatility
estimates of \citet[Section~6]{Gueant2017} alongside that study's reference
risk-aversion and four-lot position-limit specification
(Appendix~\ref{app:credit-inputs} gives the unit conversions and inputs). These
two markets provide a natural test bed for our framework for two reasons.
First, trades are large and infrequent. Market makers handle large
institutional blocks, and passive fills arrive at only $A=0.91$ for IG and
$1.06$ for HY per side per $1{,}000$ seconds at the reference price, roughly
one trade every $16$--$18$ minutes on each side. Under
a tight four-lot capacity ($Q=4$ lots long or short, starting flat with zero
terminal charge), full-inventory unwinding delays are a first-order friction.
Second, pairing investment-grade and high-yield credit contrasts two distinct
product designs under a common risk aversion. IG exhibits low
upfront-price volatility (a standard deviation of $1.84$ basis points, bp, over
$1{,}000$ seconds, where $1\text{ bp}=10^{-4}$ of notional) and narrow neutral
markups ($d_0=0.52$ bp), whereas HY carries nearly four times the
upfront-price volatility ($6.80$ bp, $d_0=1.73$ bp). In the calibration, an
IG lot is \$50 million ($1\text{ bp}=\$5{,}000$) and an HY lot is
\$10 million ($1\text{ bp}=\$1{,}000$). Per lot, IG therefore entails larger
dollar volatility (\$9,218 vs.\ \$6,799 over $1{,}000$ seconds) and heavier
full-inventory risk relative to passive
arrivals ($a_Q/A=2.69$ vs.\ $1.26$), while each dollar of compensation
corresponds to five times as many basis points in HY as in IG.

Both sides have quote floor zero. Unless stated otherwise, the proposed
contract caps each quote distance at $d_0$ (the zero-rebate neutral markup),
while the outside trading contract sets limit $10d_0$ and pays no rebate.
Section~\ref{sec:credit-active} also allows active trading. Besides posting
quotes, the market maker can then send market orders that take liquidity
posted by other traders, which moves inventory at once and avoids waiting for a
passive fill. Each such order costs $\psi=d_0$ per lot to cross the spread and earns
no rebate, and its rate is capped at $\bar\nu$ per side in both the proposed
and the outside contract.

\subsection{The cost of the same quotes and volume}

In the passive investment-grade benchmark of Table~\ref{tab:near-ceiling}, the
exchange obtains identical quotes and fill rates under $[0,d_0]$ for
\$3,134 per $1{,}000$ seconds with a stipend versus \$80,321 with a
per-fill rebate ($96.1\%$ less), and for \$5,987 versus \$87,312 for the
high-yield index ($93.1\%$ less), with both instruments giving the market maker the value of the
looser $[0,10d_0]$ outside trading contract. Across every row of
Table~\ref{tab:near-ceiling}, the participation rebate and the equal-value
stipend induce identical quotes and active trading rates at all
inventories, so passive fills, inventory exposure, and two-sided quoting
time coincide. Under purely passive trading, the proposed and outside
contracts of each index share the ceiling $U_\ell$, because they share the
zero floor and the capacity limit, and $U_\ell$ does not depend on the upper
quote limit. The looser $[0,10d_0]$ value $G_{\mathrm{out}}$ sits just \$0.26 (IG) and \$0.86 (HY) per $1{,}000$ seconds
below $U_\ell$. A stipend closes the participation shortfall
$G_{\mathrm{out}}-G(0,d_0)$ dollar for dollar, whereas pushing $G(c,d_0)$ up to that
near-ceiling target via per-fill rebates inflates expenditure because marginal
rebates carry negligible utility weight near $U_\ell$.

\begin{table}[tb]
 \centering\footnotesize\begin{tabular}{lrrrrrr}
\toprule
Index & $u/d_0$ & Active limit & Passive fills & Rebate bill & Stipend & Cheaper by \\
\midrule
IG & 1 & 0 & 1.0227 & 80.3206 & 3.1341 & Stipend 96.10\% \\
HY & 1 & 0 & 1.1715 & 87.3120 & 5.9868 & Stipend 93.14\% \\
IG & 1 & 10 & 0.7572 & 0.7373 & 0.7107 & Stipend 3.61\% \\
IG & 0.5 & 5 & 1.2058 & 2.3301 & 2.3546 & Rebate 1.04\% \\
\bottomrule
\end{tabular}

 \caption{Stationary cost of matching the outside trading value for
 investment-grade (IG) and high-yield (HY) credit indices. Quote limits are
 expressed in multiples of $d_0$, and the active limit is the maximum active
 trading rate per side per $1{,}000$ seconds. Within each row, passive fills
 per $1{,}000$ seconds coincide under both payment forms. Expenditure is in
 thousands of dollars per $1{,}000$ seconds, and percentage savings are
 measured relative to the costlier contract. Capacity is four lots. Both
 contracts in a row use the same active cap and the crossing cost $\psi=d_0$,
 where $d_0$ is the zero-rebate neutral markup. The outside contract has band
 $[0,10d_0]$ and pays no rebate. Each row compares the two payments at the
 stated tighter limit.}
 \label{tab:near-ceiling}\label{tab:rebate-stipend}
\end{table}

Moreover, under the four-lot capacity specification, that passive participation ceiling
$U_\ell=(\lambda_\ell-a_Q)/\gamma$ is negative in both markets, at $-\$25{,}620$
for IG and $-\$4{,}521$ for HY per $1{,}000$ seconds. Consequently, if these
passive market makers can also stay out and hold cash (raising their reservation rate
to zero, strictly above $U_\ell$), no single finite per-fill rebate can sustain
their long-run participation (Proposition~\ref{prop:saturation}). Matching cash in
stationarity requires a stipend of \$28,754 for IG and \$10,509 for HY per
$1{,}000$ seconds, and even if paired with an arbitrarily large rebate, the
guaranteed transfer must still exceed $|U_\ell|$. At the zero floor,
$U_\ell=(A-a_Q)/\gamma$, so the sign of $U_\ell$ is governed by peak inventory
risk $a_Q=\gamma^2\sigma^2Q^2/2$ relative to the fastest passive arrival rate
$A$, and $a_Q$ grows quadratically with inventory capacity $Q$ and risk
aversion $\gamma$. Holding
HY's estimated market inputs fixed and
trimming capacity from $Q=4$ to $Q=3$ cuts $a_Q$ below $A$, flipping $U_\ell$
from $-\$4{,}521$ to $+\$5{,}186$ per $1{,}000$ seconds so that a finite
stationary rebate of $3.67$ bp matches cash (whereas IG's larger \$50 million
lot requires $Q\le2$, and $U_\ell=+\$4{,}970$ at $Q=2$).

When both contracts allow the IG market maker to cross the spread against external
liquidity, active unwinding at the active caps of Table~\ref{tab:near-ceiling}
($5$ and $10$) lifts the stationary ceiling well above zero
(Section~\ref{sec:credit-active}) and makes the looser outside contract
profitable ($G_{\mathrm{out}}>0$, so the zero-return cash option is slack).
Because the market maker then operates far below that lifted ceiling, the
extreme cost wedge disappears. At
quote limit $d_0$ and active rate cap $10$, the stipend saves $3.61\%$. Tightening the quote limit
to $0.5d_0$ and the active cap to $5$, however, reverses the sign of the
valuation effect and with it the ranking. The
rebate costs $1.04\%$ less than the stipend because passive fills
concentrate on higher-marginal-utility states, giving a utility-weighted
average fill rate (the market maker's gain divided by $c^*$) of $1.2185$ per $1{,}000$
seconds compared with $1.2058$ physical passive fills paid by the exchange.

\subsection{Contract length and the option to hold cash}

Over finite horizons, starting flat ($q_0=0$) delays boundary exposure longer
under the looser $[0,10d_0]$ outside contract than under $[0,d_0]$, producing a
hump-shaped required rebate across maturities whose timing and basis-point scale
differ sharply between IG and HY (Table~\ref{tab:horizon-offsets}). Reporting
both basis points of notional (panel~A) and thousands of dollars per fill
(panel~B) separates the lot-size conversion from differences in dollar
inventory risk. Because IG's \$50 million lot
carries higher dollar volatility (\$9,218 vs.\ \$6,799 over $1{,}000$
seconds), heavier full-inventory risk relative to passive arrivals
($a_Q/A=2.69$ vs.\ $1.26$), and less distance-sensitive order flow
($k=0.358$ vs.\ $0.547$ per \$1,000), its required rebate in panel~B rises
much faster. By $10$ hours, the IG
rebate has already reached its intermediate-horizon plateau of $\$153{,}914$ per
fill ($30.783$ bp), nearly double its $\$78{,}540$ ($15.708$ bp) stationary
level. HY's milder per-lot dollar risk delays boundary saturation, so at $10$ hours
its required rebate is only $\$29{,}836$ per fill ($29.836$ bp, coincidentally
close to IG in panel~A) before rising above $\$136{,}600$ across multi-day
horizons ($\$136{,}654$, or $136.654$ bp, at $18.5$ days) and settling to
$\$74{,}527$ ($74.527$ bp) in stationarity. Once both indices enter their boundary-dominated regimes, required
dollar compensation per fill in panel~B is comparable (and slightly higher for
IG), whereas HY's more than fourfold larger basis-point rates in panel~A come
from dividing similar dollar payments by a lot notional one-fifth as large
(\$10 million).

\begin{table}[tb]
 \centering\footnotesize\begin{tabular}{@{}lrrrrr@{}}
\toprule
\multicolumn{6}{l}{\textit{A. Basis points of notional per passive fill ($1\text{ bp}=\$5{,}000$ for IG, $\$1{,}000$ for HY)}}\\
Index & 2 hours & 6.5 hours & 10 hours & 18.5 days & Stationary \\
\midrule
IG & 3.911 & 24.706 & 30.783 & 30.762 & 15.708 \\
HY & 3.033 & 17.553 & 29.836 & 136.654 & 74.527 \\
\addlinespace[0.6em]
\multicolumn{6}{l}{\textit{B. Thousands of dollars per passive fill}}\\
Index & 2 hours & 6.5 hours & 10 hours & 18.5 days & Stationary \\
\midrule
IG & 19.556 & 123.528 & 153.914 & 153.811 & 78.540 \\
HY & 3.033 & 17.553 & 29.836 & 136.654 & 74.527 \\
\bottomrule
\end{tabular}

 \caption{Minimum rebate matching the zero-rebate $[0,10d_0]$ outside trading
 contract across maturities, reported in basis points of notional per passive
 fill (panel A) and in thousands of dollars per passive fill (panel B). Each
 market maker starts flat, both contracts permit passive orders only, and one day
 equals $24$ hours of model time. The proposed contract has band $[0,d_0]$,
 capacity is four lots, and the terminal charge is zero. The final column
 gives the stationary limit.}
 \label{tab:horizon-offsets}
\end{table}

\begin{figure}[tb]
 \centering\includegraphics[width=.92\linewidth]{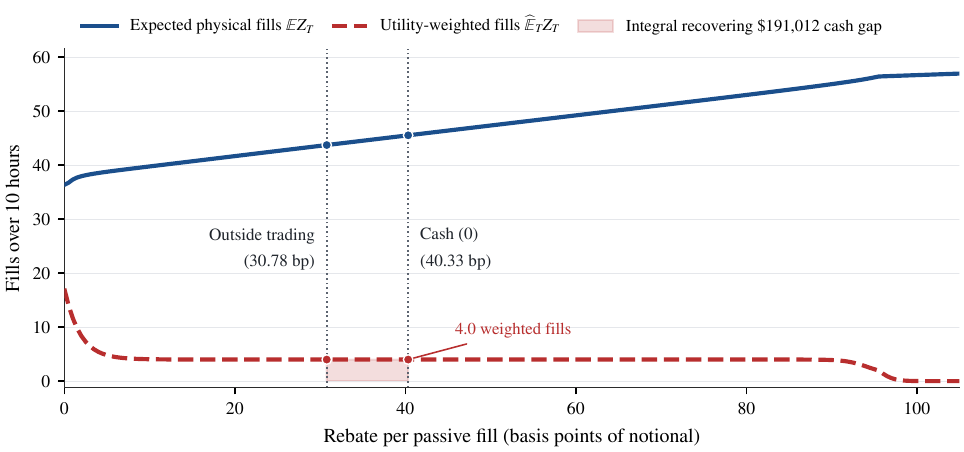}
 \caption{Expected physical and utility-weighted passive fills over a
 $10$-hour investment-grade (IG) contract ($u=d_0$, flat initial inventory,
 zero terminal charge, passive quotes only). The solid curve plots expected
 physical fills $\E Z_T$ billed to the exchange, and the dashed curve plots
 utility-weighted fills $\wh\E_T Z_T=\partial_c\CE_T^0$, which equal the
 market maker's marginal certainty-equivalent gain per dollar of per-fill rebate.
 Dotted vertical lines mark the rebates matching the zero-rebate outside
 trading contract on $[0,10d_0]$ ($30.78$ bp, worth $-\$191{,}012$) and cash
 ($40.33$ bp, worth zero, where $\E Z_T=45.53$ versus $\wh\E_T Z_T=4.00$).
 The shaded area under $\wh\E_T Z_T$ between the two thresholds integrates to
 the \$191,012 cash gap.}
 \label{fig:ig-horizon-counts}
\end{figure}

Figure~\ref{fig:ig-horizon-counts} shows why per-fill rebates deliver so little
marginal participation value at large levels in the $10$-hour passive IG
contract. At the $40.333$ bp rebate matching cash, the exchange expects to pay
on $\E Z_T=45.53$ physical fills, yet an extra dollar of rebate per fill raises
the market maker's certainty equivalent by only $\wh\E_T Z_T\approx4.00$ dollars over
the $10$-hour horizon. Higher rebates narrow interior quotes and raise
expected physical fills $\E Z_T$ through the incentive effect, but they also
enrich multi-fill sample paths, so exponential marginal utility
$e^{-\gamma\xi_T}$ concentrates on low-fill paths and the valuation effect
grows.
The count $\wh\E_T Z_T$ drops from about $17$ at $c=0$ onto a flat plateau at $Q=4$ fills
(paths that quickly accumulate four lots and wait out the remaining horizon
without offsetting trades, consistent with the slope $Q$ on the linear branch of
\eqref{eq:exit-joint-limit}
behind Corollary~\ref{cor:exit-linear}). Because
the outside trading contract at $10$ hours is worth $-\$191{,}012$, matching
that trading alternative takes $30.783$ bp per fill, whereas matching cash
(worth zero) requires $9.55$ bp (\$47,753) more per fill. By \eqref{eq:Cc},
integrating $\wh\E_T Z_T\approx4$ across $[30.783,40.333]$ bp recovers that
\$191,012 value gap. Above roughly $92$ bp, even four-fill paths become well
compensated and marginal utility shifts to the zero-fill path ($Z_T=0$),
driving $\wh\E_T Z_T$ to zero as certainty equivalent approaches the
finite-horizon ceiling in \eqref{eq:finite-saturation-gap}. In stationarity,
the finite-horizon buffer vanishes because full-inventory price risk $a_Q$
exceeds the maximum passive sale rate $A$ ($a_Q/A=2.69$), rendering the
long-run ceiling in \eqref{eq:saturation-endpoint} negative.

\subsection{Access to active trading}\label{sec:credit-active}

\begin{figure}[tb]
 \centering\includegraphics[width=.96\linewidth]{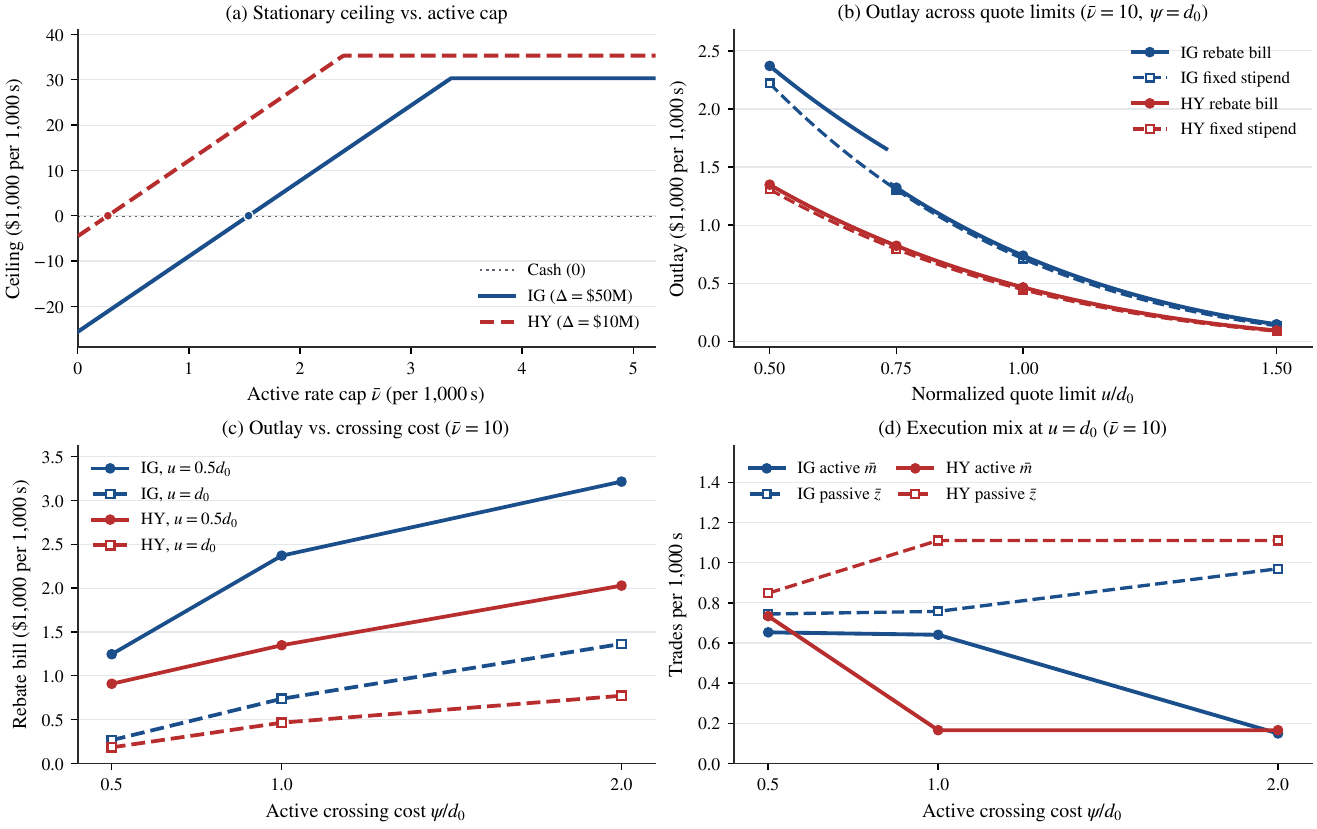}
 \caption{Effect of active spread-crossing on value ceilings, participation
 outlay, and execution mix in the credit-index calibrations. Panel (a) plots the
 stationary value ceiling \eqref{eq:hedging-bound} against the per-side active
 rate cap $\bar\nu$, with circles marking the thresholds $\bar\nu=a_Q-A$ where
 each ceiling crosses cash ($0.27$ for HY and $1.54$ for IG per $1{,}000$
 seconds). Holding $\bar\nu=10$ and $\psi=d_0$ in panel (b), solid curves plot
 stationary rebate outlay $c^*\zt$ and dashed curves plot equal-value fixed
 stipends across normalized quote limits $u/d_0$ in steps of $0.01$, with markers
 at $u/d_0\in\{0.5,0.75,1,1.5\}$. The IG rebate outlay drops
 at $u\approx0.7335d_0$, located by bisection between grid points, where the
 active trading induced by the participation rebate changes. Varying the external crossing
 cost $\psi/d_0\in\{0.5,1,2\}$ at $\bar\nu=10$, panel (c) plots required rebate
 outlay at $u=0.5d_0$ (solid) and $u=d_0$ (dashed), and panel (d) compares
 physical active unwinding rates $\bar m$ (solid) with passive fill rates $\zt$
 (dashed) at $u=d_0$.}
 \label{fig:active-unwinding}
\end{figure}

Allowing the market maker to submit costly market orders against external liquidity
relieves the full-inventory bottleneck without waiting for a passive arrival.
Appendix~\ref{app:aggressive-orders} develops the extension.
Appendix~\ref{app:hedging-trades} characterizes optimal quotes and active rates
in \eqref{eq:hedging-selector}, and Appendix~\ref{app:hedging-stationary}
separates passive and active execution rates in \eqref{eq:hedging-counts} and
establishes finite-horizon and ergodic optimality and sensitivities in
Proposition~\ref{prop:hedging-ergodic}. Figure~\ref{fig:active-unwinding}
shows how active unwinding reshapes feasibility, exchange expenditure, and
order-flow composition across both indices. In panel~(a), raising the active
rate cap $\bar\nu$ lifts the stationary ceiling piecewise linearly as
$\gamma^{-1}\min\{2A,A+\bar\nu-a_Q\}$ (Proposition~\ref{prop:active-ceiling}
and \eqref{eq:hedging-bound} in Appendix~\ref{app:hedging-bound}). HY crosses
the zero return of cash once $\bar\nu>0.27$ per $1{,}000$ seconds and plateaus
at \$35,333 once $\bar\nu\ge2.39$, whereas IG's larger \$50 million lot
requires $\bar\nu>1.54$ and plateaus at \$30,333 once $\bar\nu\ge3.36$. Beyond
that kink, boundary exposure is no longer the tightest constraint, so raising
$\bar\nu$ tenfold from $5$ to $50$ at $u=d_0$ trims $c^*$ only from $0.204$ to
$0.195$ bp for IG and from $0.484$ to $0.372$ bp for HY. Over a $6.5$-hour IG contract at $u=d_0$, setting $\bar\nu=10$ and $\psi=d_0$
cuts $c_T^*$ from $24.706$ bp to $0.188$ bp. In stationarity at $\bar\nu=10$,
Table~\ref{tab:near-ceiling} and panel~(b) show that the per-fill rebate bill at $u=d_0$ drops by over $99\%$
relative to passive trading (from \$80,321 to \$737 for IG and from \$87,312 to
\$465 for HY per $1{,}000$ seconds), while even the much smaller equal-value
stipend drops by $77.3\%$ for IG (\$3,134 to \$711) and $92.6\%$ for HY
(\$5,987 to \$445). At the four limits $u/d_0\in\{0.5,0.75,1,1.5\}$ of
panel~(b), the stipend then saves between $1.3\%$ and $8.7\%$ for IG and
between $3.0\%$ and $6.5\%$ for HY. Between $u=0.5d_0$ and $u=0.7335d_0$,
however, the incentive effect works through the IG market maker's active
unwinding. With one lot outstanding, the market maker waits for a passive fill
under the rebate and unwinds actively under the stipend. The rebate raises her
passive fills by $13\%$ to $20\%$ relative to the stipend contract. The IG stipend
saving rises above $10\%$ at about $u=0.58d_0$ and reaches $17.8\%$ just below
$u=0.7335d_0$. Just above that limit the rebate contract adopts the active trading of
the stipend contract, the rebate bill drops by $17\%$, and the saving falls to
$1.1\%$, from which it rises to $8.7\%$ at $u=1.5d_0$.

Panels~(c) and~(d) show that the cost of external liquidity feeds directly into
the exchange's subsidy bill. Holding $\bar\nu=10$ fixed while raising the
active crossing cost $\psi$ from $0.5d_0$ to $2d_0$ at $u=d_0$ cuts
active unwinding $\bar m$ in panel~(d) from $0.6528$ to $0.1491$ trades per
$1{,}000$ seconds for IG (and from $0.7336$ to $0.1654$ for HY), forcing the
market maker to rely more heavily on passive unwinding ($\zt$ rises from $0.7441$ to
$0.9695$ for IG and from $0.8478$ to $1.1104$ for HY). Because heavier
positions linger longer before unwinding, the required rebate bill in panel~(c)
rises by a factor of $5.1$ for IG (\$266 to \$1,364 per $1{,}000$ seconds)
and $4.2$ for HY (\$183 to \$772), with a larger dollar
increase at the tighter limit $u=0.5d_0$ (\$1,246 to \$3,216 for IG).

For market design, these results offer three practical lessons. First,
opening even a modest active unwinding channel matters far more than
fine-tuning rebate schedules. When market makers cannot unwind actively at
$Q=4$, the valuation effect absorbs nearly all of a per-fill rebate near the
passive ceiling and fixed stipends are essential to match cash in the long
run, whereas an active rate cap
above the ceiling kink ($2.39$ per side per $1{,}000$ seconds for HY, $3.36$
for IG) lifts the ceiling to its plateau, and a cap of ten per side per $1{,}000$ seconds,
an expected rate of one market order every $100$ seconds on each side, cuts
rebate bills by over $99\%$ and
equal-value stipends by $77\%$ (IG) and $93\%$ (HY). Second, the cost of
unwinding feeds directly into the exchange's bill. The market maker pays the
crossing cost $\psi$, which covers the spread and any taker fee, on each market
order she uses to unwind, and a higher $\psi$ sharply raises the subsidy needed
to sustain tight quotes. In these calibrations, lower taker fees or tighter spreads
wherever she sends these orders reduce the exchange's market-making bill. Third, once affordable active
unwinding moves the market maker well below her ceiling, the stipend saves only
between $1\%$ and $18\%$ across the quote limits of
Figure~\ref{fig:active-unwinding}(b), against $96\%$ (IG) and $93\%$ (HY) under
passive trading, and the rebate costs less in one active contract of
Table~\ref{tab:near-ceiling}. With savings of this size, a per-fill rebate can
still be worth its cost. Only a rebate narrows quotes that the limits do not
pin, and a rebate costs less than a stipend when fills concentrate on paths
where the market maker is worse off.
\FloatBarrier

\section{Conclusion}\label{sec:conclusion}

We study how per-fill rebates and fixed stipends compensate a risk-averse
market maker subject to quote and inventory limits. While the exchange pays for
executions under the physical probability law, the market maker values marginal
rebates under a utility-tilted law. When quote limits pin the market maker's
optimal quotes, the two payment forms buy the same market quality, and which
one costs less depends on which trading paths generate executions. A
more fundamental limitation arises under passive trading. At full inventory,
the market maker bears maximum price risk while she waits for an offsetting
execution, whose arrival rate is bounded by the quote floor, and rebates pay
nothing during the wait. This exposure imposes a sharp ceiling on the long-run
certainty equivalent attainable under any bounded per-fill rebate schedule. Under
a common quote cap, as the reservation value approaches this ceiling, the
required constant rebate and the associated expenditure diverge logarithmically, while the physical fill
rate approaches a finite limit and an equally valuable stipend remains finite.
When the long-run ceiling is negative, participation against holding cash
remains feasible at any fixed maturity for a market maker who starts flat with
no terminal charge, but the required rebate grows linearly with maturity.

Our credit-index calibrations illustrate the economic magnitude of these
results. When a rebate and a stipend each match the value of a looser
quoting contract at the same tighter quote limit, they induce identical quotes
and fill rates, and the stipend costs 96\% less for CDX.NA.IG and 93\% less for
CDX.NA.HY in the long run. Access to
costly active unwinding substantially mitigates this structural inefficiency,
which highlights the importance of external liquidity for maker subsidies.
Moreover, in the baseline experiments, when the exchange targets trading
volume, a wide quote band combined
with a per-fill rebate and a fixed participation fee achieves high volume
targets at lower net cost than a tight quote cap, while reducing inventory
exposure and preserving two-sided quotes. Taken together, these results suggest
that market-making contracts should distinguish between rewarding executions
and compensating inventory risk, and should account for the market maker's
flexibility and capacity to unwind unfavorable positions.

Our analysis relies on a single-asset market-making model with exponential
utility, stylized order arrivals, exogenous inventory limits, and commitment
over the contract horizon. Natural extensions include multi-asset hedging,
state-dependent order flow, endogenous inventory limits, and early termination
rights. A further direction is to optimize quote limits and compensation
schedules jointly when market makers differ in preferences and privately know
their outside options.

\clearpage
\appendix
\renewcommand{\theequation}{\thesection\arabic{equation}}
\counterwithin{figure}{section}
\renewcommand{\theHfigure}{\theHsection.\arabic{figure}}
\section{Finite-horizon value and execution counts}\label{app:model-methods}

Appendices~\ref{app:model-methods} and~\ref{app:contract-technical} state the
finite-horizon and stationary equations and closed-form characterizations.
Appendices~\ref{app:proofs} and~\ref{app:contract-proofs} prove the results of
Sections~\ref{sec:model}--\ref{sec:ergodic} and Section~\ref{sec:liquidity},
respectively, Appendices~\ref{sec:benchmark} and~\ref{app:aggressive-orders}
develop the unrestricted-quote benchmark and the active-trading extension, and
Appendix~\ref{app:credit-inputs} records the credit-index calibration inputs.

\subsection{Value equations and optimal quotes}\label{app:value-equations}

We work on a filtered probability space satisfying the usual conditions. Ask
and bid execution counts $N^a$ and $N^b$ are driven by two independent
unit-rate Poisson random measures $\mathcal N^a,\mathcal N^b$ on
$[0,T]\times(0,\infty)$ (independent of $W$) via
$N_t^i=\int_0^t\int_0^\infty\one_{\{z\le\lambda_s^i\}}\,\mathcal N^i(\dd s,\dd z)$,
so they have no simultaneous jumps, with post-fill inventories $q^i$ and active
sides $\calI(q)$ in \eqref{eq:inventory-transitions}. Writing $\E_{t,y,q}$ for physical expectation
starting at $(t,y,q)$, the market maker's value function over predictable policies
$\delta=(\delta^a,\delta^b)$ satisfying \eqref{eq:bands} is
\begin{equation}\label{eq:objective}
 V(t,y,q)=\sup_\delta\E_{t,y,q}[-e^{-\gamma(Y_T-L(q_T))}],
\end{equation}
with Hamilton--Jacobi--Bellman equation
\begin{equation}\label{eq:hjb}
 \partial_tV+\frac{\sigma^2q^2}{2}\partial_{yy}V+
 \sum_{i\in\calI(q)}\max_{\ell^i\le d\le u^i}
  Ae^{-kd}\{V(t,y+d+c,q^i)-V(t,y,q)\}=0
\end{equation}
and terminal condition $V(T,y,q)=-e^{-\gamma(y-L(q))}$. The exponential ansatz
\citep{GLFT2013} factors wealth via $\phi(\tau)=(\phi_q(\tau))_{q\in\calQ}$ in
remaining time $\tau=T-t$,
\begin{equation}\label{eq:reduction}
 V(t,y,q)=-e^{-\gamma y}\phi_q(\tau),\qquad
 w_q(\tau)=\log\phi_q(\tau)=-\gamma\CE_\tau^q(c,u).
\end{equation}
With $a_q=\gamma^2\sigma^2q^2/2$, $\phi$ solves the backward ODE system
\begin{equation}\label{eq:phi}
 \frac{\dd\phi_q}{\dd\tau}=\Phi_q(\phi)
 =a_q\phi_q-\sum_{i\in\calI(q)}H_i(\phi_q,\phi_{q^i}),\qquad
 \phi_q(0)=e^{\gamma L(q)},
\end{equation}
where the maximized side contribution for positive factors $x,x'$ is
\begin{equation}\label{eq:H}
 H_i(x,x')=\max_{\ell^i\le d\le u^i}Ae^{-kd}\{x-e^{-\gamma(d+c)}x'\}.
\end{equation}

\begin{theorem}[Finite-horizon control]\label{thm:finite}
For finite quote bands \eqref{eq:bands}, the system \eqref{eq:phi} admits a
unique global strictly positive solution $\phi$, \eqref{eq:reduction} gives
the value function $V$, and the projected feedback policy
$\delta_t^{i,*}=\delta_{q_{t-}}^i(w(T-t))$ in \eqref{eq:projection} is optimal
on all available sides. On every finite horizon, $\phi$ and $w$ are
continuously differentiable in $(c,u^a,u^b,\sigma^2)$, with right-hand
derivatives at $c=0$ and $\sigma^2=0$.
\end{theorem}

Appendix~\ref{app:finite} proves Theorem~\ref{thm:finite}. For any log-value
vector $w$, active side $i\in\calI(q)$, and optimal quote
$\delta_q^i=\delta_q^i(w)$, define the physical arrival rate $\lambda_q^i$,
the jump factor $R_q^i$, and the utility-tilted rate $\wh\lambda_q^i$ by
\begin{equation}\label{eq:two-rates}
 \lambda_q^i=Ae^{-k\delta_q^i},\qquad
 R_q^i=e^{-\gamma(\delta_q^i+c)+w_{q^i}-w_q},\qquad
 \wh\lambda_q^i=\lambda_q^iR_q^i .
\end{equation}
Evaluated at $w=w(\tau)$, the quote and these three quantities are written
$\delta_q^i(\tau)$, $\lambda_q^i(\tau)$, $R_q^i(\tau)$, and
$\wh\lambda_q^i(\tau)$, and a fill on side $i$ from state $q$ at time $t$
scales the martingale density $M_t=\E[M_T\mid\mathcal F_t]$ generated by
\eqref{eq:density} by $R_q^i(T-t)$.
Primes denote $\tau$-derivatives. The vector $w(\tau)$ solves
\begin{equation}\label{eq:F}
 w'_q=F_q(w;c,u):=a_q+\sum_{i\in\calI(q)}(\wh\lambda_q^i-\lambda_q^i),
 \qquad w_q(0)=\gamma L(q),
\end{equation}
which leaves optimal quotes and arrival rates invariant when a common scalar is
added to $w$. Starting from $Y_0=0$, the density process is
\begin{equation}\label{eq:conditional-density}
 M_t=\E[M_T\mid\mathcal F_t]
      =e^{-\gamma Y_t}\phi_{q_t}(T-t)/\phi_{q_0}(T),
\end{equation}
under which $\wh W_t=W_t+\gamma\sigma\int_0^t q_{s-}\dd s$ is a
$\wh{\mathbb P}_T$-Brownian motion and each active side $i\in\calI(q_{t-})$
jumps at intensity $\wh\lambda_{q_{t-}}^i(T-t)$.

\subsection{Inventory probabilities and limit sensitivities}\label{app:inventory-counts}

Collect physical and tilted state probabilities into row vectors
$p_q(t)=\mathbb P(q_t=q)$ and $\wh p_q(t)=\wh{\mathbb P}_T(q_t=q)$, and define
the tilted generator $(\wh{\mathcal L}(\tau)f)_q
=\sum_{i\in\calI(q)}\wh\lambda_q^i(\tau)[f(q^i)-f(q)]$ alongside
$\mathcal L(\tau)$ in \eqref{eq:inventory-generator}. With unit column vector
$e_{q_0}$ at $q_0$, the forward Kolmogorov equations yield both expected fill
counts,
\begin{align}
 p'(t)&=p(t)\mathcal L(T-t),\quad p(0)=e_{q_0}^{\mathsf T},\quad
 \E Z_T=\int_0^T\sum_q p_q(t)\sum_{i\in\calI(q)}\lambda_q^i(T-t)\dd t,
 \label{eq:physical-forward}\\
 \wh p'(t)&=\wh p(t)\wh{\mathcal L}(T-t),\quad \wh p(0)=e_{q_0}^{\mathsf T},\quad
 \wh\E_T Z_T=\int_0^T\sum_q\wh p_q(t)
                    \sum_{i\in\calI(q)}\wh\lambda_q^i(T-t)\dd t ,
 \label{eq:tilted-forward}
\end{align}
and time-averaged squared inventory and two-sided quoting availability equal
\begin{equation}\label{eq:finite-inventory}
 \frac1T\E\!\int_0^T q_t^2\dd t=\frac1T\int_0^T\sum_qp_q(t)q^2\dd t,\quad
 \frac1T\E\!\int_0^T \one_{\{|q_t|<Q\}}\dd t
   =1-\frac1T\int_0^T\{p_{-Q}(t)+p_Q(t)\}\dd t .
\end{equation}
With $\beta=k/(k+\gamma)$, \eqref{eq:projection} links tilted and physical
arrival rates state by state via
\begin{equation}\label{eq:ratio}
 \frac{\wh\lambda_q^i}{\lambda_q^i}=R_q^i
       =\beta\exp\{\gamma(d_q^i-\delta_q^i)\},
\end{equation}
which equals $\beta$ at interior quotes, exceeds $\beta$ when $d_q^i>u^i$, and
falls below $\beta$ when $d_q^i<\ell^i$. Finally, by \eqref{eq:phi}--\eqref{eq:F}, the certainty-equivalent drift
$-\gamma^{-1}F_q(w;c,u)$ adds on each available side $i\in\calI(q)$ the
maximized quoting gain $\max_{\ell^i\le d\le u^i}g_q^i(d;w)$, where
$g_q^i(d;w)=\gamma^{-1}Ae^{-kd}\{1-e^{-\gamma(d+c)+w_{q^i}-w_q}\}$. Using
$k+\gamma=ke^{\gamma d_0}$ and \eqref{eq:projection}, its $d$-derivative is
\[
 \partial_d g_q^i(d;w)
 =\frac{Ae^{-kd}}{\gamma}\bigl[(k+\gamma)e^{-\gamma(d+c)+w_{q^i}-w_q}-k\bigr]
 =\frac{kAe^{-kd}}{\gamma}\bigl(e^{\gamma(d_q^i(w)-d)}-1\bigr),
\]
which is positive for $d<d_q^i(w)$ and negative for $d>d_q^i(w)$. Holding $w$
fixed, the maximum on $[\ell^i,u^i]$ is therefore independent of $u^i$ when
$d_q^i(w)\le u^i$, whereas when $d_q^i(w)>u^i$ it is attained at $d=u^i$ with
$u^i$-derivative $\partial_d g_q^i(u^i;w)$. Writing $[x]_+=\max\{x,0\}$,
differentiating $-\gamma^{-1}F_q(w;c,u)$ in $u^i$ at fixed $w$ gives
$-\gamma^{-1}\partial_{u^i}F_q(w;c,u)=m_q^i(w;c,u)$, with
\begin{equation}\label{eq:shadow}
 m_q^i(w;c,u)
 =\frac{Ae^{-ku^i}}{\gamma}\bigl[(k+\gamma)e^{-\gamma(u^i+c)+w_{q^i}-w_q}-k\bigr]_+
 =\frac{kAe^{-ku^i}}{\gamma}\bigl[e^{\gamma(d_q^i(w)-u^i)}-1\bigr]_+
\end{equation}
for $i\in\calI(q)$ (and $m_q^i=0$ otherwise), matching Section~\ref{sec:cap-price}.

\section{Stationary values, participation prices and fill rates}
\label{app:contract-technical}
\subsection{The long-run value and its derivatives}\label{app:stationary-sensitivities}

For each strictly positive column vector $z=(z_q)_{q\in\calQ}$, let
$\mathscr T_\tau z$ denote the solution of \eqref{eq:phi} at remaining time
$\tau$ from initial data $z$ (so $\phi(\tau)=\mathscr T_\tau z$ and
$w(\tau)=\log(\mathscr T_\tau z)$ when $z_q=e^{\gamma L(q)}$), where vector
operations act componentwise and $\one$ denotes the all-ones column vector. In
\eqref{eq:F}, $F_q(w)=\Phi_q(e^w)/e^{w_q}$, and the stationary
certainty-equivalent rate $G(c,u)$ relates to the ergodic growth exponent
$r(c,u)$ via
\begin{equation}\label{eq:G-def}
 G(c,u)=-\frac{r(c,u)}{\gamma}.
\end{equation}

\begin{theorem}[Stationary value, convergence, and sensitivities]\label{thm:ergodic}
Fix finite quote bands \eqref{eq:bands} and $c\geq0$.
\begin{enumerate}[label=(\roman*)]
\item There exist a unique $r\in\R$ and a unique $h>0$ normalized by $h_0=1$
solving
\begin{equation}\label{eq:eigen}
 \Phi(h;c,u)=rh,\qquad F(\log h;c,u)=r\one ,
\end{equation}
with stationary relative log-value vector $w^\infty=\log h$ ($w_0^\infty=0$)
and stationary optimal quotes
$\delta_q^{i,\infty}=\delta_q^i(w^\infty)=\clip_{[\ell^i,u^i]}d_q^i(w^\infty)$.

\item For every fixed $z>0$, there exist a scalar $b(z;c,u)$ continuous in
$(c,u)$ and a rate $\kappa>0$ such that, uniformly over $q\in\calQ$ and locally
uniformly in $(c,u)$,
\begin{equation}\label{eq:expansion}
 \log(\mathscr{T}_\tau z)_q
 =r\tau+\log h_q+b(z;c,u)+O(e^{-\kappa\tau}),
\end{equation}
so finite-horizon optimal quotes converge to $\delta^{\infty}$ at rate
$O(e^{-\kappa\tau})$ as $\tau\to\infty$. Holding the quotes at $\delta^\infty$
attains the rate $G(c,u)$ from every initial inventory, and no admissible
policy achieves a larger limit superior of the certainty equivalent per unit
time.

\item The eigenpair $(r,\log h)$ is continuously differentiable in $(c,u)$
(with right-hand derivative at $c=0$). Evaluating \eqref{eq:two-rates} and
\eqref{eq:shadow} at $w^\infty=\log h$ gives the stationary rates and shadow
values. These rates define the stationary physical and tilted generators
$\mathcal L$ and $\wh{\mathcal L}$. The tilted generator has a unique invariant
probability row vector $\wh\pi=(\wh\pi_q)_{q\in\calQ}$ satisfying
$\wh\pi\wh{\mathcal L}=0$, $\sum_q\wh\pi_q=1$, and
\begin{equation}\label{eq:G-derivatives}
 G_c=\wh z=\sum_q\wh\pi_q\sum_{i\in\calI(q)}\wh\lambda_q^i>0,
 \qquad
 G_{u^i}=\sum_{q:\,i\in\calI(q)}\wh\pi_q m_q^i(w^\infty;c,u)\geq0.
\end{equation}
\end{enumerate}
\end{theorem}

Setting $z_q=e^{\gamma L(q)}$ and dividing \eqref{eq:expansion} by $-\gamma$
gives $B^0(c,u)=-b(z;c,u)/\gamma$ and $B^q(c,u)=B^0(c,u)-w_q^\infty/\gamma$ in
\eqref{eq:CE-expansion}. Suppose the outside option at initial inventory $q=q_0$
satisfies, with $G_{\mathrm{out}}$ and $B_{\mathrm{out}}^q$ held fixed as
proposed limits vary,
\begin{equation}\label{eq:outside-expansion}
 \CE_{\mathrm{out},T}^q=T G_{\mathrm{out}}+B_{\mathrm{out}}^q+o(1).
\end{equation}

\begin{corollary}[Minimum rebate at long horizons]\label{cor:root}
Fix $G_{\mathrm{out}}$. If $G(c,u)=G_{\mathrm{out}}$ admits a
positive root $c^*$, that root is unique and locally continuously
differentiable in $u$, with $\partial_{u^i}c^*=-G_{u^i}/G_c$. Under
\eqref{eq:outside-expansion}, the finite-horizon participation rebate
$c_T^*(u)$ is finite and positive for all sufficiently large $T$ and satisfies
\eqref{eq:root-expansion}.
\end{corollary}

Appendices~\ref{app:contraction} and~\ref{app:ergodic-corollaries} prove
Theorem~\ref{thm:ergodic} and Corollary~\ref{cor:root}. Multiplying physical
jump rates by $e^{-\gamma(\delta_q^i+c)}h_{q^i}/h_q$ is the change of measure
generated by $h$. At the stationary quotes, \eqref{eq:eigen} is a
multiplicative Poisson equation of the type studied by
\citet{KontoyiannisMeyn2003}, here with a weight $e^{-\gamma(\delta_q^i+c)}$ on
each fill in addition to the state rate $a_q$, and \citet{Borkar2001} gives a
related sensitivity formula for risk-sensitive costs. For related
infinite-horizon risk-sensitive control of diffusions, see
\citet{FlemingMcEneaney1995} and \citet{FlemingSheu2000}, and for a long-horizon expansion
of value functions for control on finite graphs, see \citet{GueantManziuk2020}.

\subsection{Interior quotes and large rebates}\label{sec:interior-benchmark}
Let $\pi$ and $\wh\pi$ denote the invariant laws of the stationary physical and
tilted generators $\mathcal L$ and $\wh{\mathcal L}$.

\begin{corollary}[Actual fills, weighted fills and the price of participation]\label{cor:interior-tilt}
\textup{(i)} If every stationary optimal quote lies strictly inside
$(\ell^i,u^i)$, then with $\beta=k/(k+\gamma)$,
\begin{equation}\label{eq:interior-tilt}
 \wh{\mathcal L}=\beta\mathcal L,\qquad
 \wh\pi=\pi,\qquad G_c=\beta\zt.
\end{equation}
\textup{(ii)} Suppose $Q\ge2$ and both sides share $[\ell,u]$. As $c\to\infty$,
\begin{align}
 \wh z(c,u)&=2\gamma\{U_\ell-G(c,u)\}\bigl\{1+O(e^{-2\gamma c})\bigr\},
 \qquad \wh\pi_{-Q}+\wh\pi_Q=1-O(e^{-2\gamma c}),\label{eq:saturation-tilt}\\
 \frac{G_u(c,u)}{G_c(c,u)}&\longrightarrow
 \frac12+\frac{k}{2\gamma}\,\frac{\Delta_Q}{\Delta_Q+\lambda_u}.\label{eq:saturation-slope}
\end{align}
At $q=0$, both quotes have limiting arrival rate
$\lambda_0^\infty=\min\{\lambda_\ell,\max\{\lambda_u,
(k+\gamma)(\lambda_\ell-a_Q)/(2\gamma)\}\}$. Writing $\omega=\lambda_u/\lambda_\ell$
and $Y_\omega=\sum_{j=0}^{Q-1}\omega^j$, the physical fill rate satisfies
\begin{equation}\label{eq:limit-turnover}
 \zt(c,u)=\zt_\infty(u)+O(e^{-2\gamma c}),\qquad
 \zt_\infty(u):=\frac{4\lambda_0^\infty Y_\omega}
        {1+2(\lambda_0^\infty/\lambda_\ell)Y_\omega}>0.
\end{equation}
\textup{(iii)} Under part~\textup{(ii)}, along the participation frontier
($0<c_\infty^*(u)<\infty$) of Corollary~\ref{cor:near-ceiling} as
$G_{\mathrm{out}}\uparrow U_\ell$,
\begin{equation}\label{eq:near-ceiling-slopes}
 \frac{\partial c_\infty^*}{\partial G_{\mathrm{out}}}
   =\frac{1}{\wh z}\sim\frac{1}{2\gamma(U_\ell-G_{\mathrm{out}})},
 \qquad
 (c_\infty^*)'(u)\longrightarrow
 -\frac12-\frac{k}{2\gamma}\,\frac{\Delta_Q}{\Delta_Q+\lambda_u}.
\end{equation}
\end{corollary}

Appendices~\ref{app:ergodic-corollaries} and~\ref{app:saturation-rate} prove
Corollary~\ref{cor:interior-tilt} alongside Theorem~\ref{thm:saturation-rate}
and Corollary~\ref{cor:near-ceiling}.

\subsection{Physical inventory and fill rates}\label{app:turnover-methods}
Because every active transition under the stationary optimal policy has
strictly positive arrival rate, $\pi$ is uniquely determined by detailed
balance,
\begin{equation}\label{eq:pi}
 \frac{\pi_{q+1}}{\pi_q}=\frac{\lambda_q^b}{\lambda_{q+1}^a},
 \qquad -Q\leq q<Q,\qquad \sum_{q=-Q}^{Q}\pi_q=1,
\end{equation}
and the stationary fill rate is $\zt=\pi a^{\mathrm{fill}}$ for the column vector
$a_q^{\mathrm{fill}}=\sum_{i\in\calI(q)}\lambda_q^i$.

\begin{proposition}[Finite-horizon physical averages]\label{prop:physical-limit}
Fix contract parameters and terminal charge $L$ under finite quote bands
\eqref{eq:bands}, and let $Z_T$ count executions under the finite-horizon
optimal policy from $q_0\in\calQ$. For every $f:\calQ\to\R$, there exist
constants $C,C_f<\infty$ independent of $T\geq1$ and $q_0$ (and locally uniform
in $(c,u)$) such that
\begin{align}
 \left|\frac{\E Z_T}{T}-\zt\right|&\leq\frac{C}{T},\label{eq:volume-limit}\\
 \left|\frac1T\E\int_0^T f(q_t)\dd t-\sum_q\pi_qf(q)\right|
 &\leq\frac{C_f}{T},\label{eq:inventory-average-limit}
\end{align}
so finite-horizon fill rates, mean squared inventory, and two-sided quoting
time converge to \eqref{eq:outcomes} at rate $O(T^{-1})$.
\end{proposition}

Appendix~\ref{app:physical-limit} proves Proposition~\ref{prop:physical-limit}.

\subsection{Fixed payments and per-fill pay}\label{app:payment-methods}
When transfers must be nonnegative, as noted after \eqref{eq:net-outlay}, the
smallest top-up $\zeta_+^*$ and total outlay $\Pi_+$ are
\begin{equation}\label{eq:stipend-only-outlay}
 \zeta_+^*(c,u)=[G_{\mathrm{out}}-G(c,u)]_+,\qquad
 \Pi_+(c,u)=c\zt(c,u)+[G_{\mathrm{out}}-G(c,u)]_+.
\end{equation}

Proposition~\ref{prop:compensation-form} in Section~\ref{sec:liquidity} gives
the cost of per-fill pay relative to fixed payments, and
Appendix~\ref{app:compensation-form} proves it.

\section{Proofs of the control, long-horizon, and ceiling results}\label{app:proofs}

Appendices~\ref{app:finite}--\ref{app:horizon-saturation} prove the control,
sensitivity, ergodic, and ceiling results of Sections~\ref{sec:model}--\ref{sec:ergodic}
and Appendices~\ref{app:model-methods} and~\ref{app:contract-technical};
Propositions~\ref{prop:physical-limit} and~\ref{prop:compensation-form} are
proved in Appendix~\ref{app:contract-proofs}.

\subsection{Finite-horizon existence, regularity, and verification}\label{app:finite}
Following \citet{GLFT2013}, we apply the exponential-utility reduction under
the finite, nondegenerate quote bands \eqref{eq:bands}, verify optimality of
the projected quotes in Theorem~\ref{thm:finite}, and derive the tilted
probability law in \eqref{eq:density}.

\paragraph{Existence, positivity, and regularity.}
The maximum in \eqref{eq:H} defines $H_i$ for all real arguments. Write
$J_i(d;x,x')=Ae^{-kd}\{x-e^{-\gamma(d+c)}x'\}$ in \eqref{eq:H} and
$\lambda_{\max}=\max_{i=a,b}Ae^{-k\ell^i}$. Linearity of $J_i$ in $(x,x')$ on
the compact band $[\ell^i,u^i]$ makes $H_i$ and $\Phi$ in \eqref{eq:phi}
globally Lipschitz on $\R^2$ and $\R^{2Q+1}$, giving a unique global solution
$\phi$ on $[0,\infty)$. If $x\ge0$ and $x_q=0$, then
$H_i(0,x_{q^i})\le0\le\Phi_q(x)$, so the nonnegative orthant is forward
invariant. For every $x\ge0$, $H_i(x_q,x_{q^i})\le\lambda_{\max}x_q$, hence,
since $a_q\ge0$ and $|\calI(q)|\le2$, $\phi_q'\ge-2\lambda_{\max}\phi_q$ and ODE
comparison yields
\[
 \phi_q(\tau)\geq\phi_q(0)e^{-2\lambda_{\max}\tau}>0\qquad(\tau\ge0),
\]
so $w=\log\phi$ in \eqref{eq:reduction} is well defined and satisfies
\eqref{eq:two-rates}--\eqref{eq:F}. For $x,x'>0$ ($w_q=\log x$,
$w_{q^i}=\log x'$), differentiating $J_i$ in $d$ via \eqref{eq:projection} gives
\[
 \partial_d J_i(d;x,x')
 =Ae^{-kd}\bigl\{(k+\gamma)e^{-\gamma(d+c)}x'-kx\bigr\}
 =kAe^{-kd}x\bigl\{e^{\gamma(d_q^i(w)-d)}-1\bigr\},
\]
which is positive for $d<d_q^i(w)$ and negative for $d>d_q^i(w)$, making
$\delta_q^i(w)=\clip_{[\ell^i,u^i]}d_q^i(w)$ the unique maximizer on
$[\ell^i,u^i]$. After rescaling $[\ell^i,u^i]$ to $[0,1]$, we apply the compact-choice
envelope theorem \citep[Corollary~4]{MilgromSegal2002}. Because the maximizer
is unique and continuous in $(x,x',c,u^i)$, $H_i$ is continuously
differentiable in $(x,x',c,u^i)$ on $x,x'>0$, with
derivatives obtained by differentiating $J_i$ at $d=\delta_q^i(w)$ and with
$\partial_{u^i}H_i=[\partial_dJ_i(u^i;x,x')]_+$. Hence $\Phi$ is continuously
differentiable in $(x,c,u^a,u^b,\sigma^2)$ on the positive orthant, where
$\phi$ stays, and differentiable dependence of solutions of ordinary
differential equations on parameters makes $(\phi,w)$ continuously
differentiable in $(c,u^a,u^b,\sigma^2)$ (with right-hand derivatives at $c=0$
and $\sigma^2=0$ via a local signed-parameter ODE extension).

\paragraph{Stochastic verification and tilted law.}
Under any admissible predictable policy $\delta$, write $q=q_{t-}$ and
$\tau=T-t$. Applying jump It\^o's formula to
$U_t=-e^{-\gamma Y_t}\phi_{q_t}(T-t)$ and substituting \eqref{eq:phi} gives
\begin{align*}
 \dd U_t&=e^{-\gamma Y_{t-}}\Bigl[\phi'_q(\tau)-a_q\phi_q(\tau)
  +\sum_{i\in\calI(q)}J_i\bigl(\delta_t^i;\phi_q(\tau),\phi_{q^i}(\tau)\bigr)\Bigr]\dd t
  +\dd M_t^{\mathrm{loc}}\\
 &=-e^{-\gamma Y_{t-}}\sum_{i\in\calI(q)}
  \Bigl\{H_i\bigl(\phi_q(\tau),\phi_{q^i}(\tau)\bigr)
  -J_i\bigl(\delta_t^i;\phi_q(\tau),\phi_{q^i}(\tau)\bigr)\Bigr\}\dd t
  +\dd M_t^{\mathrm{loc}},
\end{align*}
where $M^{\mathrm{loc}}$ is a local martingale and the drift is nonpositive and
vanishes under $\delta^*$ in \eqref{eq:projection}. Set
$m=\max_{i=a,b}[-c-\ell^i]_+\ge0$. Every stopping time $\rho\le T$ then
satisfies
\[
 Y_\rho\geq Y_0+\int_0^\rho\sigma q_{s-}\dd W_s-m Z_\rho
 \implies
 \sup_{\rho\le T}\E|U_\rho|^p<\infty\quad(\forall p>1),
\]
by H\"older's inequality, bounded exponential moments of the Brownian integral,
and domination of $Z_\rho$ by a $\mathrm{Poisson}(2\lambda_{\max}T)$ variable.
Uniform integrability of $\{U_\rho:\rho\le T\}$ upgrades $U$ from a local to a
true supermartingale (a true martingale under $\delta^*$): since
$\phi_q(0)=e^{\gamma L(q)}$,
\[
 \E\bigl[-e^{-\gamma(Y_T-L(q_T))}\bigr]
 =\E[U_T]\leq U_0=-e^{-\gamma Y_0}\phi_{q_0}(T),
\]
with equality under $\delta^*$ in \eqref{eq:projection}, proving
\eqref{eq:reduction} and optimality of $\delta^*$. Replacing $\delta^*$ by fixed
stationary quotes $\delta_q^i\in[\ell^i,u^i]$ in the same calculation gives
policy value $-e^{-\gamma y}(e^{TB^\delta}z)_q$ ($z_q=e^{\gamma L(q)}$) for the
matrix $B^\delta$ with $(B^\delta)_{qq}=a_q-\sum_{i\in\calI(q)}Ae^{-k\delta_q^i}$
and $(B^\delta)_{q,q^i}=Ae^{-(k+\gamma)\delta_q^i-\gamma c}$; matrices with
nonnegative off-diagonal entries are called cooperative (or Metzler) below.
Under $\delta^*$ from
$Y_0=0$, $M_t=U_t/U_0$ in \eqref{eq:conditional-density} is a true mean-one
martingale satisfying
\[
 \frac{\dd M_t}{M_{t-}}=-\gamma\sigma q_{t-}\dd W_t
 +\sum_{i\in\calI(q_{t-})}\bigl(R_{q_{t-}}^i(T-t)-1\bigr)
  \bigl\{\dd N_t^i-\lambda_{q_{t-}}^i(T-t)\dd t\bigr\},
\]
so Girsanov's theorem \citep[Chapter~III]{JacodShiryaev2003} yields the stated
$\wh{\mathbb P}_T$-Brownian motion $\wh W$ and tilted generator
$\wh{\mathcal L}(T-t)$.

\subsection{Proof of Theorem~\ref{thm:participation}}\label{app:participation}
Fix $q_0\in\calQ$, $T>0$, and the contract, writing $D_wF$ for the Jacobian in
$w$ and subscripts $c,u^i,\sigma^2$ on $F$ for partial derivatives at fixed $w$.

\paragraph{Derivatives of the Hamiltonian and value.}
Normalizing $J_i$ of Appendix~\ref{app:finite} by $e^{w_q}$ gives
$J_q^i(d;w,c)=Ae^{-kd}\{1-e^{-\gamma(d+c)+w_{q^i}-w_q}\}$, so
$F_q(w;c,u)=a_q-\sum_{i\in\calI(q)}\max_{d\in[\ell^i,u^i]}J_q^i(d;w,c)$ in
\eqref{eq:F}. Writing $\wh{\mathcal L}[w]$ for the generator with tilted rates
$\wh\lambda_q^i$ in \eqref{eq:two-rates} evaluated at $w$ (so
$\wh{\mathcal L}[w(\tau)]=\wh{\mathcal L}(\tau)$ and
$\wh{\mathcal L}[w^\infty]=\wh{\mathcal L}$), the envelope theorem of
Appendix~\ref{app:finite} and \eqref{eq:shadow} yield
\begin{equation}\label{eq:F-derivatives}
 D_wF(w;c,u)=\wh{\mathcal L}[w],\quad
 (F_c)_q=-\gamma\sum_{i\in\calI(q)}\wh\lambda_q^i,\quad
 (F_{u^i})_q=-\gamma m_q^i,\quad
 (F_{\sigma^2})_q=\frac{\gamma^2 q^2}{2}.
\end{equation}
For $x\in\{c,u^a,u^b,\sigma^2\}$, differentiating \eqref{eq:F} via
Theorem~\ref{thm:finite} shows that
$v(\tau)=\partial_x w(\tau;c,u)=-\gamma\partial_x\CE_\tau(c,u)$ solves
\begin{equation}\label{eq:participation-tangent}
 v'(\tau)=\wh{\mathcal L}(\tau)v(\tau)+F_x(w(\tau);c,u),
 \qquad v(0)=0.
\end{equation}
Setting $b(t)=v(T-t)$ gives
$\partial_t b(t)+\wh{\mathcal L}(T-t)b(t)=-F_x(w(T-t);c,u)$ with $b(T)=0$, so
Dynkin's formula under $\wh{\mathbb P}_T$ for the time-dependent generator
$\wh{\mathcal L}(T-t)$, which follows by compensating the jumps of
$b_{q_t}(t)$ at the rates of $\wh{\mathcal L}(T-t)$
\citep[Theorem~II.1.8]{JacodShiryaev2003}, yields
\begin{align*}
 -v_{q_0}(T)&=\wh\E_T[b_{q_T}(T)]-b_{q_0}(0)
  =-\wh\E_T\int_0^T\bigl(F_x(w(T-t);c,u)\bigr)_{q_{t-}}\dd t\\
 \implies
 \partial_x\CE_T^{q_0}(c,u)&=-\frac{1}{\gamma}v_{q_0}(T)
  =\wh\E_T\int_0^T
   \Bigl[-\frac{1}{\gamma}\bigl(F_x(w(T-t);c,u)\bigr)_{q_{t-}}\Bigr]\dd t.
\end{align*}
Substituting \eqref{eq:F-derivatives} together with the
$\wh{\mathbb P}_T$-compensator identity \citep[Chapter~II]{JacodShiryaev2003}
\[
 \wh\E_T\int_0^T\sum_{i\in\calI(q_{t-})}\wh\lambda_{q_{t-}}^i(T-t)\dd t
 =\wh\E_T Z_T>0
\]
(strictly positive since $|\calI(q)|\ge1$ and $\wh\lambda_q^i>0$) establishes
\eqref{eq:Cc}--\eqref{eq:Csigma}.

\paragraph{Participation.}
Set $H(c,u)=\CE_T^{q_0}(c,u)-\CE_{\mathrm{out},T}^{q_0}$ with fixed outside
value. Since $H_c=\wh\E_T Z_T>0$, continuity from Theorem~\ref{thm:finite} and
the $C^1$ implicit function theorem give a unique positive locally $C^1$ root
$c_T^*(u)$ satisfying \eqref{eq:finite-slope} whenever
$H(0,u)<0\le H(c_1,u)$ for some $c_1<\infty$, and $c_T^*(u)=0$ locally when
$H(0,u)>0$. At a boundary point $u_0$ with $H(0,u_0)=0$, the local ODE
extension of Appendix~\ref{app:finite} defines a $C^1$ root $\bar c(u)$ with
$c_T^*(u)=\max\{0,\bar c(u)\}$ locally and right directional derivative along
$\eta=(\eta_a,\eta_b)$ given by
\[
 D_\eta^+ c_T^*(u_0)
 =\max\Bigl\{0,\ -\sum_{i=a,b}\frac{H_{u^i}(0,u_0)}{H_c(0,u_0)}\eta_i\Bigr\}.
\]

\subsection{Stationary value and exponential convergence}\label{app:contraction}
To prove Theorem~\ref{thm:ergodic}, we establish a Dobrushin contraction
\citep{GaubertQu2015} for relative log values of the positive homogeneous flow
$\mathscr T_\tau$ \citep{GaubertGunawardena2004,Nussbaum1994}. Risk-sensitive
control of Markov chains is studied by \citet{HowardMatheson1972},
\citet{GhoshSaha2014}, \citet{WeiChen2016}, and \citet{BiswasPradhan2022}.
\citet{GueantManziuk2020} study control on finite graphs.
Let $(c,u)$ vary over any compact neighborhood where quote bands remain finite
and nondegenerate, with $A,k,\gamma>0$ and $\sigma\ge0$ fixed, $n=2Q+1$, and
$z$ in a compact subset of $(0,\infty)^n$.

\paragraph{Step 1. Global Dobrushin contraction.}
For $x\in(0,\infty)^n$ with optimal quotes at $w=\log x$, the envelope theorem
of Appendix~\ref{app:finite} gives
\[
 (D\Phi(x))_{qq}=a_q-\sum_{i\in\calI(q)}\lambda_q^i,\qquad
 (D\Phi(x))_{q,q^i}=\lambda_q^i e^{-\gamma(\delta_q^i+c)},
\]
which are uniformly bounded with active off-diagonal entries bounded between
constants $0<\underline b\le\overline b<\infty$ independently of $x$. Fix
cooperative irreducible tridiagonal matrices $B_-\le D\Phi(x)\le B_+$ with
off-diagonal entries $\underline b$ and $\overline b$ on active transitions. For $K_\tau(z)=D_z\mathscr T_\tau(z)$
($K'_\tau=D\Phi(\mathscr T_\tau z)K_\tau$, $K_0=I$), cooperative ODE comparison
via
\begin{align*}
 (K_\tau-e^{\tau B_-})'
 &=D\Phi(\mathscr T_\tau z)(K_\tau-e^{\tau B_-})
   +\bigl(D\Phi(\mathscr T_\tau z)-B_-\bigr)e^{\tau B_-}
  \implies K_\tau(z)\geq e^{\tau B_-}\geq 0,\\
 (e^{\tau B_+}-K_\tau)'
 &=B_+(e^{\tau B_+}-K_\tau)+\bigl(B_+-D\Phi(\mathscr T_\tau z)\bigr)K_\tau
  \implies K_\tau(z)\leq e^{\tau B_+},
\end{align*}
and irreducibility of $B_-$ \citep[Theorem~2.7]{Seneta1981} give constants
$0<\epsilon<E<\infty$ at $\tau_0>0$ such that
\[
 \epsilon\leq(e^{\tau_0 B_-})_{qj}\leq(K_{\tau_0}(z))_{qj}
 \leq(e^{\tau_0 B_+})_{qj}\leq E
 \qquad(\forall z>0,\ q,j\in\calQ).
\]
By Euler's identity $K_{\tau_0}(z)z=\mathscr T_{\tau_0}(z)$,
$\mathcal T(w)=\log\mathscr T_{\tau_0}(e^w)$ has row-stochastic Jacobian $P(w)$
satisfying, for $\beta_0=\epsilon/E\in(0,1)$ and
$\varpi_j(w)=e^{w_j}/\sum_l e^{w_l}$,
\[
 P_{qj}(w)=\frac{(K_{\tau_0}(e^w))_{qj}e^{w_j}}{(\mathscr T_{\tau_0}(e^w))_q}
 \geq\beta_0\varpi_j(w)
 \implies
 \osc\bigl(P(w)v\bigr)\leq(1-\beta_0)\osc(v),
\]
where $\osc(v)=\max_q v_q-\min_q v_q$ (upon subtracting
$\beta_0\one\varpi(w)^{\mathsf T}$); integrating along segments yields
Dobrushin's inequality \citep{GaubertQu2015,Nussbaum1994}:
\begin{equation}\label{eq:contraction}
 \osc(\mathcal T(w)-\mathcal T(\widetilde w))
 \leq(1-\beta_0)\osc(w-\widetilde w).
\end{equation}

\paragraph{Step 2. Eigenpair, smoothness, and envelope derivatives.}
On $E_0=\{w\in\R^n:w_0=0\}$ with norm $\osc(w)$,
$\overline{\mathcal T}(w)=\mathcal T(w)-\mathcal T(w)_0\one$ is a
$(1-\beta_0)$-contraction with unique fixed point $w^\infty\in E_0$. Since the
centered semigroup maps
$\overline{\mathcal T}_s(w)=\log\mathscr T_s(e^w)-(\log\mathscr T_s(e^w))_0\one$
commute with $\overline{\mathcal T}$, uniqueness gives
$\overline{\mathcal T}_s(w^\infty)=w^\infty$ for all $s\ge0$, and differentiating
at $s=0$ via \eqref{eq:F} yields \eqref{eq:eigen} with $h=e^{w^\infty}$:
\[
 \overline{\mathcal T}_s(w^\infty)=w^\infty\quad(\forall s\ge0)
 \implies
 F(w^\infty;c,u)=r\one,\qquad r:=F_0(w^\infty;c,u).
\]
Conversely, any normalized positive solution $(\tilde r,\tilde h)$ satisfies
$\mathscr T_{\tau_0}\tilde h=e^{\tilde r\tau_0}\tilde h$, making
$\log\tilde h\in E_0$ a fixed point of $\overline{\mathcal T}$ and forcing
$(\tilde r,\tilde h)=(r,h)$. By \eqref{eq:F-derivatives},
$D_wF(w^\infty)=\wh{\mathcal L}$ is irreducible with unique invariant row
$\wh\pi>0$ \citep{Norris1997}, so for the Jacobian of $(F(w;c,u)-r\one,\,w_0)$
at $(w^\infty,r)$,
\[
 \wh{\mathcal L}v=s\one,\quad v_0=0
 \implies s=\wh\pi\wh{\mathcal L}v=0
 \implies v=0.
\]
Global uniqueness identifies the local $C^1$ implicit-function branch (applied
on a two-sided neighborhood at $c=0$, since $F$ in \eqref{eq:F} and Steps~1--2
remain valid for slightly negative $c$) with $(r,w^\infty)$,
so $(r,\log h)$ is $C^1$ in $(c,u)$ and, for $x\in\{c,u^a,u^b\}$,
\[
 \wh{\mathcal L}w_x^\infty+F_x(w^\infty;c,u)=r_x\one
 \implies r_x=\wh\pi F_x(w^\infty;c,u),
\]
proving \eqref{eq:G-derivatives} with $G_c>0$ via \eqref{eq:G-def} and
\eqref{eq:F-derivatives}.

\paragraph{Step 3. Exponential convergence and transient offset.}
For $\overline w(\tau)=\log\mathscr T_\tau z-(\log\mathscr T_\tau z)_0\one$,
order preservation and homogeneity make
$\tau\mapsto\osc(\overline w(\tau)-w^\infty)$ nonincreasing, and continuity of
$w^\infty$ bounds $\osc(\log z-w^\infty)$ while keeping $\overline w(\tau)$ in a
bounded set where $F$ has one Lipschitz constant. Iterating
\eqref{eq:contraction} at multiples of $\tau_0$ with
$\kappa=-\log(1-\beta_0)/\tau_0>0$ therefore gives, uniformly over compact
positive $z$ and locally uniformly in $(c,u)$,
\[
 \overline w(\tau)=w^\infty+O(e^{-\kappa\tau}),\qquad
 \bigl(\log\mathscr T_\tau z\bigr)'_0
 =F_0(\overline w(\tau);c,u)=r(c,u)+O(e^{-\kappa\tau}),
\]
yielding $O(e^{-\kappa\tau})$ quote convergence via \eqref{eq:projection}.
Dominated convergence makes
\begin{equation}\label{eq:b-definition}
 b(z;c,u)=\log z_0+\int_0^\infty\{F_0(\overline w(s);c,u)-r(c,u)\}\dd s
\end{equation}
converge absolutely and continuously in $(c,u)$, proving \eqref{eq:expansion}
and \eqref{eq:CE-expansion} via \eqref{eq:G-def}. Finally, under fixed quotes
$\delta^\infty$, the fixed-policy verification of Appendix~\ref{app:finite} gives
value factors $e^{TB^\infty}z$ for $B^\infty=D\Phi(h)$ satisfying
$B^\infty h=\Phi(h)=rh$, so
\[
 \min_{q\in\calQ}\frac{z_q}{h_q}\,e^{rT}h
 \leq e^{TB^\infty}z
 \leq\max_{q\in\calQ}\frac{z_q}{h_q}\,e^{rT}h
\]
shows, after applying $-(\gamma T)^{-1}\log$, that $\delta^\infty$ attains the
rate $G=-r/\gamma$ from every starting inventory. No admissible policy exceeds
this rate in the limit superior, because Theorem~\ref{thm:finite} bounds the
certainty equivalent of every admissible policy on $[0,T]$ by $\CE_T^q(c,u)$
and \eqref{eq:CE-expansion} gives $\CE_T^q(c,u)/T\to G$.

\subsection{Participation roots and the interior stationary identity}
\label{app:ergodic-corollaries}
\paragraph{Proof of Corollary~\ref{cor:root}.}
Since $G_c>0$ by Theorem~\ref{thm:ergodic}\textup{(iii)}, $G(\cdot,u)$ is
strictly increasing, so any positive root $c^*=c_\infty^*(u)$ of
$G(c,u)=G_{\mathrm{out}}$ is unique. The implicit function theorem makes it
locally $C^1$ with $\partial_{u^i}c^*=-G_{u^i}/G_c$ in
\eqref{eq:ergodic-slope}. For any $\varepsilon\in(0,c^*)$ and $q=q_0$,
\eqref{eq:CE-expansion} and \eqref{eq:outside-expansion} transfer
$G(c^*-\varepsilon,u)<G_{\mathrm{out}}<G(c^*+\varepsilon,u)$ to $\CE_T^q$
and $\CE_{\mathrm{out},T}^q$ for large $T$, yielding a unique root
$c_T^*(u)\to c^*$ by Theorem~\ref{thm:participation}. Writing $\rho_T(c)=o(1)$
for the locally uniform remainder in \eqref{eq:CE-expansion}, equating
$\CE_T^q(c_T^*,u)=\CE_{\mathrm{out},T}^q$ gives
\begin{equation}\label{eq:root-balance-proof}
 T\{G(c_T^*,u)-G(c^*,u)\}
 =B_{\mathrm{out}}^q-B^q(c_T^*,u)+o(1)-\rho_T(c_T^*).
\end{equation}
Applying the mean value theorem
$G(c_T^*,u)-G(c^*,u)=G_c(\tilde c_T,u)(c_T^*-c^*)$ ($\tilde c_T\to c^*$) with
continuity of $B^q$ from Theorem~\ref{thm:ergodic}\textup{(ii)}--\textup{(iii)}
and $G_c(c^*,u)>0$ yields \eqref{eq:root-expansion}:
\[
 c_T^*(u)-c^*
 =\frac{B_{\mathrm{out}}^q-B^q(c^*,u)}{T G_c(c^*,u)}+o(T^{-1}).
\]

\paragraph{Proof of Corollary~\ref{cor:interior-tilt}(i).}
When $\delta_q^{i,\infty}=d_q^i(w^\infty)\in(\ell^i,u^i)$ on every active side,
\eqref{eq:ratio} and \eqref{eq:G-derivatives} give \eqref{eq:interior-tilt}:
\[
 R_q^i=\beta\quad\bigl(\forall q\in\calQ,\ i\in\calI(q)\bigr)
 \implies
 \wh{\mathcal L}=\beta\mathcal L,\quad
 \wh\pi=\pi,\quad
 G_c=\wh z=\beta\zt.
\]

\subsection{Rebate saturation and participation feasibility}
\label{app:saturation}

\begin{proof}[Proof of Proposition~\ref{prop:saturation}]
Set $D_q=a_q-n_q\lambda_\ell$, $z_q=e^{\gamma L(q)}>0$, and adjacency matrix
$N_{q,q'}=\one_{\{|q-q'|=1\}}$, so $U_{\ell,T}^q=-TD_q/\gamma-L(q)$ and
$U_\ell=-D_Q/\gamma$ in \eqref{eq:saturation-endpoint}.

\paragraph{Part (i).}
Taking $d=\ell$ in every maximum of \eqref{eq:H} gives $\Phi(x)\le B_\ell(c)x$
componentwise for the cooperative all-floor matrix
\begin{equation}\label{eq:floor-policy-matrix}
 B_\ell(c)=\diag(D_q)+\lambda_\ell e^{-\gamma(\ell+c)}N,
\end{equation}
so comparison yields $\phi(T;c,u)\le e^{TB_\ell(c)}z$. Conversely, since
$0<\lambda_q^i(\tau)\le\lambda_\ell$ and $\phi(\tau)>0$ in \eqref{eq:phi},
\[
 \phi'_q(\tau)-D_q\phi_q(\tau)
 =\sum_{i\in\calI(q)}\Bigl\{(\lambda_\ell-\lambda_q^i(\tau))\phi_q(\tau)
  +\lambda_q^i(\tau)e^{-\gamma(\delta_q^i(\tau)+c)}\phi_{q^i}(\tau)\Bigr\}>0,
\]
which combines with the upper bound to give
\begin{equation}\label{eq:finite-floor-squeeze}
 e^{D_qT}z_q<\phi_q(T;c,u)\leq\bigl(e^{TB_\ell(c)}z\bigr)_q
 \xrightarrow{c\to\infty} e^{D_qT}z_q.
\end{equation}
Applying $-\gamma^{-1}\log$ via \eqref{eq:reduction} gives
$\CE_T^q(c,u)<U_{\ell,T}^q$ and $\lim_{c\to\infty}\CE_T^q(c,u)=U_{\ell,T}^q$,
proving \eqref{eq:finite-saturation} by Theorem~\ref{thm:participation}. In
stationarity, let $r_\ell(c)$ be the dominant eigenvalue of the irreducible
cooperative matrix $B_\ell(c)$ and $v>0$ a left eigenvector for it \citep[Theorem~2.6]{Seneta1981}. Left-multiplying $rh=\Phi(h)\le B_\ell(c)h$ by
$v$ gives $r\le r_\ell(c)$, and evaluating \eqref{eq:F} and \eqref{eq:eigen} at
$q=Q$ ($0<\lambda_Q^a\le\lambda_\ell$, $\wh\lambda_Q^a>0$) gives the strict
lower bound in
\[
 D_Q=a_Q-\lambda_\ell<a_Q+\wh\lambda_Q^a-\lambda_Q^a=r(c,u)\leq r_\ell(c).
\]
Since $B_\ell(c)\to\diag(D_q)$ as $c\to\infty$ and
$D_q=a_q-2\lambda_\ell<D_Q$ for $|q|<Q$, eigenvalue continuity
\citep[Chapter~II]{Kato1995} yields
\[
 \lim_{c\to\infty}r_\ell(c)=\max_{q\in\calQ}D_q=D_Q=-\gamma U_\ell
 \implies
 G(c,u)<U_\ell,\quad \lim_{c\to\infty}G(c,u)=U_\ell,
\]
establishing \eqref{eq:stationary-saturation} via
Theorem~\ref{thm:ergodic}\textup{(iii)}.

\paragraph{Parts (ii) and (iii).}
Part~\textup{(ii)} follows directly from \eqref{eq:stationary-saturation}--\eqref{eq:finite-saturation}:
any outside trading contract sharing $(\ell,Q)$ (and $(T,q,L)$ at fixed maturity)
shares the ceiling \eqref{eq:saturation-endpoint} and lies strictly below it by
part~\textup{(i)}. For part~\textup{(iii)}, coupling any admissible policy
$\delta$ on the same price and arrival paths under $0\le R_T\le b_{\max}Z_T$ and
under constant rebate $b_{\max}$ (e.g.\ $b_{\max}=\max_{q,\,i\in\calI(q)}b_q^i$)
gives identical zero-rebate wealth $Y_T^0$ and terminal charge $L(q_T)$;
writing $\CE_T^{q,R}=-\gamma^{-1}\log\inf_\delta\E_{0,0,q}[e^{-\gamma(Y_T^0+R_T-L(q_T))}]$
for the market maker's maturity-$T$ certainty equivalent under $R_T$,
\begin{gather*}
 \E\bigl[-e^{-\gamma(Y_T^0+R_T-L(q_T))}\bigr]
 \leq\E\bigl[-e^{-\gamma(Y_T^0+b_{\max}Z_T-L(q_T))}\bigr]
 \leq -e^{-\gamma\CE_T^q(b_{\max},u)}\\
 \implies
 \CE_T^{q,R}\leq\CE_T^q(b_{\max},u)<U_{\ell,T}^q,\qquad
 \limsup_{T\to\infty}\frac{\CE_T^{q,R}}{T}\leq G(b_{\max},u)<U_\ell
\end{gather*}
via \eqref{eq:CE-expansion}. Constant rebates belong to this class and approach
both ceilings as $b_{\max}\to\infty$ by part~\textup{(i)}, proving sharpness,
while deterministic stipends shift certainty equivalents one-for-one.
\end{proof}

\subsection{The rate of saturation}
\label{app:saturation-rate}
With common floor $\ell$, write $\varepsilon=e^{-\gamma c}$,
$\lambda(d)=\lambda_d=Ae^{-kd}$, $\mu(d)=\lambda_d e^{-\gamma d}$, and
$\beta=k/(k+\gamma)=e^{-\gamma d_0}$. For $u>\ell$, define the side value
\begin{equation}\label{eq:side-value}
 \Psi_u(g)=\max_{\ell\leq d\leq u}\{\lambda(d)-\mu(d)g\},\qquad g\geq0.
\end{equation}

\begin{lemma}[Side value]\label{lem:side-value}
\begin{enumerate}
\item[(a)] The maximizer in \eqref{eq:side-value} is $\ell$ for
$g\leq\beta e^{\gamma\ell}$, $u$ for $g\geq\beta e^{\gamma u}$, and
$\gamma^{-1}\log(g/\beta)$ in between, giving $\Psi_u(g)=\lambda_\ell-\mu(\ell)g$
for $g\le\beta e^{\gamma\ell}$, $\Psi_u(g)=\lambda_u-\mu(u)g$ for
$g\ge\beta e^{\gamma u}$, and $(1-\beta)\lambda(\gamma^{-1}\log(g/\beta))$
in between.
\item[(b)] $\Psi_u$ is convex and strictly decreasing onto $(-\infty,\lambda_\ell]$,
with $\mu(u)(g'-g)\le\Psi_u(g)-\Psi_u(g')\le\mu(\ell)(g'-g)$ for $0\le g\le g'$,
and $\Psi_u^{-1}$ is $1/\mu(u)$-Lipschitz.
\item[(c)] For $y\leq(1-\beta)\lambda_u$,
$\Psi_u^{-1}(y)=\{\lambda_u-y\}/\mu(u)$.
\end{enumerate}
\end{lemma}

\begin{proof}
For $g\ge0$, differentiating $\lambda(d)-\mu(d)g$ in $d$ using
$k+\gamma=k/\beta$ gives
\[
 \partial_d\{\lambda(d)-\mu(d)g\}
 =\lambda(d)\{(k+\gamma)e^{-\gamma d}g-k\}
 =k\lambda(d)\Bigl(\frac{g}{\beta e^{\gamma d}}-1\Bigr),
\]
yielding (a) and, via $\Psi_u(\beta e^{\gamma u})=(1-\beta)\lambda_u$, part~(c);
envelope derivatives in $[-\mu(\ell),-\mu(u)]$ give (b).
\end{proof}

\paragraph{The stationary equation in ratio form.}
For the stationary pair $(r,h)$ of Theorem~\ref{thm:ergodic}, set
$g_q^i=\varepsilon h_{q^i}/h_q=e^{-\gamma c+w_{q^i}^\infty-w_q^\infty}$ on
active sides, so $\Psi_{u^i}(g_q^i)=\lambda_q^i-\wh\lambda_q^i$,
$d_q^i(w^\infty)=\gamma^{-1}\log(g_q^i/\beta)$ in \eqref{eq:projection}, and
$\wh\lambda_q^i=\mu(\delta_q^i)g_q^i$. Define the scaled ceiling gap
\begin{equation}\label{eq:gap-definition}
 \Theta=\Theta(c)=r-a_Q+\lambda_\ell=\gamma\{U_\ell-G(c,u)\},
\end{equation}
which decreases strictly and continuously to $0$ as $c\to\infty$ by
Theorem~\ref{thm:ergodic}\textup{(iii)} and Proposition~\ref{prop:saturation}.
Then $F(\log h)=r\one$ in \eqref{eq:eigen} becomes
\begin{equation}\label{eq:ratio-form}
 \sum_{i\in\calI(q)}\Psi_{u^i}(g_q^i)
   =\lambda_\ell-\Theta-(a_Q-a_q)\quad(q\in\calQ),
 \qquad
 g_q^bg_{q+1}^a=\varepsilon^2\quad(-Q\leq q<Q).
\end{equation}

\begin{proof}[Proof of Theorem~\ref{thm:saturation-rate}]
We establish the lower bound at $u_*$, solve the symmetric ratio recursion, and
derive the limiting tilted and physical laws in three steps.

\paragraph{Step 1: boundary and lower bound.}
Take $c$ large enough that $\Theta\le\beta\lambda_\ell$. At $q=Q$,
\eqref{eq:ratio-form} gives $\Psi_{u^a}(g_Q^a)=\lambda_\ell-\Theta\ge(1-\beta)\lambda_\ell$,
so Lemma~\ref{lem:side-value}(a) pins $\delta_Q^a=\ell$ with
$\Theta=\mu(\ell)g_Q^a$, and $g_{Q-1}^b g_Q^a=\varepsilon^2$ gives (along with
$-Q$)
\begin{equation}\label{eq:boundary-ratio}
 g_{Q-1}^b=\frac{\varepsilon^2}{g_Q^a}=\frac{\mu(\ell)\varepsilon^2}{\Theta},
 \qquad
 g_{-Q+1}^a=\frac{\mu(\ell)\varepsilon^2}{\Theta}.
\end{equation}
Since $Q\ge2$ and $\Psi_{u^a}(g_{Q-1}^a)\le\lambda_\ell$, \eqref{eq:ratio-form}
at $Q-1$ gives $\Psi_{u^b}(g_{Q-1}^b)\ge-\Theta-\Delta_Q$, so
Lemma~\ref{lem:side-value}(b)--(c) at $Q-1$ and $-Q+1$ (with
$u\mapsto\{\lambda_u+\Delta_Q+\Theta\}/\mu(u)$ increasing and
$u_*=\min(u^a,u^b)$) yields
\[
 \frac{\mu(\ell)\varepsilon^2}{\Theta}
 \leq\min_{i=a,b}\frac{\lambda_{u^i}+\Delta_Q+\Theta}{\mu(u^i)}
 =\frac{\lambda_{u_*}+\Delta_Q+\Theta}{\mu(u_*)}
 \implies
 \Theta\Bigl(1+\frac{\Theta}{\Delta_Q+\lambda_{u_*}}\Bigr)
 \geq\mathcal K(u_*)e^{-2\gamma c}.
\]

\paragraph{Step 2: common limit and part (i).}
When $u^a=u^b=u$ ($\Psi=\Psi_u$), reflection symmetry and uniqueness in
Theorem~\ref{thm:ergodic}\textup{(i)} give $h_{-q}=h_q$. Writing
$g_q^+=g_q^b$ ($0\le q<Q$) and $g_q^-=g_q^a$ ($1\le q\le Q$),
\eqref{eq:ratio-form} on $q\ge0$ becomes
\begin{align*}
 2\Psi(g_0^+)&=\lambda_\ell-\Theta-a_Q,\qquad
 \Psi(g_Q^-)=\lambda_\ell-\Theta,\qquad
 g_q^+g_{q+1}^-=\varepsilon^2\quad(0\leq q<Q),\\
 \Psi(g_q^+)+\Psi(g_q^-)&=\lambda_\ell-\Theta-(a_Q-a_q)\qquad(1\leq q\leq Q-1).
\end{align*}
Because $0<\Theta\le\Theta(0)$ and $a_Q\ge0$,
$\Psi(g_0^+)\in[(\lambda_\ell-\Theta(0)-a_Q)/2,\,\lambda_\ell/2]$ with
$\lambda_\ell/2<\Psi(0)$, trapping $g_0^+$ in a compact subset of $(0,\infty)$
by Lemma~\ref{lem:side-value}(b). Inductively for $1\le q\le Q-1$, if
$g_{q-1}^+\in[\underline g,\overline g]\subset(0,\infty)$, then for large $c$,
$g_q^-=\varepsilon^2/g_{q-1}^+<\beta e^{\gamma\ell}$ and
$\Psi(g_q^+)=-(a_Q-a_q)-\Theta+\mu(\ell)g_q^-<(1-\beta)\lambda_u$, so
Lemma~\ref{lem:side-value}(a),(c) gives
\begin{equation}\label{eq:accumulating-ratio}
 \delta_q^a=\ell,\qquad \delta_q^b=u,\qquad
 g_q^+=\frac{\lambda_u+(a_Q-a_q)+\Theta-\mu(\ell)g_q^-}{\mu(u)},
\end{equation}
keeping $g_q^+$ uniformly bounded away from $0$ and $\infty$. Substituting
\eqref{eq:accumulating-ratio} at $q=Q-1$ (where $0<g_{Q-1}^-=O(\varepsilon^2)$)
into $\Theta=\mu(\ell)\varepsilon^2/g_{Q-1}^+$ yields
\begin{equation}\label{eq:gap-exact}
 \Theta=\frac{\mu(\ell)\mu(u)\varepsilon^2}
             {\Delta_Q+\lambda_u+\Theta-\mu(\ell)g_{Q-1}^-}
 =\mathcal K(u)\varepsilon^2\bigl\{1+O(\varepsilon^2)\bigr\}.
\end{equation}
For general $(u^a,u^b)$, $G_{u^i}\ge0$ in \eqref{eq:G-derivatives} gives
$\Theta(c;u^a,u^b)\le\Theta(c;u_*,u_*)$, which combines with Step~1 to prove
\eqref{eq:saturation-rate}.

\paragraph{Step 3: tilted law and physical outcomes ($u^a=u^b=u$).}
For large $c$, $\wh\lambda_q^b=\mu(\delta_q^b)g_q^+\ge\mu(u)\underline g$
($0\le q<Q$), $\wh\lambda_q^a=\mu(\ell)g_q^-=O(\varepsilon^2)$ ($1\le q<Q$), and
$\wh\lambda_Q^a=\Theta\asymp\varepsilon^2$. Symmetry and detailed balance
$\wh\pi_q\wh\lambda_q^b=\wh\pi_{q+1}\wh\lambda_{q+1}^a$ give
\begin{align*}
 \wh\pi_q&\leq C\varepsilon^2\wh\pi_{q+1}\quad(0\le q<Q)
 \implies
 \wh\pi_{-Q}+\wh\pi_Q=1-O(\varepsilon^2),\quad
 \sum_{|q|\le Q-2}\wh\pi_q=O(\varepsilon^4),\\
 \wh z&=4\sum_{q=1}^Q\wh\pi_q\wh\lambda_q^a
 =4\wh\pi_Q\Theta+O(\varepsilon^4)
 =2\Theta\bigl\{1+O(\varepsilon^2)\bigr\},
\end{align*}
proving \eqref{eq:saturation-tilt} and part~(ii). In \eqref{eq:shadow},
$m_q^i=0$ on unloading sides, while
$\wh\pi_{Q-1}=\wh\pi_Q\Theta/\{\mu(u)g_{Q-1}^+\}$,
$g_{Q-1}^+\to(\Delta_Q+\lambda_u)e^{\gamma u}/\lambda_u$, and $G_c/\Theta\to2$
give \eqref{eq:saturation-slope}:
\[
 G_u=2\wh\pi_{Q-1}m_{Q-1}^b+O(\varepsilon^4)
 =\frac{2\wh\pi_Q\Theta}{\gamma}
  \Bigl(k+\gamma-\frac{ke^{\gamma u}}{g_{Q-1}^+}\Bigr)+O(\varepsilon^4)
 \implies
 \frac{G_u}{G_c}\longrightarrow
 \frac12+\frac{k}{2\gamma}\,\frac{\Delta_Q}{\Delta_Q+\lambda_u}.
\]
Finally, at $q=0$, $2\Psi(g_0^+)=\lambda_\ell-a_Q-\Theta$ and
Lemma~\ref{lem:side-value}(a)--(b) give $|g_0^+-g_0^*|\le\Theta/\{2\mu(u)\}$ for
$g_0^*=\Psi^{-1}((\lambda_\ell-a_Q)/2)$, whose maximizer has arrival rate
$\lambda_0^\infty$. Since, for large $c$, at every inventory with $1\le |q|\le Q-1$
the unloading quote is at $\ell$ and the accumulating quote is at $u$,
\eqref{eq:pi} with $\omega=\lambda_u/\lambda_\ell$ yields
\[
 \frac{\pi_q(c,u)}{\pi_0(c,u)}
 =\frac{\lambda_0^\infty}{\lambda_\ell}\omega^{|q|-1}+O(\Theta)\quad(q\neq0)
 \implies
 \zt(c,u)=\zt_\infty(u)+O(\Theta),
\]
proving \eqref{eq:limit-turnover} and part~(iii).
\end{proof}

\begin{proof}[Proof of Corollary~\ref{cor:near-ceiling}]
As $D=U_\ell-G_{\mathrm{out}}\downarrow 0$, the unique root $c_\infty^*(u)$ of
$\Theta(c)=\gamma D$ tends to infinity by Proposition~\ref{prop:saturation}, so
\eqref{eq:saturation-rate} gives $e^{-2\gamma c_\infty^*(u)}=O(D)$ and
\[
 2\gamma c_\infty^*(u)
 =\log\frac{\mathcal K(u_*)}{\gamma D}+O\bigl(e^{-2\gamma c_\infty^*(u)}\bigr)
 =\log\frac{\mathcal K(u_*)}{\gamma D}+O(D),
\]
proving \eqref{eq:near-ceiling-rebate}; combining
$\partial c_\infty^*/\partial G_{\mathrm{out}}=1/G_c$ (from differentiating
$G(c_\infty^*,u)=G_{\mathrm{out}}$) and $(c_\infty^*)'(u)=-G_u/G_c$ from
\eqref{eq:ergodic-slope} with \eqref{eq:saturation-tilt}--\eqref{eq:saturation-slope}
yields \eqref{eq:near-ceiling-slopes}.
\end{proof}

\subsection{Saturation at fixed maturity and participation relative to exit}
\label{app:horizon-saturation}

\begin{proof}[Proof of Proposition~\ref{prop:finite-saturation-rate}]
Keeping $D_q$, $z_q$, and $N$ from Appendix~\ref{app:saturation}, set
$D_{\rm f}=\diag(D_q)$, $B_0=\lambda_\ell e^{-\gamma\ell}N$, and
$\varepsilon=e^{-\gamma c}$ (so $B_\ell(c)=D_{\rm f}+\varepsilon B_0$). On
$\tau\in[0,T]$, \eqref{eq:finite-floor-squeeze} gives
\[
 (e^{\tau D_{\rm f}}z)_q\leq\phi_q(\tau;c,u)
 \leq\bigl(e^{\tau(D_{\rm f}+\varepsilon B_0)}z\bigr)_q,
\]
bounding $w_{q^i}(\tau)-w_q(\tau)$ uniformly in $\varepsilon\in[0,1]$. For all
sufficiently large $c$, \eqref{eq:projection} therefore pins every active quote
at $\ell$ throughout $[0,T]$, so Dyson's expansion yields
\[
 \phi(T;c,u)=e^{T(D_{\rm f}+\varepsilon B_0)}z
 =e^{TD_{\rm f}}z+\varepsilon\int_0^T e^{(T-s)D_{\rm f}}B_0 e^{sD_{\rm f}}z\dd s
  +O(\varepsilon^2).
\]
Dividing component $q$ by $e^{TD_q}z_q$ and applying $-\gamma^{-1}\log$ via
\eqref{eq:reduction} (analytic in $\varepsilon$ near $0$, so
$\partial_c\CE_T^q=\gamma C_{q,T}\varepsilon+O(\varepsilon^2)$) proves
\eqref{eq:finite-saturation-gap} with
\begin{equation}\label{eq:finite-saturation-coefficient}
 C_{q,T}=\frac{\lambda_\ell e^{-\gamma\ell}}{\gamma z_q}
 \sum_{i\in\calI(q)}z_{q^i}\int_0^T e^{(D_{q^i}-D_q)s}\dd s>0.
\end{equation}
\end{proof}

\begin{proof}[Proof of Corollary~\ref{cor:exit-linear}]
For a flat start, a common floor and finite upper limits, we first prove the
joint limit \eqref{eq:exit-joint-limit}, which holds for every $b>0$, every
terminal charge $L$, every $Q\ge1$ and either sign of $U_\ell$.
For $c=bT$ ($b>0$), set $\mu_-=\min_{i=a,b}Ae^{-(k+\gamma)u^i}>0$,
$\mu_+=\lambda_\ell e^{-\gamma\ell}$, and $\varepsilon_T=e^{-\gamma bT}$.
Because every $d\in[\ell,u^i]$ in \eqref{eq:phi} has physical rate at most
$\lambda_\ell$ and off-diagonal weight
$\varepsilon_T Ae^{-(k+\gamma)d}\ge\varepsilon_T\mu_-$, componentwise ODE
comparison of $\phi'(\tau)\ge(D_{\rm f}+\varepsilon_T\mu_-N)\phi(\tau)$ gives
the lower bound and \eqref{eq:finite-floor-squeeze} at $c=bT$ gives the upper
bound in
\begin{equation}\label{eq:exit-path-squeeze}
 \bigl(e^{T(D_{\rm f}+\varepsilon_T\mu_-N)}z\bigr)_0
    \leq \phi_0(T;bT,u)
    \leq \bigl(e^{T(D_{\rm f}+\varepsilon_T\mu_+N)}z\bigr)_0 .
\end{equation}
For $\mu\in\{\mu_-,\mu_+\}$, expand
$(e^{T(D_{\rm f}+\varepsilon_T\mu N)}z)_0=\sum_{m=0}^\infty I_m(\mu,T)$ over
$m$-jump nearest-neighbor paths $0=q_0,q_1,\dots,q_m$ in $\calQ$
($s_0=0,s_{m+1}=T$):
\[
 I_m(\mu,T)=\sum_{(q_1,\dots,q_m)}z_{q_m}(\mu\varepsilon_T)^m
 \int_{0<s_1<\cdots<s_m<T}
 \exp\Bigl\{\sum_{j=0}^m D_{q_j}(s_{j+1}-s_j)\Bigr\}\dd s_1\cdots\dd s_m\geq 0.
\]
Set $M_b=\max\{D_0,D_Q-\gamma bQ\}$ ($D_0=-2\lambda_\ell$, $D_Q=a_Q-\lambda_\ell$)
and $x_T=2\mu T\varepsilon_T\to0$. Keeping $m=0$ and the path $(0,1,\dots,Q)$
jumping on $(0,1)$ for $T\ge1$ gives the lower bound, while convexity of
$j\mapsto D_j-\gamma bj$ on $\{0,\dots,Q\}$ ($D_m-\gamma bm\le M_b$ for $m<Q$)
and $D_{q_j}\le D_Q$ for $m\ge Q$ give the upper bounds:
\begin{align*}
 \bigl(e^{T(D_{\rm f}+\varepsilon_T\mu N)}z\bigr)_0
 &\geq I_0(\mu,T)+I_Q(\mu,T)
  \geq z_0 e^{D_0 T}+\frac{z_Q\mu^Q}{Q!}e^{D_0-D_Q}e^{(D_Q-\gamma bQ)T},\\
 \sum_{m=0}^{Q-1}I_m(\mu,T)
 &\leq\|z\|_\infty e^{M_b T}\sum_{m=0}^{Q-1}\frac{(2\mu T)^m}{m!},\qquad
 \sum_{m=Q}^\infty I_m(\mu,T)
 \leq\|z\|_\infty e^{D_Q T}\frac{x_T^Q}{Q!}e^{x_T}.
\end{align*}
Since $e^{D_Q T}x_T^Q=(2\mu T)^Q e^{(D_Q-\gamma bQ)T}\le(2\mu T)^Q e^{M_b T}$,
taking $-(\gamma T)^{-1}\log$ in \eqref{eq:exit-path-squeeze} yields
\begin{equation}\label{eq:exit-joint-limit}
 \lim_{T\to\infty}\frac{\CE_T^0(bT,u)}{T}
 =-\frac{M_b}{\gamma}
 =\min\!\left\{\frac{2\lambda_\ell}{\gamma},\ U_\ell+bQ\right\}.
\end{equation}
When $L(0)=0$ and $U_\ell<0$, $U_{\ell,T}^0=2T\lambda_\ell/\gamma>0$ in
Proposition~\ref{prop:saturation} ensures a finite minimum participation rebate
$c^*_{T,\mathrm{exit}}(u)\in[0,\infty)$. For any $0<b_-<-U_\ell/Q<b_+$,
\eqref{eq:exit-joint-limit} and monotonicity in Theorem~\ref{thm:participation}
give, for all sufficiently large $T$,
\[
 \CE_T^0(b_-T,u)<0<\CE_T^0(b_+T,u)
 \implies
 b_-<\frac{c^*_{T,\mathrm{exit}}(u)}{T}<b_+,
\]
establishing \eqref{eq:exit-linear}.
\end{proof}

\section{Proofs of the volume and payment results}
\label{app:contract-proofs}

\subsection{Finite-horizon physical occupation}\label{app:physical-limit}

\begin{proof}[Proof of Proposition~\ref{prop:physical-limit}]
Write $\mathcal L_T(t)=\mathcal L(T-t)$ in \eqref{eq:inventory-generator} and
$(a_T^{\mathrm{fill}}(t))_q=\sum_{i\in\calI(q)}\lambda_q^i(T-t)$. By
Theorem~\ref{thm:ergodic}\textup{(ii)} (\eqref{eq:expansion}) and Lipschitz
continuity of $w\mapsto\delta_q^i(w)$ in \eqref{eq:projection} and
$d\mapsto Ae^{-kd}$ on $[\ell^i,u^i]$, there exists a constant $C_1<\infty$,
independent of $q_0$ and $T$ and locally uniform in $(c,u)$, such that, in
maximum row-sum and sup norms,
\begin{equation}\label{eq:physical-generator-approx}
 \|\mathcal L_T(t)-\mathcal L\|
 +\|a_T^{\mathrm{fill}}(t)-a^{\mathrm{fill}}\|_\infty
 \leq C_1e^{-\kappa(T-t)},\qquad 0\leq t\leq T.
\end{equation}
For any $f\in\R^{\calQ}$, irreducibility of $\mathcal L$
($\ker\mathcal L=\operatorname{span}\{\one\}$, $\pi\mathcal L=0$) gives a unique
Poisson solution $g_f=(\mathcal L-\one\pi)^{-1}((\pi f)\one-f)$,
\[
 \mathcal L g_f=(\pi f)\one-f,\qquad \pi g_f=0.
\]
For a constant $\Lambda$ that bounds the total jump rates near $(c,u)$,
$g_f=\Lambda^{-1}\{Zf-(\pi f)\one\}$ with $Z=(I-P_\Lambda+\one\pi)^{-1}$ the
fundamental matrix of the uniformized chain $P_\Lambda=I+\Lambda^{-1}\mathcal L$,
so continuity of $Z$ in $P_\Lambda$ \citep[Theorem~2]{Schweitzer1968} bounds
$\|g_f\|_\infty$ locally uniformly in $(c,u)$.
Substituting $f(q_t)=\pi f-(\mathcal L g_f)_{q_t}$ and
$\mathcal L=\mathcal L_T(t)-(\mathcal L_T(t)-\mathcal L)$ into Dynkin's formula
$\E[g_f(q_T)]-g_f(q_0)=\E\int_0^T(\mathcal L_T(t)g_f)_{q_t}\dd t$
for the time-dependent generator $\mathcal L_T(t)$, which follows by
compensating the jumps \citep[Theorem~II.1.8]{JacodShiryaev2003}, and applying \eqref{eq:physical-generator-approx}
with $\int_0^T e^{-\kappa(T-t)}\dd t\le\kappa^{-1}$ gives
\begin{align*}
 \E\int_0^T f(q_t)\dd t-T(\pi f)
 &=g_f(q_0)-\E[g_f(q_T)]
   +\E\int_0^T\bigl((\mathcal L_T(t)-\mathcal L)g_f\bigr)_{q_t}\dd t\\
 \implies
 \left|\E\int_0^T f(q_t)\dd t-T(\pi f)\right|
 &\leq\Bigl(2+\frac{C_1}{\kappa}\Bigr)\|g_f\|_\infty,
\end{align*}
proving \eqref{eq:inventory-average-limit} for $T\ge1$ upon dividing by $T$.
Finally, by the compensator identity
$\E Z_T=\E\int_0^T(a_T^{\mathrm{fill}}(t))_{q_t}\dd t$ and
$\zt=\pi a^{\mathrm{fill}}$, setting $g=g_{a^{\mathrm{fill}}}$ and applying the
bound above at $f=a^{\mathrm{fill}}$ together with
\eqref{eq:physical-generator-approx} yields
\begin{align*}
 |\E Z_T-T\zt|
 &\leq\left|\E\int_0^T a^{\mathrm{fill}}(q_t)\dd t-T\zt\right|
   +\E\int_0^T\|a_T^{\mathrm{fill}}(t)-a^{\mathrm{fill}}\|_\infty\dd t\\
 &\leq\Bigl(2+\frac{C_1}{\kappa}\Bigr)\|g\|_\infty+\frac{C_1}{\kappa},
\end{align*}
establishing \eqref{eq:volume-limit} for $T\ge1$ upon dividing by $T$.
\end{proof}

\subsection{The cost of per-fill pay}
\label{app:compensation-form}

\begin{proof}[Proof of Proposition~\ref{prop:compensation-form}]
Minimizing the transfer $\zeta$ subject to $G(c,u)+\zeta\ge G_{\mathrm{out}}$
yields \eqref{eq:accepting-transfer}--\eqref{eq:net-outlay} (and
\eqref{eq:stipend-only-outlay} when $\zeta\ge0$ is required).

\paragraph{Part (i).}
By Theorem~\ref{thm:ergodic}\textup{(iii)}, $c\mapsto G(c,u)$ and
$c\mapsto w^\infty(c,u)=\log h(c,u)$ are $C^1$ on $[0,\infty)$ with $G_c=\wh z$,
giving \eqref{eq:global-value}:
\[
 G(c,u)-G(0,u)=\int_0^c\wh z(s,u)\dd s.
\]
Composing $c\mapsto(c,w^\infty(c,u))$ with the Lipschitz projection
\eqref{eq:projection} and the smooth maps $d\mapsto Ae^{-kd}$ and
\eqref{eq:pi} makes $c\mapsto\zt(c,u)$ locally Lipschitz
on $[0,\infty)$. Hence $s\mapsto s\zt(s,u)$ is absolutely continuous on $[0,c]$
with almost-everywhere derivative $\zt+s\,\zt_c$, so
\begin{align*}
 c\zt(c,u)&=\int_0^c\bigl\{\zt(s,u)+s\,\zt_c(s,u)\bigr\}\dd s\\
 \implies
 \Pi(c,u)-\Pi(0,u)
 &=c\zt(c,u)-\bigl\{G(c,u)-G(0,u)\bigr\}\\
 &=\int_0^c\bigl\{\zt(s,u)-\wh z(s,u)\bigr\}\dd s
   +\int_0^c s\,\zt_c(s,u)\dd s,
\end{align*}
proving \eqref{eq:global-outlay}; evaluating at a finite $c^*=c_\infty^*(u)>0$, where
$G(c^*,u)=G_{\mathrm{out}}$ and $\Pi(0,u)=G_{\mathrm{out}}-G(0,u)$, yields
\eqref{eq:participation-payment-gap}.

\paragraph{Part (ii).}
Letting $c\to\infty$ in \eqref{eq:global-value} via
Proposition~\ref{prop:saturation} and using $\lambda_q^i\ge Ae^{-ku}$ on at
least one active side at each $q\in\calQ$ give
\[
 \int_0^\infty\wh z(s,u)\dd s
 =\lim_{c\to\infty}G(c,u)-G(0,u)=U_\ell-G(0,u),\qquad
 c\zt(c,u)\geq cAe^{-ku}.
\]
For $Q\ge2$, as $D=U_\ell-G_{\mathrm{out}}\downarrow0$,
Corollary~\ref{cor:near-ceiling} and \eqref{eq:limit-turnover} (with
$e^{-2\gamma c_\infty^*(u)}=O(D)$) give
\begin{gather*}
 c_\infty^*(u)=\frac{1}{2\gamma}\log\frac{\mathcal K(u)}{\gamma D}+O(D),\qquad
 \zt\bigl(c_\infty^*(u),u\bigr)=\zt_\infty(u)+O(D),\\
 G_{\mathrm{out}}-G(0,u)=U_\ell-G(0,u)-D,
\end{gather*}
and forming the ratio proves \eqref{eq:bill-stipend-ratio}:
\[
 \frac{c_\infty^*(u)\,\zt(c_\infty^*(u),u)}{G_{\mathrm{out}}-G(0,u)}
 =\frac{\zt_\infty(u)}{2\gamma\{U_\ell-G(0,u)\}}
  \log\frac{\mathcal K(u)}{\gamma D}
  +O\Bigl(D\log\frac1D\Bigr)\longrightarrow\infty.
 \qedhere
\]
\end{proof}

\section{An unrestricted benchmark for trading volume}\label{sec:benchmark}

Removing the quote bounds while retaining inventory capacity $Q$ provides an
exact benchmark for how rebates affect volume. Because a fill at quote
distance $d$ earns $x=d+c$ and arrives at intensity $(Ae^{kc})e^{-kx}$, the
unconstrained problem reduces to the linear system of \citet{GLFT2013} with
effective arrival parameter $Ae^{kc}$. \citet[Section~2.4]{ZhangChen2020}
solve this constant-rebate problem in their own parameterization. We use this
solution to isolate how inventory management amplifies the volume
response to a rebate.

Let $N$ be the inventory adjacency matrix with entries
$N_{qj}=\one_{\{|j-q|=1\}}$ for $q,j\in\calQ$, and let $D_0$ be the diagonal
matrix with entry $q^2$ at state $q$. Define
\begin{equation}\label{eq:spectral-constants}
 \alpha=\frac{k\gamma\sigma^2}{2},\qquad
 \eta_c=Ae^{kc}(1+\gamma/k)^{-1-k/\gamma},\qquad
 K=A(1+\gamma/k)^{-k/\gamma}.
\end{equation}
For $\eta>0$, set $M(\alpha,\eta)=\alpha D_0-\eta N$ and write
$M_c=M(\alpha,\eta_c)$. Applying the power transformation
$v_q(\tau;c)=\phi_q(\tau)^{-k/\gamma}=e^{-k w_q(\tau)/\gamma}=e^{k\CE_\tau^q}$
to \eqref{eq:reduction}--\eqref{eq:phi} linearizes the value ODE,
\begin{equation}\label{eq:linear}
 \frac{\partial v}{\partial\tau}=-M_c v,\qquad
 v_q(0)=e^{-kL(q)},
\end{equation}
with solution $v(\tau;c)=e^{-M_c\tau}v(0)$ at remaining horizon $\tau=T-t$.
The optimal unconstrained quote distance is
\begin{equation}\label{eq:spectral-quote}
 \delta_q^i(\tau;c)=d_0-c+\frac1k\log\frac{v_q(\tau;c)}{v_{q^i}(\tau;c)}.
\end{equation}
Appendix~\ref{app:spectral-verification} verifies optimality across bounded
predictable policies. Whenever \eqref{eq:spectral-quote} stays inside
$[\ell^i,u^i]$ for all states and remaining times, it also solves the
band-constrained problem.

Let $\mu_0(\alpha,\eta)$ denote the smallest eigenvalue of $M(\alpha,\eta)$
and $f(\alpha,\eta)$ its positive unit-norm eigenvector, writing $f_q$ for
its entry at $\eta=\eta_c$. As $\tau\to\infty$, $v_{q^i}/v_q\to f_{q^i}/f_q$,
so adjacent inventory states carry symmetric stationary flows
$Ke^{kc}f_q f_{q+1}$ and satisfy
\begin{equation}\label{eq:spectral-rates}
 \lambda_q^i=Ke^{kc}\frac{f_{q^i}}{f_q},\qquad \pi_q=f_q^2.
\end{equation}
Setting $\rho(\alpha,\eta)=f(\alpha,\eta)^{\mathsf T}Nf(\alpha,\eta)$, the
unconstrained stationary fill rate $\zt_{\mathrm{free}}$ and
certainty-equivalent rate $G_{\mathrm{free}}$ are
\begin{equation}\label{eq:spectral-volume}
 \zt_{\mathrm{free}}(c)=Ke^{kc}\rho(\alpha,\eta_c),\qquad
 G_{\mathrm{free}}(c)=-\mu_0(\alpha,\eta_c)/k.
\end{equation}
Shifting every quote inward by $c$ multiplies arrival rates directly by
$e^{kc}$, while $\rho(\alpha,\eta_c)=2\sum_{q=-Q}^{Q-1}f_q f_{q+1}$ captures
how inventory-driven quote skews shape symmetric transition flows across
adjacent states.

\begin{theorem}[Volume response with unrestricted quotes]\label{thm:amplification}
Without quote bounds, for $\sigma>0$ and integer capacity $Q\geq1$, the
semi-elasticity of the stationary fill rate in \eqref{eq:spectral-volume}
satisfies
\begin{equation}\label{eq:amplification}
 \frac{\partial}{\partial c}\log\zt_{\mathrm{free}}
     =k+k\eta_c\,\partial_\eta\log\rho(\alpha,\eta_c)>k,
\end{equation}
where $\partial_\eta$ differentiates with respect to the second argument at
$\eta=\eta_c$ with $\alpha$ held fixed. Holding $Q$ and $k$ fixed, this
semi-elasticity converges to $k$ as $\alpha/\eta_c\downarrow0$, converges to
$2k$ as $\alpha/\eta_c\uparrow\infty$, and equals $k$ when $\sigma=0$.
\end{theorem}

Appendix~\ref{app:amplification} proves Theorem~\ref{thm:amplification} by
showing that $\partial_\eta\rho(\alpha,\eta)>0$ whenever $\sigma>0$. Higher
rebates soften inventory-driven quote skews, so $\rho(\alpha,\eta_c)$ rises
with $c$ and the semi-elasticity of the fill rate exceeds $k$ (even when, as at $Q=1$,
greater willingness to hold inventory raises boundary occupation
$\pi_{-1}+\pi_1$).

\subsection{Changes in quotes and volume}\label{app:benchmark-details}

\begin{figure}[tb]
 \centering\includegraphics[width=\linewidth]{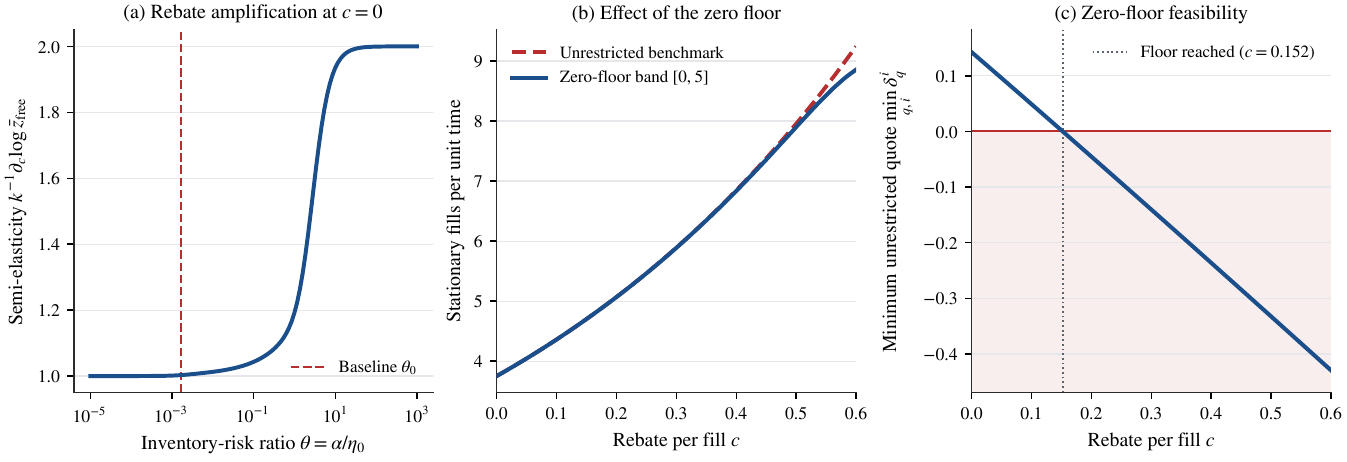}
 \caption{Unrestricted spectral benchmark versus a zero quote floor under the
 baseline parameters in \eqref{eq:baseline}. Panel (a) plots the normalized
 zero-rebate semi-elasticity of the fill rate $k^{-1}\partial_c\log\zt_{\mathrm{free}}$
 across the inventory-risk ratio $\theta=\alpha/\eta_0$ as volatility $\sigma$
 varies, with dotted asymptotes at $1$ and $2$ and a dashed vertical line at
 baseline $\theta_0$. At baseline volatility, panel (b) compares stationary
 fills per unit time in the unrestricted benchmark (dashed) and under quote
 band $[0,5]$ with a zero floor (solid). Panel (c) plots the minimum
 unrestricted quote distance $\min_{q,i}\delta_q^i$, which crosses zero at
 $c=0.152$ (dotted vertical line) and violates the zero floor in the shaded
 region below zero.}
 \label{fig:benchmark}
\end{figure}

Under the baseline parameters in \eqref{eq:baseline}, Figure~\ref{fig:benchmark}
tracks both the unrestricted semi-elasticity across inventory-risk regimes and
the rebate threshold where a zero quote floor begins to restrain volume. At
$c=0.16$, only the unloading quotes at $\pm Q$ reach the floor. Because the
market maker spends just $0.14\%$ of her time at those boundaries, the stationary
fill rate in both models rounds to $4.773$ fills per unit time. By $c=0.6$,
unloading quotes bind at zero across all positions $|q|\geq3$, holding
the constrained fill rate in $[0,5]$ to $8.855$ versus $9.243$ without bounds.

\subsection{The unrestricted spectral solution}\label{app:spectral-verification}

Under the power transform $\phi_q=v_q^{-\gamma/k}$ of \citet{GLFT2013}, with
constants \eqref{eq:spectral-constants},
the interior first-order condition $e^{-\gamma(\delta_q^i+c)}\phi_{q^i}/\phi_q=\beta$
gives $\lambda_q^i=Ke^{kc}v_{q^i}/v_q$ and side Hamiltonian contribution
$\lambda_q^i(1-\beta)=(\gamma/k)\eta_c v_{q^i}/v_q$. Substituting
$\phi_q'/\phi_q=-(\gamma/k)v_q'/v_q$ into \eqref{eq:phi} yields the linear
system \eqref{eq:linear} and optimal quotes \eqref{eq:spectral-quote}. Because
$-M_c$ has nonnegative off-diagonal entries and $v(0)>0$,
$v(\tau)=e^{-M_c\tau}v(0)$ stays strictly positive and bounded away from zero on
$[0,T]$; enclosing \eqref{eq:spectral-quote} and any bounded predictable
competitor inside a sufficiently wide finite band $[\ell^i,u^i]\subset\R$
verifies optimality by the argument of Appendix~\ref{app:finite}, which holds
for any finite band and so for negative lower bounds $\ell^i$. By the
Perron--Frobenius theorem for the irreducible matrix $-M_c$
\citep[Theorems~2.6 and~2.7]{Seneta1981},
the smallest eigenvalue $\mu_0$ of $M_c$ is simple with unit eigenvector $f>0$,
and $v_q(\tau)=e^{-\mu_0\tau}\{(f^{\mathsf T}v(0))f_q+O(e^{-(\mu_1-\mu_0)\tau})\}$
for the next eigenvalue $\mu_1>\mu_0$; detailed balance \eqref{eq:pi} and
$\|f\|_2=1$ then identify $\pi_q=f_q^2$ in \eqref{eq:spectral-rates} and yield
$\zt_{\mathrm{free}}$ and $G_{\mathrm{free}}=-\mu_0/k$ in
\eqref{eq:spectral-volume} via \eqref{eq:reduction}.

\subsection{Strict inventory-mediated amplification}\label{app:amplification}

\begin{proof}[Proof of Theorem~\ref{thm:amplification}]
Fix $\alpha\ge0$ and write primes for $\eta$-derivatives of the simple
ground-state pair $(\mu_0,f)$ of the symmetric matrix
$M(\alpha,\eta)=\alpha D_0-\eta N$ ($\|f\|_2=1$, $f>0$), which is real-analytic
in $\eta>0$ \citep[Chapter~II]{Kato1995}.

\paragraph{Strict inequality \eqref{eq:amplification}.}
In an orthonormal eigenbasis $\{g^{(j)}\}_{j=0}^{2Q}$ of $M(\alpha,\eta)$ with
$g^{(0)}=f$ and $\mu_0<\mu_1\le\cdots\le\mu_{2Q}$, differentiating
$(M-\mu_0 I)f=0$ and $\|f\|_2^2=1$ gives \citep[Theorems~1--2]{GreenbaumLiOverton2020}
\[
 (M-\mu_0 I)f'=(N+\mu_0' I)f,\quad f^{\mathsf T}f'=0
 \implies
 (g^{(j)})^{\mathsf T}f'=\frac{(g^{(j)})^{\mathsf T}Nf}{\mu_j-\mu_0}
 \quad(1\le j\le 2Q),
\]
and hence
\begin{equation}\label{eq:rho-derivative}
 \mu_0'=-f^{\mathsf T}Nf=-\rho(\alpha,\eta),\qquad
 \partial_\eta\rho(\alpha,\eta)=2(f')^{\mathsf T}Nf
 =2\sum_{j=1}^{2Q}\frac{\bigl|(g^{(j)})^{\mathsf T}Nf\bigr|^2}{\mu_j-\mu_0}\geq 0.
\end{equation}
If $\partial_\eta\rho(\alpha,\eta)=0$, then $(g^{(j)})^{\mathsf T}Nf=0$ for all
$j\ge1$, so $Nf=sf$ for some $s\in\R$ and
\[
 \alpha D_0 f=(M+\eta N)f=(\mu_0+\eta s)f
 \implies
 \alpha q^2 f_q=(\mu_0+\eta s)f_q\qquad(\forall q\in\calQ),
\]
contradicting $f>0$ across $q=0$ and $q=1$ when $\sigma>0$ ($\alpha>0$, $Q\ge1$).
Thus $\partial_\eta\rho(\alpha,\eta)>0$ when $\sigma>0$, whereas at $\sigma=0$
($\alpha=0$) $f$ is independent of $\eta$ and $\partial_\eta\rho(0,\eta)=0$.
Since $\partial_c\eta_c=k\eta_c$ and $\rho(\alpha,\eta_c)>0$, differentiating
\eqref{eq:spectral-volume} yields
\[
 \frac{\partial}{\partial c}\log\zt_{\mathrm{free}}(c)
 =k+k\eta_c\,\partial_\eta\log\rho(\alpha,\eta_c)
 \begin{cases}
  >k, & \sigma>0,\\
  =k, & \sigma=0.
 \end{cases}
\]

\paragraph{Asymptotic limits ($\sigma>0$).}
Setting $\theta=\alpha/\eta$ and $\varepsilon=\eta/\alpha$, scale invariance of
$M(\alpha,\eta)=\eta(\theta D_0-N)=\alpha(D_0-\varepsilon N)$ gives
\[
 \rho(\alpha,\eta)=\rho(\theta,1)=\rho(1,\varepsilon).
\]
As $\theta=\alpha/\eta_c\downarrow0$, $-N$ has simple ground eigenvalue
$-2\cos(\pi/(2Q+2))$ with $\rho(0,1)=2\cos(\pi/(2Q+2))>0$, so analyticity at
$\theta=0$ gives
\[
 \eta_c\,\partial_\eta\log\rho(\alpha,\eta_c)
 =-\theta\,\partial_\theta\log\rho(\theta,1)\xrightarrow{\theta\downarrow0}0
 \implies
 \lim_{\alpha/\eta_c\downarrow0}\frac{\partial}{\partial c}\log\zt_{\mathrm{free}}(c)=k.
\]
As $\varepsilon=\eta_c/\alpha\downarrow0$, $D_0=\diag(q^2)$ has simple ground
pair $(0,e_0)$ ($e_{0,q}=\one_{\{q=0\}}$) with
$\partial_\varepsilon\mu_0(1,0)=-e_0^{\mathsf T}Ne_0=0$ by
\eqref{eq:rho-derivative}; differentiating
$(D_0-\varepsilon N)f(1,\varepsilon)=\mu_0(1,\varepsilon)f(1,\varepsilon)$ at
$\varepsilon=0$ with $(e_{-1}+e_1)_q=\one_{\{|q|=1\}}$ and $D_{0,\pm1,\pm1}=1$
yields
\begin{align*}
 D_0\partial_\varepsilon f(1,0)&=Ne_0=e_{-1}+e_1,\qquad
 e_0^{\mathsf T}\partial_\varepsilon f(1,0)=0\\
 &\implies f(1,\varepsilon)=e_0+\varepsilon(e_{-1}+e_1)+O(\varepsilon^2)\\
 &\implies \rho(1,\varepsilon)=f(1,\varepsilon)^{\mathsf T}Nf(1,\varepsilon)
   =4\varepsilon+O(\varepsilon^2),
\end{align*}
and therefore
\[
 \eta_c\,\partial_\eta\log\rho(\alpha,\eta_c)
 =\varepsilon\,\frac{4+O(\varepsilon)}{4\varepsilon+O(\varepsilon^2)}
 \xrightarrow{\varepsilon\downarrow0}1
 \implies
 \lim_{\alpha/\eta_c\uparrow\infty}\frac{\partial}{\partial c}\log\zt_{\mathrm{free}}(c)=2k.
 \qedhere
\]
\end{proof}

\section{Value and execution counts with aggressive orders}\label{app:aggressive-orders}

Allowing the market maker to pay a crossing cost $\psi\ge0$ per lot to trade
immediately against standing liquidity up to a per-side intensity cap
$\bar\nu\ge0$ provides the active-trading (aggressive-order) channel studied in
Section~\ref{sec:credit-examples} (with $\psi=d_0$ except in the
crossing-cost experiments of Figure~\ref{fig:active-unwinding}(c) and~(d)), a
bounded-intensity
alternative to the impulse market orders of \citet{GuilbaudPham2013}.
Rebates are paid only on passive fills, and both the proposed and outside
contracts share $(\bar\nu,\psi)$.

\subsection{How the market maker trades}\label{app:hedging-trades}

On each active side $i\in\calI(q_{t-})$, passive fills $N_t^i$ arrive at rate
$\lambda_t^i=Ae^{-k\delta_t^i}$ for predictable quotes
$\delta_t^i\in[\ell^i,u^i]$, while the market maker chooses predictable active
trading rates $0\le\nu_t^i\le\bar\nu$ driving active jump counts
$N_t^{i,\mathrm{act}}$ (with all four counting processes driven by independent
unit-rate Poisson random measures on $[0,T]\times(0,\infty)$ independent of $W$
as in Appendix~\ref{app:value-equations}, so they have no common jumps, and zero
rates on unavailable sides). Each active jump on side $i$ moves inventory from
$q$ to $q^i$ (an active sale for $i=a$ and an active purchase for $i=b$), so
$q_t=q_0+(N_t^b+N_t^{b,\mathrm{act}})-(N_t^a+N_t^{a,\mathrm{act}})$. Starting
from $Y_0=0$, marked wealth at maturity is
\begin{equation}\label{eq:hedging-wealth}
 Y_T=\int_0^T\sigma q_{t-}\dd W_t
 +\sum_{i=a,b}\int_0^T(\delta_t^i+c)\dd N_t^i
 -\psi\sum_{i=a,b}N_T^{i,\mathrm{act}}.
\end{equation}
Writing superscript $\mathrm h$ for value operators and certainty equivalents
under active trading (with $a_q=\gamma^2\sigma^2q^2/2$), minimizing expected
exponential loss yields the backward ODE in $\tau=T-t$ for
$V(t,y,q)=-e^{-\gamma y}\phi_q^{\mathrm h}(\tau)$ and
$\CE_T^{q,\mathrm h}=-\gamma^{-1}\log\phi_q^{\mathrm h}(T)$:
\begin{align}
 \Phi_q^{\mathrm h}(x)
 ={}&a_qx_q+
 \sum_{i\in\calI(q)}\min_{\ell^i\leq d\leq u^i}
 Ae^{-kd}\{e^{-\gamma(d+c)}x_{q^i}-x_q\}
 +\sum_{i\in\calI(q)}\min_{0\leq v\leq\bar\nu}
 v\{e^{\gamma\psi}x_{q^i}-x_q\},\label{eq:hedging-field}\\
 (\phi^{\mathrm h})'={}&\Phi^{\mathrm h}(\phi^{\mathrm h}),
 \qquad \phi_q^{\mathrm h}(0)=e^{\gamma L(q)}.\label{eq:hedging-ode}
\end{align}
For $w_q=\log x_q$ ($x_q>0$), the minimizing passive quote remains the
projection \eqref{eq:projection}, while active trading follows the bang-bang
threshold rule (breaking ties at indifference in favor of zero):
\begin{equation}\label{eq:hedging-selector}
 \nu_q^{i,*}(w)=
 \begin{cases}
 \bar\nu,&w_{q^i}-w_q<-\gamma\psi,\\
 0,&w_{q^i}-w_q\geq-\gamma\psi,
 \end{cases}
\end{equation}
trading at cap $\bar\nu$ whenever the certainty-equivalent gain
$(w_q-w_{q^i})/\gamma$ of moving from $q$ to $q^i$ strictly exceeds $\psi$.

\subsection{Long-run value and execution counts}\label{app:hedging-stationary}

Under any stationary policy $(\delta,\nu)$ with passive rates
$\lambda_q^i=Ae^{-k\delta_q^i}\ge Ae^{-ku^i}>0$, every adjacent off-diagonal
weight is strictly positive on $\calQ$, defining an irreducible Metzler matrix
$B^{\delta,\nu}$:
\begin{equation}\label{eq:hedging-policy-matrix}
 (B^{\delta,\nu}x)_q=
 \left(a_q-\sum_{i\in\calI(q)}(\lambda_q^i+\nu_q^i)\right)x_q
 +\sum_{i\in\calI(q)}
 \{\lambda_q^i e^{-\gamma(\delta_q^i+c)}+\nu_q^i e^{\gamma\psi}\}x_{q^i}.
\end{equation}
At the unique normalized positive solution $h_*$ ($h_{*,0}=1$, $w^*=\log h_*$)
of $\Phi^{\mathrm h}(h_*)=rh_*$ established in
Proposition~\ref{prop:hedging-ergodic}\textup{(ii)} below, with canonical
minimizing policy $(\delta^*(w^*),\nu^*(w^*))$ from \eqref{eq:projection} and
\eqref{eq:hedging-selector}, the utility-tilted transition rates are
$\wh\lambda_q^i=\lambda_q^i e^{-\gamma(\delta_q^i+c)}h_{*,q^i}/h_{*,q}$ and
$\wh\nu_q^i=\nu_q^i e^{\gamma\psi}h_{*,q^i}/h_{*,q}$. Strictly positive adjacent
rates $\lambda_q^i+\nu_q^i$ and $\wh\lambda_q^i+\wh\nu_q^i$ define irreducible
physical and tilted generators $\mathcal L^{\mathrm h}$ and
$\wh{\mathcal L}^{\mathrm h}$ (with
$(\wh{\mathcal L}^{\mathrm h}f)_q=\sum_{i\in\calI(q)}(\wh\lambda_q^i+\wh\nu_q^i)[f(q^i)-f(q)]$)
and unique invariant probability rows $\pi$ and $\wh\pi$, with physical
passive fills $\zt$, utility-weighted passive fills $\wh z$, physical active
trades $\bar m$, and physical detailed balance given by
\begin{align}
 \zt&=\sum_q\pi_q\sum_{i\in\calI(q)}\lambda_q^i,\qquad
 \wh z=\sum_q\wh\pi_q\sum_{i\in\calI(q)}\wh\lambda_q^i,\qquad
 \bar m=\sum_q\pi_q\sum_{i\in\calI(q)}\nu_q^i,\label{eq:hedging-counts}\\
 \frac{\pi_{q+1}}{\pi_q}
 &=\frac{\lambda_q^b+\nu_q^b}{\lambda_{q+1}^a+\nu_{q+1}^a},
 \qquad -Q\leq q<Q.\label{eq:hedging-detailed-balance}
\end{align}
Thus active unloading reshapes $\pi$ and the passive fill rate $\zt$ even when all
passive quotes sit at their bounds.

\begin{proposition}[Optimal control, ergodic value, and sensitivities]
\label{prop:hedging-ergodic}
Fix finite quote bands \eqref{eq:bands} and finite $\bar\nu,\psi\ge0$.
\begin{enumerate}[label=(\roman*)]
\item \emph{Finite-horizon optimality.} System \eqref{eq:hedging-ode} admits a
unique global solution $\phi^{\mathrm h}>0$. Evaluating \eqref{eq:projection}
and \eqref{eq:hedging-selector} at $w(T-t)=\log\phi^{\mathrm h}(T-t)$ and
$q_{t-}$ defines an admissible predictable policy $(\delta^*,\nu^*)$ attaining
\begin{equation}\label{eq:hedging-value}
 V(t,y,q)=\sup_{\delta,\nu}\E_{t,y,q}\bigl[-e^{-\gamma(Y_T-L(q_T))}\bigr]
 =-e^{-\gamma y}\phi_q^{\mathrm h}(T-t),\quad
 \CE_T^{q,\mathrm h}=-\frac{1}{\gamma}\log\phi_q^{\mathrm h}(T).
\end{equation}
For every $T>0$ and $q\in\calQ$, $c\mapsto\CE_T^{q,\mathrm h}$ is continuous
and strictly increasing on $[0,\infty)$.

\item \emph{Ergodic value.} There exist a unique $r\in\R$ and a unique $h_*>0$
with $h_{*,0}=1$ solving $\Phi^{\mathrm h}(h_*)=rh_*$. Writing $w^*=\log h_*$
and $\CE_T^{q,\delta,\nu}=-\gamma^{-1}\log\E_{0,0,q}[e^{-\gamma(Y_T-L(q_T))}]$
for the maturity-$T$ certainty equivalent under an admissible policy
$(\delta,\nu)$, for every $q\in\calQ$ and terminal charge $L$ the stationary
policy $(\delta^*(w^*),\nu^*(w^*))$ attains the optimal long-run rate
\begin{equation}\label{eq:hedging-ergodic-rate}
 G^{\mathrm h}(c,u):=\lim_{T\to\infty}\frac{\CE_T^{q,\mathrm h}}{T}
 =\sup_{\delta,\nu}\limsup_{T\to\infty}\frac{\CE_T^{q,\delta,\nu}}{T}
 =-\frac{r}{\gamma},
\end{equation}
and $G^{\mathrm h}(c,u)$ is continuous in $(c,u)$ and strictly increasing in
$c\ge0$.

\item \emph{Sensitivities and pinned regime.} On any relatively open subset of
$[0,\infty)\times(\ell^a,\infty)\times(\ell^b,\infty)$ where
$w^*_{q^i}-w^*_q\neq-\gamma\psi$ for all $q\in\calQ$ and $i\in\calI(q)$,
$(r,w^*)$ is $C^1$ in $(c,u)$ (with right-hand derivative at $c=0$) and
$G_c^{\mathrm h}(c,u)=\wh z(c,u)>0$. If in addition
$d_q^i(w^*)\notin[\ell^i,u^i]$ on all active sides, then at fixed $u$ the
stationary policy $(\delta^*(w^*),\nu^*(w^*))$ and physical quantities
$(\pi,\zt,\bar m)$ are locally independent of $c$, $c\mapsto G^{\mathrm h}(c,u)$
is smooth and concave on each interval of rebates in this region, and against a
fixed outside rate $G_{\mathrm{out}}$ net outlay
$\Pi(c,u)=c\zt+G_{\mathrm{out}}-G^{\mathrm h}(c,u)$ satisfies
\begin{equation}\label{eq:hedging-sensitivities}
 \partial_c^2 G^{\mathrm h}(c,u)\leq 0,\qquad
 \Pi_c(c,u)=\zt-\wh z(c,u).
\end{equation}
\end{enumerate}
\end{proposition}

\begin{proof}
We prove parts~(i)--(iii) in turn, setting
$\lambda_{\max}=\max_{i=a,b}Ae^{-k\ell^i}$ and $z_q=e^{\gamma L(q)}>0$ for
$q\in\calQ$.

\paragraph{Part (i).}
By \eqref{eq:hedging-field} and \eqref{eq:hedging-policy-matrix},
\[
 \Phi^{\mathrm h}(x)=\min_{\delta,\nu}B^{\delta,\nu}x,
 \qquad
 (B^{\delta,\nu}x)_q\geq -2(\lambda_{\max}+\bar\nu)x_q\quad(x>0),
\]
over compact controls $(\delta_q^i,\nu_q^i)\in[\ell^i,u^i]\times[0,\bar\nu]$,
making $\Phi^{\mathrm h}$ globally Lipschitz, cooperative, and positively
homogeneous of degree one, with unique global solution
$\phi^{\mathrm h}(\tau)\ge e^{-2(\lambda_{\max}+\bar\nu)\tau}z>0$. Continuity of
$\tau\mapsto\log\phi^{\mathrm h}(\tau)$, left-continuity of $q_{t-}$, and Borel
measurability of \eqref{eq:projection} and \eqref{eq:hedging-selector} make
$(\delta^*,\nu^*)$ predictable. Under any admissible $(\delta,\nu)$, applying
jump It\^o's formula to $U_t=-e^{-\gamma Y_t}\phi_{q_t}^{\mathrm h}(T-t)$ and
substituting \eqref{eq:hedging-ode} gives
\[
 \dd U_t=e^{-\gamma Y_{t-}}\Bigl[\Phi_{q_{t-}}^{\mathrm h}\bigl(\phi^{\mathrm h}(T-t)\bigr)
 -\bigl(B^{\delta_t,\nu_t}\phi^{\mathrm h}(T-t)\bigr)_{q_{t-}}\Bigr]\dd t
 +\dd M_t^{\mathrm{loc}},
\]
where $M^{\mathrm{loc}}$ is a local martingale and the drift is nonpositive
(vanishing under $(\delta^*,\nu^*)$). With $m_0=\max_{i=a,b}[-c-\ell^i]_+\ge0$
and $Z_\rho^{\mathrm{tot}}=Z_\rho+\sum_{i=a,b}N_\rho^{i,\mathrm{act}}$, every
stopping time $\rho\le T$ satisfies
\[
 Y_\rho\geq Y_0+\int_0^\rho\sigma q_{s-}\dd W_s-\max(m_0,\psi)Z_\rho^{\mathrm{tot}}
 \implies
 \sup_{\rho\le T}\E|U_\rho|^p<\infty\quad(\forall p>1),
\]
by H\"older's inequality, bounded exponential moments of the Brownian integral,
and stochastic domination of $Z_\rho^{\mathrm{tot}}$ by a
$\mathrm{Poisson}(2(\lambda_{\max}+\bar\nu)T)$ variable. Uniform integrability
of $\{U_\rho:\rho\le T\}$ yields
\[
 \E_{t,y,q}\bigl[-e^{-\gamma(Y_T-L(q_T))}\bigr]
 =\E_{t,y,q}[U_T]\leq U_t=-e^{-\gamma y}\phi_q^{\mathrm h}(T-t),
\]
with equality under $(\delta^*,\nu^*)$, establishing \eqref{eq:hedging-value};
replacing $(\delta^*,\nu^*)$ by any fixed stationary policy $(\delta,\nu)$
similarly gives value $-e^{-\gamma y}(e^{(T-t)B^{\delta,\nu}}z)_q$.
Finally, let $0\le c_1<c_2$ and $x>0$, write $B^{\delta,\nu}(c)$ for
\eqref{eq:hedging-policy-matrix} at rebate $c$, and let $(\delta,\nu)$ attain
$\Phi^{\mathrm h}(x;c_1)=B^{\delta,\nu}(c_1)x$. Because passive off-diagonal
rates are strictly positive,
$\Phi^{\mathrm h}(x;c_2)\le B^{\delta,\nu}(c_2)x<B^{\delta,\nu}(c_1)x
=\Phi^{\mathrm h}(x;c_1)$. Hence $\phi^{\mathrm h}(\cdot\,;c_1)$ is a strict
supersolution of \eqref{eq:hedging-ode} at $c_2$, and cooperative comparison
yields $\phi^{\mathrm h}(\tau;c_2)<\phi^{\mathrm h}(\tau;c_1)$ for $\tau>0$.
Continuity in $c$ follows from Gronwall's inequality, since
$\Phi^{\mathrm h}(x;c)$ is Lipschitz in $x$ and locally Lipschitz in $c$ on
bounded sets.

\paragraph{Part (ii).}
For any $h>0$, set $\underline r(h)=\min_q\Phi_q^{\mathrm h}(h)/h_q$,
$\overline r(h)=\max_q\Phi_q^{\mathrm h}(h)/h_q$, $m_z(h)=\min_q z_q/h_q$, and
$M_z(h)=\max_q z_q/h_q$. Homogeneity and cooperativity of $\Phi^{\mathrm h}$
give sub- and supersolutions of \eqref{eq:hedging-ode}:
\begin{gather*}
 m_z(h)e^{\underline r(h)T}h\leq\phi^{\mathrm h}(T)\leq M_z(h)e^{\overline r(h)T}h\\
 \implies
 -\frac{\overline r(h)}{\gamma}-\frac{\log(M_z(h)h_q)}{\gamma T}
 \leq\frac{\CE_T^{q,\mathrm h}}{T}
 \leq-\frac{\underline r(h)}{\gamma}-\frac{\log(m_z(h)h_q)}{\gamma T}
 \quad(T>0).
\end{gather*}
Let $\mu(B^{\delta,\nu})$ denote the simple real dominant eigenvalue of
$B^{\delta,\nu}$ \citep[Theorem~2.6]{Seneta1981}, choose $(\delta_0,\nu_0)$ attaining
$r=\min_{\delta,\nu}\mu(B^{\delta,\nu})$ with right eigenvector $h_*>0$
($h_{*,0}=1$), and set $B_*=B^{\delta^*(w^*),\nu^*(w^*)}$ ($w^*=\log h_*$) with
left eigenvector $v_*>0$ ($v_*^{\mathsf T}h_*=1$). Since $\mu(B_*)\ge r$ and
$B_*h_*=\Phi^{\mathrm h}(h_*)\le B^{\delta_0,\nu_0}h_*=rh_*$,
\[
 r\leq\mu(B_*)=v_*^{\mathsf T}B_*h_*\leq rv_*^{\mathsf T}h_*=r
 \implies v_*^{\mathsf T}\bigl(rh_*-\Phi^{\mathrm h}(h_*)\bigr)=0
 \implies \Phi^{\mathrm h}(h_*)=B_*h_*=rh_*.
\]
Evaluating the two-sided bound at $h=h_*$ ($\underline r(h_*)=\overline r(h_*)=r$)
and comparing any admissible $(\delta,\nu)$ against $e^{TB_*}z$ via
\eqref{eq:hedging-value} gives \eqref{eq:hedging-ergodic-rate} (uniquely fixing
$r$):
\[
 \limsup_{T\to\infty}\frac{\CE_T^{q,\delta,\nu}}{T}
 \leq\lim_{T\to\infty}\frac{\CE_T^{q,\mathrm h}}{T}
 =-\frac{r}{\gamma}
 =\lim_{T\to\infty}\frac{-\gamma^{-1}\log(e^{TB_*}z)_q}{T}.
\]
If $h_1,h_2>0$ ($h_{j,0}=1$) both solve $\Phi^{\mathrm h}(h_j)=rh_j$, set
$\alpha=\min_q(h_{1,q}/h_{2,q})>0$, pick $q_0$ with $h_{1,q_0}=\alpha h_{2,q_0}$,
put $\tilde h=h_1-\alpha h_2\ge0$, and let $B_1$ row-minimize at $h_1$; then
\[
 B_1\tilde h\leq\Phi^{\mathrm h}(h_1)-\Phi^{\mathrm h}(\alpha h_2)=r\tilde h
 \implies
 0\leq\sum_{i\in\calI(q_0)}(B_1)_{q_0,q_0^i}\tilde h_{q_0^i}
  =(B_1\tilde h)_{q_0}\leq r\tilde h_{q_0}=0,
\]
so $(B_1)_{q_0,q_0^i}>0$ along $\calQ$ forces $\tilde h\equiv0$ and $h_1=h_2$. At any
$(\tilde c,\tilde u)$ and $0\le c_1<c_2$ (with eigenpair $(r_1,h_1)$ and
row-minimizer $B_1(c)$ at $(c_1,h_1)$, where passive off-diagonal rates are
strictly positive), the Collatz--Wielandt bounds at $h_*$ and $h_1$ yield
\begin{gather*}
 \min_{q\in\calQ}\frac{\Phi_q^{\mathrm h}(h_*;\tilde c,\tilde u)}{h_{*,q}}
 \leq r(\tilde c,\tilde u)
 \leq\max_{q\in\calQ}\frac{\Phi_q^{\mathrm h}(h_*;\tilde c,\tilde u)}{h_{*,q}}
 \xrightarrow{(\tilde c,\tilde u)\to(c,u)} r(c,u),\\
 \Phi^{\mathrm h}(h_1;c_2)\leq B_1(c_2)h_1<B_1(c_1)h_1=r_1 h_1
 \implies
 r(c_2,u)\leq\max_{q\in\calQ}\frac{\Phi_q^{\mathrm h}(h_1;c_2)}{h_{1,q}}<r_1,
\end{gather*}
proving continuity of $G^{\mathrm h}$ and strict monotonicity in $c$.

\paragraph{Part (iii).}
Row $q$ of $\Phi^{\mathrm h}(h_*)=rh_*$ (with $\underline r(\one)\le r\le\overline r(\one)$
locally bounded) bounds active neighbor ratios locally uniformly via
\[
 \frac{h_{*,q^i}}{h_{*,q}}
 \leq\frac{e^{\gamma c}(r-a_q+2\lambda_{\max}+2\bar\nu)}
          {\min_{j=a,b}Ae^{-(k+\gamma)u^j}},
\]
keeping $h_*$ in a compact subset of $(0,\infty)^{2Q+1}$, so uniqueness of $h_*$
and continuity of $r$ make $(c,u)\mapsto h_*(c,u)$ continuous. Thus
$w^*_{q^i}-w^*_q\neq-\gamma\psi$ persists locally, holding $\nu^*(w)$ locally
constant. Setting $F_q^{\mathrm h}(w;c,u)=\Phi_q^{\mathrm h}(e^w;c,u)/e^{w_q}$
with irreducible tilted generator $\wh{\mathcal L}^{\mathrm h}$ and invariant
row $\wh\pi>0$ ($\wh\pi\wh{\mathcal L}^{\mathrm h}=0$), the envelope theorem of
Appendix~\ref{app:finite} and the implicit function argument of
Appendix~\ref{app:contraction} (on a two-sided neighborhood of $c=0$) give
$(r,w^*)\in C^1$ and
\[
 D_w F^{\mathrm h}(w^*;c,u)=\wh{\mathcal L}^{\mathrm h},\quad
 \bigl(\partial_c F^{\mathrm h}(w^*;c,u)\bigr)_q=-\gamma\sum_{i\in\calI(q)}\wh\lambda_q^i
 \implies
 r_c=\wh\pi\,\partial_c F^{\mathrm h}(w^*;c,u)=-\gamma\wh z,
\]
so $G_c^{\mathrm h}=-r_c/\gamma=\wh z>0$. When in addition
$d_q^i(w^*)\notin[\ell^i,u^i]$ on all active sides, at fixed $u$, continuity
keeps the optimal endpoint policy $(\delta,\nu)=(\delta^*(w^*),\nu^*(w^*))$
locally constant in $c$, so
$\Phi^{\mathrm h}(h_*;c,u)=B^{\delta,\nu}(c,u)h_*=r(c,u)h_*$, physical
quantities $(\pi,\zt,\bar m)$ do not depend on $c$, and
simplicity of $r$ makes $c\mapsto G^{\mathrm h}(c,u)$ smooth
\citep[Chapter~II]{Kato1995}. Letting $\xi_T^0$ denote terminal net wealth
$Y_T-L(q_T)$ at $c=0$ under the fixed policy $(\delta,\nu)$ from
$(t,y,q)=(0,0,0)$, terminal net wealth at rebate $c$ is $\xi_T^0+cZ_T$; for
$\theta\in(0,1)$ and $c_1,c_2$ in any interval of rebates inside this pinned
region, H\"older's inequality yields
\[
 \log\E\bigl[e^{-\gamma(\xi_T^0+(\theta c_1+(1-\theta)c_2)Z_T)}\bigr]
 \leq\theta\log\E\bigl[e^{-\gamma(\xi_T^0+c_1 Z_T)}\bigr]
 +(1-\theta)\log\E\bigl[e^{-\gamma(\xi_T^0+c_2 Z_T)}\bigr],
\]
and dividing by $-\gamma T$ as $T\to\infty$ makes $G^{\mathrm h}(\cdot,u)$
concave on every such interval and gives $\partial_c^2 G^{\mathrm h}(c,u)\le0$
and $\Pi_c(c,u)=\zt-\wh z(c,u)$ in \eqref{eq:hedging-sensitivities}.
\end{proof}

\subsection{The value ceiling when the market maker can cross the spread}\label{app:hedging-bound}

\begin{proposition}[Value ceiling with aggressive trading]\label{prop:active-ceiling}
Suppose both quote floors equal $\ell$ ($\lambda_\ell=Ae^{-k\ell}$), and fix
finite upper quote limits $u^a,u^b>\ell$, a finite active rate cap
$\bar\nu\ge0$, and a crossing cost $\psi\geq0$. Writing $G^{\mathrm h}(c)=G^{\mathrm h}(c,u)$, we have
\begin{equation}\label{eq:hedging-bound}
 \sup_{c\geq0}G^{\mathrm h}(c)=\lim_{c\to\infty}G^{\mathrm h}(c)
 =\frac{1}{\gamma}\min\{2\lambda_\ell,\ \lambda_\ell+\bar\nu-a_Q\},
\end{equation}
and every finite rebate yields a value strictly below this ceiling.
\end{proposition}

\begin{proof}
Fix finite $c\ge0$ and let $(r,h_*)$ ($r=-\gamma G^{\mathrm h}(c)$, $h_*>0$)
solve $\Phi^{\mathrm h}(h_*)=rh_*$ from
Proposition~\ref{prop:hedging-ergodic}\textup{(ii)}.

\paragraph{Strict upper bound.}
At $q=Q$ ($\calI(Q)=\{a\}$, $Q^a=Q-1$), since $h_*>0$ and
$Ae^{-kd}\le\lambda_\ell$ on $[\ell,u^a]$, dividing
$\Phi_Q^{\mathrm h}(h_*)=rh_{*,Q}$ by $h_{*,Q}$ gives
\begin{align*}
 r&=a_Q+\min_{\ell\le d\le u^a}Ae^{-kd}
   \Bigl\{\frac{e^{-\gamma(d+c)}h_{*,Q-1}}{h_{*,Q}}-1\Bigr\}
   +\min_{0\le v\le\bar\nu}v
   \Bigl\{\frac{e^{\gamma\psi}h_{*,Q-1}}{h_{*,Q}}-1\Bigr\}\\
  &>a_Q-\lambda_\ell-\bar\nu.
\end{align*}
At $q_*\in\arg\min_{q\in\calQ}h_{*,q}$, we have $h_{*,q_*^i}/h_{*,q_*}\ge1$,
$e^{\gamma\psi}\ge1$, $a_{q_*}\ge0$, and $|\calI(q_*)|\le2$, so dividing
$\Phi_{q_*}^{\mathrm h}(h_*)=rh_{*,q_*}$ by $h_{*,q_*}$ gives
\[
 r=a_{q_*}+\sum_{i\in\calI(q_*)}\min_{\ell\le d\le u^i}
   Ae^{-kd}\Bigl\{\frac{e^{-\gamma(d+c)}h_{*,q_*^i}}{h_{*,q_*}}-1\Bigr\}
   >-2\lambda_\ell.
\]
Combining both inequalities yields, for every finite $c\ge0$,
\[
 r>\max\{-2\lambda_\ell,\ a_Q-\lambda_\ell-\bar\nu\}
 \implies
 G^{\mathrm h}(c)=-\frac{r}{\gamma}
 <\frac{1}{\gamma}\min\{2\lambda_\ell,\ \lambda_\ell+\bar\nu-a_Q\}.
\]

\paragraph{Asymptotic lower bound.}
Fix the stationary policy $(\delta,\nu)$ defined on active sides
$i\in\calI(q)$ by
\[
 \delta_q^i=\ell,\qquad
 \nu_q^i=\bar\nu\,\one_{\{|q^i|=|q|-1\}},
\]
and let $\mu_c$ denote the dominant eigenvalue of $B_c=B^{\delta,\nu}(c)$ in
\eqref{eq:hedging-policy-matrix}, so \eqref{eq:hedging-ergodic-rate} gives
$G^{\mathrm h}(c)\ge-\mu_c/\gamma$. As $c\to\infty$,
$\lambda_\ell e^{-\gamma(\ell+c)}\to0$ and $B_c\to B_\infty$, where for any
$x\in\R^{\calQ}$,
\[
 (B_\infty x)_q=
 \begin{cases}
  -2\lambda_\ell x_0, & q=0,\\[2pt]
  (a_q-2\lambda_\ell-\bar\nu)x_q
    +\bar\nu e^{\gamma\psi}x_{\operatorname{sgn}(q)(|q|-1)}, & 1\leq |q|<Q,\\[2pt]
  (a_Q-\lambda_\ell-\bar\nu)x_q
    +\bar\nu e^{\gamma\psi}x_{\operatorname{sgn}(q)(Q-1)}, & |q|=Q.
 \end{cases}
\]
Ordering $\calQ$ by nondecreasing $|q|$ makes $B_\infty$ lower triangular; since
$a_q-2\lambda_\ell-\bar\nu<a_Q-\lambda_\ell-\bar\nu$ for $1\le |q|<Q$,
eigenvalue continuity \citep[Chapter~II]{Kato1995} gives
\[
 \lim_{c\to\infty}\mu_c=\max_{q\in\calQ}(B_\infty)_{qq}
 =\max\{-2\lambda_\ell,\ a_Q-\lambda_\ell-\bar\nu\}
 \implies
 \liminf_{c\to\infty}G^{\mathrm h}(c)
 \geq\frac{1}{\gamma}\min\{2\lambda_\ell,\ \lambda_\ell+\bar\nu-a_Q\},
\]
which combines with the strict upper bound and strict monotonicity of
$G^{\mathrm h}$ in Proposition~\ref{prop:hedging-ergodic}\textup{(ii)} to
establish \eqref{eq:hedging-bound}.
\end{proof}

\section{Inputs for the credit-index calibrations}\label{app:credit-inputs}

The calibrations of Section~\ref{sec:credit-examples} take the passive
order-arrival intensities, distance sensitivities, and price volatilities that
\citet[Section~6]{Gueant2017} estimates from BNP Paribas over-the-counter
quotes and trades and mid-market upfront quotes in the first half of 2016 for
CDX.NA.IG and CDX.NA.HY. We also adopt that study's reference risk aversion
and four-lot inventory capacity ($Q=4$). The quote bands, rebates, and active
crossing parameters are the contract choices of this paper.

Let $\Delta$ denote dollar notional per lot, equal to \$50 million for IG and
\$10 million for HY, and mark source quantities with superscript
$\mathrm{src}$. Here $A^{\mathrm{src}}$ is the arrival rate per second at the
reference price, $k^{\mathrm{src}}$ is distance sensitivity per unit of
fractional notional, $\sigma^{\mathrm{src}}$ is fractional notional
volatility per $\text{second}^{1/2}$, and $\gamma^{\mathrm{src}}$ is absolute
risk aversion per dollar. Rescaling cash to thousands of dollars and time to
units of $1{,}000$ seconds yields
\[
 A=1000A^{\mathrm{src}},\qquad
 k=\frac{1000k^{\mathrm{src}}}{\Delta},\qquad
 \sigma=\frac{\Delta\sigma^{\mathrm{src}}\sqrt{1000}}{1000},
 \qquad \gamma=1000\gamma^{\mathrm{src}},
\]
giving the model inputs below. We retain the full precision of the converted
volatility estimates ($9.218039$ for IG and $6.798897$ for HY) in all
computations.
\begin{center}
\setlength{\abovetopsep}{6pt}\setlength{\belowbottomsep}{6pt}%
\begin{tabular}{lrrrrr}
\toprule
Index & $A$ & $k$ & $\gamma$ & $\sigma$ & $Q$\\
\midrule
IG & $0.910$ & $0.358$ & $0.06$ & $9.218\,$ & $4$\\
HY & $1.060$ & $0.547$ & $0.06$ & $6.799\,$ & $4$\\
\bottomrule
\end{tabular}
\end{center}
With one basis point (bp) equal to $10^{-4}$ of notional, one cash unit
(\$1,000) per fill corresponds to $0.2$ bp for IG and $1$ bp for HY, and the
neutral markup $d_0=\gamma^{-1}\log(1+\gamma/k)$ equals $0.5165$ bp for IG
and $1.7347$ bp for HY.

\clearpage
\begingroup
\raggedright
\renewcommand{\PrintBackRefs}[1]{\unskip\unskip\ignorespaces}
\bibliographystyle{apacite}
\bibliography{references}
\endgroup
\end{document}